# A Pyroclastic Origin for Prometheus-Type Plumes on Io

**Ryan Ogliore, University of Central Florida (ryan.ogliore@ucf.edu)**
**Lionel Wilson, Lancaster University (l.wilson@lancaster.ac.uk)**

## Abstract

Volcanic plumes help resurface Jupiter's moon Io, but the eruption mechanism, pyroclast sizes, and volatile content of dusty plumes such as the long-lived Prometheus plume are poorly understood. We propose a multi-stage explosive eruption model for large, vertical, dusty Io plumes and fit the plumes it predicts to Voyager 1 (1979), Galileo (1996–1999), and New Horizons (2007) images of Prometheus, with the plume colors limiting the fraction of fine particles. The models that fit have pyroclast diameters of 36–123 μm, with none above 212 μm, and an $SO_2$ mass fraction of 3.4–6.1%. The majority of the $SO_2$ must be incorporated from subsurface reservoirs rather than exsolved from the magma. The average eruptive mass flux over 1979–2007, ~$5×10^5$ kg/s, exceeds the minimum needed for active plumes to bury impact craters. A Stardust-sized collector (0.1 $m^2$) flown through the present-day Prometheus plume 50 km above the vent would collect ~1 g of pyroclasts. Laboratory analyses of such a sample could address the primordial Solar System dichotomy, whether Io formed icy, the timing of its differentiation and volatile loss, and how tidal heating drives Io’s volcanism.

## Plain Language Summary

Io, the innermost of Jupiter's large moons, is about the size of our Moon and is the most volcanically active world in the Solar System, driven by tidal heating. Some of its volcanoes throw plumes of gas and ash 100 km or more above the surface. We built a model of how these eruptions work and compared the plumes it predicts with images of the long-lived Prometheus plume taken by the Voyager 1, Galileo and New Horizons. The models that match the images have ash grains about a tenth of a millimeter across, similar to the volcanic glass beads erupted on the Moon billions of years ago. The plume's colors come mostly from much finer dust, so estimates based on color alone can miss most of the erupted mass. The eruption needs a few percent sulfur dioxide by mass, more than the magma itself can supply, so most of it must come from sulfur dioxide buried beneath the surface. Prometheus erupts enough ash to help bury Io's impact craters. A spacecraft flying through the plume with a collector like that of NASA's Stardust mission could bring about a gram of fresh Io material back to Earth, where laboratory analyses could reveal how Io and Jupiter's other moons formed and evolved.

## Key Points

1) A multi-stage explosive eruption model reproduces Voyager, Galileo and New Horizons images of Io's Prometheus plume
2) Plume pyroclasts are 36–123 µm across, like lunar glass beads; plume colors miss most of the erupted mass
3) A spacecraft flying through the Prometheus plume could return about a gram of pyroclasts to Earth.

# 1 Introduction

Multispectral imaging of the 150-km Orientale dark ring deposit on the Moon (Figure 1) shows that it is likely made of material similar to the quenched orange glass beads returned by the Apollo astronauts (Head et al., 2002; Zisk et al., 1977). On Jupiter’s moon Io, similar dark ring deposits are seen around active volcanoes with large vertical plumes. A dark ring deposit, similar in size to the Orientale dark ring deposit, is seen at Prometheus (Figure 1), an active volcano on Io with a large, vertical, dust-rich plume (McEwen and Soderblom, 1983) that has been observed by several spacecraft, first by Voyager 1 in 1979. The scales of the dark ring deposits on Io and the Orientale basin are similar.

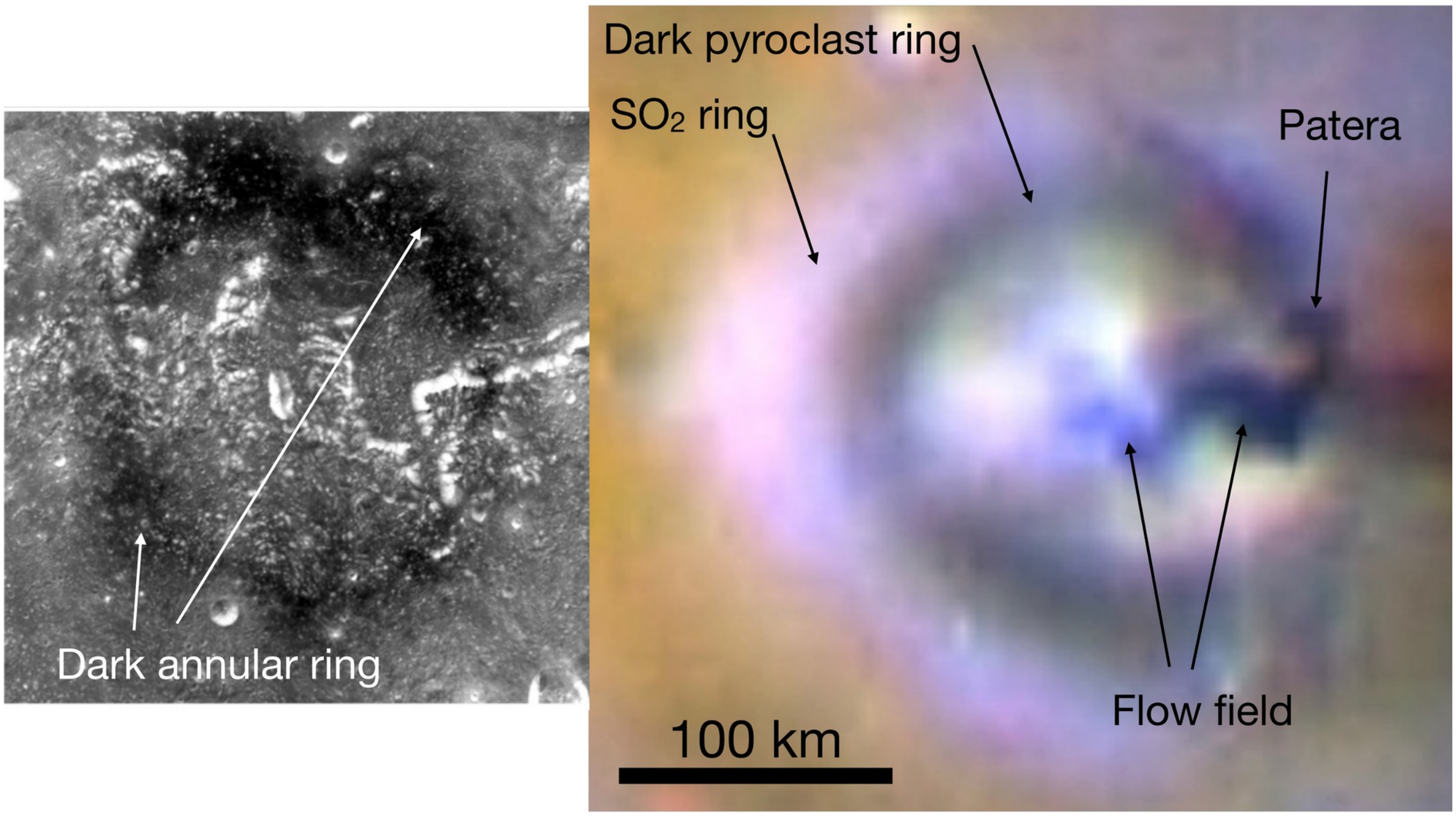

Figure 1. Left) Orientale dark ring deposit on the Moon (Clementine 750 nm images from orbits 203-204-205). Right) Prometheus on Io (Galileo-SSI, PIA00703). Both images are at the same scale.

Pyroclasts from ancient eruptions on the Moon are well understood because they have been extensively studied in the lab via returned samples from Apollo (e.g., Ni and Zhan, 2026). Ancient explosive eruptions on the Moon were likely driven by volatiles dissolved in lunar magmas (predominantly $H_2$ and CO under the reducing conditions of the Moon, with $H_2S$ and $S_2$ the dominant sulfur-bearing species, Renggli et al., 2017). Sulfur is abundant on Io’s surface. $SO_2$ and SO have been detected in Io’s tenuous atmosphere and in its plumes, so it is likely that sulfur-bearing species are the primary volatiles driving explosive eruptions on Io. The dark ring at Prometheus shown in Figure 1 is surrounded by a whitish ring that is likely condensed sulfur dioxide.

Io’s diameter and surface gravity (3643 km, 1.796 $m/s^2$) are similar to the Moon’s (3474 km, 1.625 $m/s^2$). Io's $SO_2$ atmosphere, although much denser than the present lunar exosphere, is still thin enough that pyroclasts larger than a few micrometers follow nearly ballistic trajectories once they decouple from the volcanic gas, so similar ballistics apply to the pyroclasts of plumes on Io and of ancient eruptions on the Moon. The gas in Io's plumes does interact with the atmosphere (e.g., McDoniel et al., 2017), which affects the gas flow and the finest particles but not the trajectories of the pyroclasts considered here. Evidence of ancient lunar eruptions constrains the energetics of pyroclasts in the plumes: the Orientale dark ring deposit, an annulus with an average radius of 77 km, records the ballistic range of the pyroclasts. Ejected at 45°, they would need a launch speed of 354 $m\ s^{-1}$ to reach the mean radius, and pyroclasts ejected vertically at that speed would rise 38 km (Head et al., 2002). Modern explosive eruptions on Io drive large vertical plumes that have been observed by Voyager, Galileo, Cassini, New Horizons, and Juno. These plumes are categorized as either: 1) large (300-400 km high), Pele-like, gas-rich plumes; or 2) smaller (50-120 km high), Prometheus-like, dust-rich plumes (McEwen & Soderblom, 1983). Deposits from plumes have recently been imaged by ground-based telescopes, which can show changes in eruptions (Davies et al., 2025).

The sizes and abundances of pyroclasts in Io plumes have important implications for processes and properties of Io’s surface. Deposition from volcanic plumes is an important resurfacing mechanism on Io (Geissler & Goldstein, 2007). Many of Io's lava flows are confined to paterae (Lopes et al., 2004), so plume deposits, which spread over areas hundreds of kilometers across, are likely the primary resurfacing mechanism. Some volcanoes, however, erupt extensive flow fields outside paterae. Prometheus is one: its plume rises from a lava flow field that has extended ~70 km west of its 1979 vent (McEwen et al., 1998; Section 1.1.2). An accurate estimate of the eruptive mass flux from Io plumes must be consistent with resurfacing rates required to bury impact craters. Pyroclasts and ices deposited from plumes over geologic timescales create the top-most layer of Io’s crust, which becomes compacted as the material is buried. Larger pyroclasts have higher thermal inertia and so will create an upper crust that will be able to stay warm longer when Io goes into Jupiter eclipse. The albedo of Io’s surface and other spectral properties depend on the particle size distribution as well. The porosities and permeabilities of Io’s crust, partially determined by the size distribution of pyroclasts, affect how volatiles may be incorporated into dikes, enhancing explosive eruptions. Recent measurements of Io’s surface with Juno’s microwave radiometer show that the upper crust has a density of 700 to 1100 $kg/m^3$ (Brown et al., 2026), similar to terrestrial silicic tephra and basaltic scoria deposits, and implying a porosity of 62-76% if the rock density is similar to that of basalt (2900 $kg/m^3$).

The eruptive mass flux and pyroclast size distribution of the pyroclasts in the Prometheus plume will also constrain the nature and mass of material returned by a sample-return mission like that described by Davis et al. (2024). The sizes and spatial density of the pyroclasts also determine the impact hazard to a spacecraft flying through the plume (Lorenz, 2015), and therefore the flythrough altitude and shielding required (Section 4.4). Laboratory studies of volcanic glass beads returned by the Apollo astronauts have yielded unique insights into the Moon’s interior and deep past. For example, water was discovered in fluid inclusions inside lunar glass beads using microanalytical techniques developed years after the samples were returned (Hauri et al., 2011). Analyses of similar materials from Io, e.g., captured and returned to Earth using techniques employed in NASA’s Stardust mission (Davis et al., 2024), would yield insights into Io, the Jupiter system, and the Solar System not achievable with remote-sensing measurements (Section 5).

In this paper, we develop an explosive eruption model for the large vertical plumes on Io. Using spacecraft observations of the Io’s Prometheus plume, we derive the mass fraction of $SO_2$ (both dissolved in and mixed into the magma) that is driving the Prometheus plume, as well as the total eruptive mass flux (equivalently, the column density of pyroclasts), and the size distribution of pyroclasts in the plume.

## 1.1 Evidence for a High Concentration of Large Pyroclasts in Io’s Prometheus Plume

Io’s dusty, Prometheus-type plumes are often described as low-mass eruptions of $SO_2$ gas carrying a small load of sub-micrometer particles (e.g., Geissler and McMillan, 2008; Jessup and Spencer, 2012). In this section we review evidence that the Prometheus plume, and by extension other dusty plumes on Io, carries pyroclasts that are both large (>10 μm across) and abundant (most of the erupted mass), yielding a high eruptive mass flux.

### ***1.1.1 UV and Visible Observations Are Insensitive to Large Pyroclasts***

Previous estimates of particle size and eruptive mass flux for Io plumes have relied on how the light that the plumes scatter, or remove from a beam, varies with wavelength in the ultraviolet and visible. Geissler and McMillan (2008) measured sunlight reflected by the plumes in Galileo Solid State Imaging (SSI) data. The Prometheus plume grows steadily fainter from 410 nm to 756 nm, so it is blue in reflected light, as are most dusty plumes on Io. Particles 160–240 nm in diameter best explain this, although the variation with scattering angle predicted for such particles was not seen. Jessup and Spencer (2012) instead derived particle sizes of 35–120 nm in the Pele plume from its extinction between 260 and 330 nm measured by the Hubble Space Telescope (HST), and dust-to-gas mass ratios of 0.006–0.25 in the Tvashtar, Pele, and Pillan plumes. Both analyses assumed Mie scattering by particles comparable to or smaller than the wavelength.

These methods are insensitive to particles much larger than the wavelength. Such particles intercept light in proportion to their geometric cross-section, independent of wavelength (Bohren and Huffman, 1983), and so add no color signature. The dust extinction per unit mass decreases inversely with size, so a given mass of 10-μm pyroclasts intercepts far less light than the same mass of 200-nm particles. A plume can therefore carry a large mass of such pyroclasts with little effect on its observed brightness and color. Lorenz (2015) made the same point for the Pele plume: the population of particles tens of μm in diameter allowed by the proposed vent model “would be optically invisible (and thus cannot be excluded by optical observations).” The sub-micrometer particles seen in HST and Galileo observations are likely sulfurous condensates that form from the plume gas as it cools (e.g., Howell et al., 1984), and therefore follow the gaseous envelope.

Previous in-situ dust measurements also sample only the smallest particles. The dust that escapes Io to form the Jovian dust streams consists of grains ~10 nm in diameter and dominated by NaCl (Postberg et al., 2006). On its August 2001 flyby over Io's north polar region, about a day after the Thor plume was imaged erupting in the same hemisphere, the Galileo plasma instrument detected cool ions with masses of 500–1000 amu. Frank and Paterson (2002) interpreted these ions as charged clusters of ~10 $SO_2$ molecules condensed from volcanic gas. On a flyby at 892 km altitude, far above the tops of dusty Prometheus-type plumes, the Galileo dust detector counted only four grains ≥1 μm (Krüger et al., 2003). These results do not constrain large pyroclasts in Prometheus-type plumes. A particle launched at <600 m/s, as in Prometheus-type plumes, rises no higher than ~100 km before falling back to the surface, so it can neither reach the altitude of such a flyby nor escape Io.

### ***1.1.2 Io’s Resurfacing Rate Requires High-Mass Plumes***

Significant amounts of large silicate pyroclasts in Io plumes, and hence large eruptive mass fluxes, are required to explain an important feature of Io’s surface: its lack of impact craters. At Prometheus, McEwen et al. (2000) estimated that the minimal areal coverage rate of lava from Prometheus was 5 $m^2$/s, but new lava was erupting onto old flows rather than expanding the flow field. However, recent observations by Juno showed new flows expanding the flow field (Perry et al., 2025). Globally, many lava flows are confined to paterae (Lopes et al., 2004), and even unconfined flow fields such as Prometheus's can resurface their own area, while plume fallout is distributed over rings hundreds of kilometers across. The tephra-like density of large fractions of Io’s crust as measured by Juno (Brown et al., 2026) could be formed by pyroclast deposits from plume fallout (though the pyroclast impact speeds on Io are higher than on Earth, possibly yielding a different bulk density than terrestrial tephra).

The long-lived Prometheus plume, as the canonical dusty plume on Io, should have an eruptive mass flux that accounts for Io’s resurfacing rate (Geissler et al., 2004). Johnson and Soderblom (1982) derived a resurfacing rate of at least ~1 mm/year, or 1300 $m^3$/s or ~$4 \times 10^6$ kg/s assuming lava with density 2900 $kg/m^3$, and the lunar cratering rate (this is a lower bound, required to erase impact craters). Updated cratering rates from Nesvorný et al. (2023) yields a resurfacing rate of at least 1-5 mm/year or ~$4 \times 10^6$ kg/s to $2 \times 10^7$ kg/s. Voyager, Galileo, and Juno each observed ~10 simultaneously active plumes on Io (Strom et al. 1981; McEwen et al. 1998; Ravine et al. 2025). Using Prometheus as the prototype: the bright white ring around the Prometheus plume has a radius of 144 km, enclosing an area of $6.5 \times 10^{10}$ $m^2$. The 10 active plumes then cover an area of $6.5 \times 10^{11}$ $m^2$, which is 1/64 of Io’s surface area. Within active deposits, material must therefore accumulate at ~64–320 mm/yr which corresponds to a plume eruptive mass flux of at least $4 \times 10^5$ kg/s to $2 \times 10^6$ kg/s. This estimate assumes that plumes alone resurface Io; any contribution from lava flows lowers it. The eruptive mass fluxes we derive for Prometheus (Section 3.6) meet this lower bound in 1979, and the range allowed in 1996–2007 extends above it. The absence of impact craters $>5$ km in Galileo’s near-global imaging implies a crater-retention time of $<10^5$–$10^6$ yr (Johnson et al. 1979; Zahnle et al. 2003). Plume sites must also relocate at timescales faster than $10^5$–$10^6$ yr so that their deposits cover all of Io’s surface within the crater-retention time.

### ***1.1.3 Brightness Profiles and Colors of Dusty Plumes Require Large Pyroclasts and a High Eruption Rate***

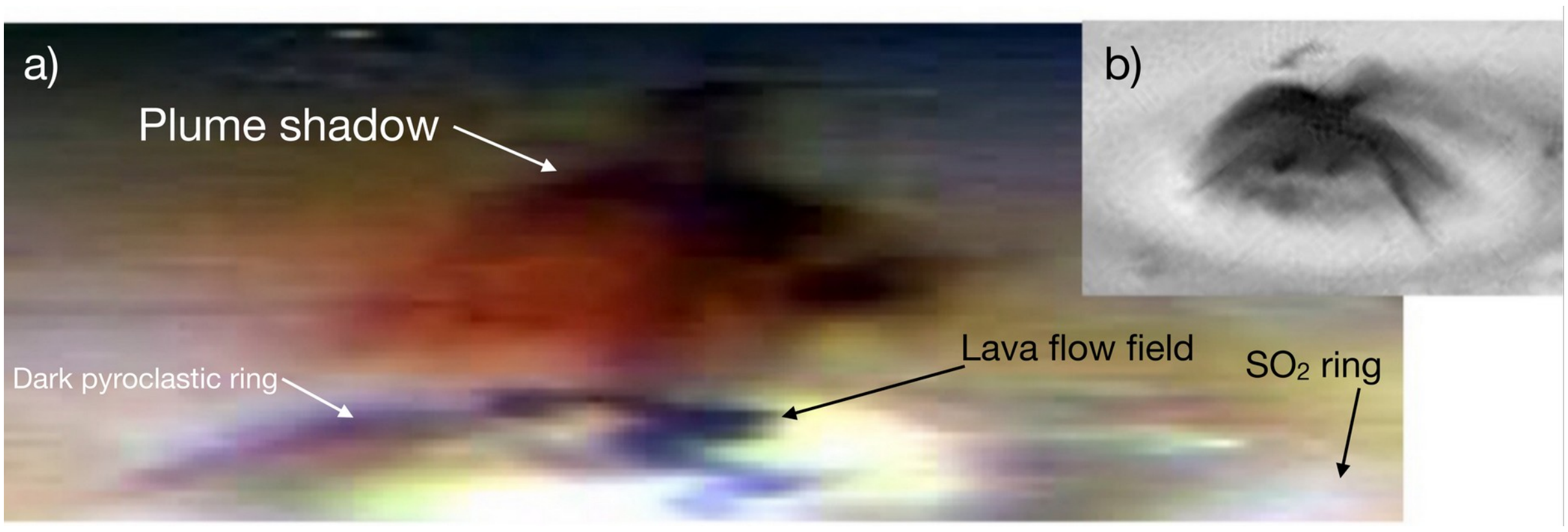

Figure 2. a) The shadow of the Prometheus plume on Io’s surface, Galileo image PIA00703, compressed vertically by the cotangent of the solar zenith angle to simulate a profile view of the optically thick region of the plume. b): Oblique image of Prometheus from Voyager FDS 16375.2 (Figure 11 “Plume 3” in Strom et al. 1981) showing axial asymmetry and optically thick arms reaching down far below the canopy.

The Prometheus plume has appeared optically thick in Voyager and Galileo images, indicating a high concentration of dust is incorporated in the plume. In the Galileo image PIA00703 (28 June 1997), the Prometheus plume casts a reddish shadow on Io's surface, with a dark central "finger" and a fainter, asymmetric "mushroom" around it (Zhang et al., 2004). We compressed the shadow by the cotangent of the solar zenith angle to approximate a side view of the part of the plume that blocks sunlight (Figure 2a). Because Io's surface curves away beneath the shadow, this overestimates heights above ~30 km, and parts of the plume above ~52 km cast no shadow on the surface. Fits to a limb image taken a day earlier (C9; Section 3.2) give optical depths along the plume axis of ~3 in violet and ~1.5 in red at 25 km, so the central column is optically thick, but more so at short wavelengths. This is consistent with the reddish shadow, with ~ 0.2-µm fines (Geissler and McMillan, 2008) supplying most of the violet extinction. Zhang et al. (2004) instead assumed an optically thin plume and concluded that nanometer-sized particles dominate the shadow. Voyager 1 saw a spider-shaped, axially asymmetric plume 18 years earlier, with dark ejection arms (Strom et al., 1981; Figure 2b). Fits to Voyager limb images from 5 March 1979 give optical depths above 1 along the axis up to ~60 km, so much of the plume may be optically thick at times.

Other visible-light observations of Prometheus and other Io plumes show brightness patterns that are consistent with pyroclasts larger than a few µm. James and Wilson (1998) reproduced the decrease in brightness with height above the Prometheus vent with a ballistic model of silicate particles 100 µm in diameter, a size based on lunar samples, erupted uniformly within 55° of the vertical at 100 $m^3$ $s^{-1}$. A tenfold higher flux, or the addition of 33% by mass of 1-µm condensates, made the plume too opaque and its brightness too uniform with height. For particles larger than the wavelength, the opacity depends on the ratio of flux to diameter, so smaller particles (e.g., 10 µm) at a proportionally lower flux would give a similar profile. The profile therefore constrains the flux divided by the diameter, and not the diameter by itself. Cataldo et al. (2002) used plume heights and sulfur and silicate deposit radii to show that silicate particles are likely to be abundant in the Pele and Pillan plumes, with sizes from 10 µm to hundreds of µm. Zhang et al. (2004) simulated nm-sized particulates in the Pele plume but point out that larger µm-sized particles likely explain the brightness near the Pele vent in Voyager images. They suggest there are two types of particles in the Pele plume: nm-sized, and a larger population 5–10 µm in size. Optical ballistic models of the Prometheus plume require eruption rates of ~$1.6 \times 10^7$ kg/s for particles 0.2 mm in diameter (Wilson and Head, 1981a) and ~$3 \times 10^5$ kg/s for particles 0.1 mm in diameter (James and Wilson, 1998; 100 $m^3$ $s^{-1}$ at 2900 kg $m^{-3}$). The colors of the plumes also point to two particle populations. In reflected light, most dusty Io plumes are blue (Geissler and McMillan, 2008), as expected for sub-micron particles. In Voyager 1 images the Loki plume had a central core, seen in visible light, surrounded by a much larger envelope that scattered preferentially in the ultraviolet. Strom et al. (1979) attributed the core to dark pyroclastic ejecta and the envelope to extremely fine particles or gas, and Collins (1981) found that the inner 50 km of the plume reflected most strongly at long wavelengths, consistent with particles 1–1000 µm in size concentrated near the source. The reddish shadow of the Prometheus plume (Figure 2a) has a different origin: it is sunlight transmitted through the plume, from which sub-micron particles have scattered out the blue light.

#### *1.1.4 Plume Deposit Geometry Requires Large Pyroclasts*

Particles small enough to follow the gas erupted in an Io dusty plume are carried with it to the outer edge of the plume, while large particles decouple from the gas near the vent and land closer to it. At Prometheus, the dark, likely pyroclastic ring lies inside the white ring of likely $SO_2$ (Figure 1), as expected if large pyroclasts decouple from the plume gas (Section 3.7). The gaseous envelopes of some Prometheus-type plumes reach altitudes 3 times higher than the dust portion of the same plume, but the sizes of the plume deposits are consistent with ballistic trajectories of the shorter dust plume, not the higher gas plume (Geissler and McMillan, 2008). Nanometer to sub-µm dust may be entrained in the larger gaseous envelope of the plume, but this is not the material responsible for the dark plume deposits.

#### *1.1.5 The 0.9-µm $Fe^{2+}$ Feature in Dusty Plume Deposits Is Explained by Deposits of Large Silicate Pyroclasts*

Dark diffuse deposits laid down by Io plumes appear to contain silicates more than 1 µm in size. The dark materials on Io’s surface show a shallow absorption feature at 0.9 µm, which is absent in the red, yellow, green, and white surface materials (Geissler et al., 1999).

This feature is consistent with the $Fe^{2+}$ crystal-field absorption seen in silicate minerals such as pyroxene (Adams, 1974). In 1997, the Prometheus-type plume at Pillan covered part of Pele’s red ring with a black deposit ~245 km in radius (Geissler et al., 2004; Geissler & McMillan, 2008). Galileo multispectral images show that the dark deposits at Pillan are 3–8% darker at 0.89 μm than at 0.76 and 0.97 μm (Geissler et al., 2000, 2004). The same absorption was seen in the dark deposits at the center of Pele’s ring (Geissler et al., 2000). Fine silicate particles less than 1 μm would create bright deposits, not dark deposits, because reflectance increases and absorption bands weaken as grain size decreases toward the wavelength (Adams & Filice, 1967; Mustard & Hays, 1997; Hapke, 2012). Fine opaque grains like Fe-Ti oxides (e.g., ilmenite) or Fe-sulfides can make dark deposits, but they suppress rather than produce the 0.9 μm absorption (Nash & Conel, 1974). A mixture of fine silicates and opaques in the right proportion may be able to explain the observations. Alternatively, and more simply, silicate pyroclasts significantly larger than 1 μm can explain the dark deposits with a 0.9 μm absorption. Analogs of lunar volcanic glasses measured in the lab show absorptions near 0.9 μm (Cannon et al., 2017; Pieters & Tompkins, 2005), and dark pyroclastic deposits on the Moon show $Fe^{2+}$ absorptions (Gaddis et al., 1985; Head et al., 2002). However, coatings of sulfur-bearing ices on Io pyroclasts complicate the spectral interpretations (Carlson et al., 1997; Douté et al., 2001; Geissler et al., 2001).

### *1.1.6 Explosive Eruptions on Io and the Moon Produce Coarse Pyroclasts*

On the Moon, ancient pyroclastic eruptions produced the volcanic glass beads returned by Apollo 15 and 17, which are tens of micrometers across: 10, 40, and 160 μm at the 5th, 50th, and 95th percentiles (McIntosh et al., 2024). Io’s surface gravity is similar to the Moon’s, and neither body has a substantial atmosphere, so similar processes likely govern their explosive, volatile-driven eruptions.

On Io, Galileo observed the explosive disruption of silicate magma directly. In November 1999 a fire fountain of lava reached 360-900 m in height along a ~25-km-long fissure at Tvashtar Catena (McEwen et al., 2000; Geissler et al., 2004). Lava clots at least mm in size are required to explain the incandescence of the lava fountains (100-μm and smaller particles radiatively cool too fast, which would make the incandescent lava curtain appear too short) (Keszthelyi et al., 2007; Wilson and Head, 2001).

### *1.1.7 A Gas-Dominated Vent Model Sets a Lower Bound on Pyroclast Column Density*

Lorenz (2015) estimated the maximum size and number of particles launched by the Pele plume to evaluate the hazard to a spacecraft flying through it. Rather than a full nozzle model, Lorenz (2015) used an energy balance for particles accelerated by gas expanding from a choked vent, where the flow speed equals the sound speed. He adopted a vent pressure of 5 Pa, conservatively higher than the 0.6–2 Pa inferred from the $S_2/SO_2$ ratio measured by HST (Zolotov and Fegley, 2000). He also assumed a vent width of 5 km, a gas temperature of 1440 K, and a dust-to-gas mass ratio of 0.1, near the upper limit for which the model holds. This dust-to-gas ratio is consistent with the HST observations of sub-micrometer particles by Jessup and Spencer (2012), but not with the abundant large pyroclasts proposed in Section 1.1.6. Lorenz (2015) found maximum particle sizes of 25 μm at 300 km altitude and 70 μm at 100 km. For 70-μm particles, Lorenz (2015) quotes 4000 particles $m^{-2}$ $s^{-1}$ launched from the vent. We note that this is in error: with the constants and values given in Lorenz (2015), Equation 3 in that paper yields $2.1 \times 10^6$ particles $m^{-2}$ $s^{-1}$. This corresponds to an eruptive mass flux of ~$3 \times 10^5$ kg $s^{-1}$. For comparison, Kieffer et al. (2000) estimated a Prometheus plume eruptive mass flux of $5 \times 10^6$ kg/s by assuming a “choked” flow of material at the sound speed through a 20-m-wide conduit.

At an altitude of 100 km, the corrected eruption rate corresponds to $2.5 \times 10^6$ pyroclasts per $m^2$. A Stardust-sized collector of area 0.1 $m^2$, flown through the Pele plume at 100 km, would collect 130 mg of pyroclasts in this model. A higher dust/gas ratio than 0.1 would likely violate the assumptions of the Lorenz (2015) eruption model, but we can take this 80 mg per 0.1 $m^2$ estimate as a conservative lower bound of Pele’s dust column density at 100 km. As a gas-rich plume, Pele likely has a lower column density of pyroclasts than a dust-rich plume like Prometheus.

## 1.2 Previous Plume Models for Prometheus

The $SO_2$ deposits and bright streaks at the edges of the lavas at the Prometheus volcano are clearly the result of lava advancing over old volatiles deposits and remobilizing them, but this process is unlikely to generate large vertical plumes >50 km in height (Milazzo et al., 2001). In the geologically unlikely case where all the edges of a circular, uniformly radially advancing lava sheet were crossing old volatile deposits, small plumes may be generated at the edges of the flow. However, the main Prometheus plume is likely generated by a different mechanism. The location of the Prometheus plume moved ~70 km to the west between Voyager and Galileo observations (McEwen et al., 1998), and then appeared to move back to the east, closer to the Voyager location, by the time of the Juno observations (Lopes et al., 2025) This back-and-forth movement of the plume is inconsistent with a plume formed by a lava flow advancing over volatile deposits. Recent ground-based observations of a bright red streak at the northeast corner of the lava flow changing orientation (Davies et al., 2025) may be a result of variability in these types of smaller plumes at the edge of the lava flow.

Kieffer et al. (2000) proposed a model of the Prometheus plume where $SO_2$ is mobilized under the flow instead of at its edges. The $SO_2$ vapor is then channeled to a "rootless" vent feeding the plume. This rootless vent is not necessarily located near the true vent feeding the flow itself. This model can explain how the location of the Prometheus plume moved to the west then back to the east between Voyager, Galileo, and Juno (Lopes et al., 2025). The rootless vent model erupts material from a “boundary-layer slurry” of volatile fluids and silicates.

In Section 3.8 we show that a boundary-layer slurry of melted $SO_2$ frost, buffered near its boiling temperature beneath the flow, lacks the enthalpy to launch pyroclasts to the observed height of the Prometheus plume, whatever its $SO_2$ content. A rootless conduit could power the plume only if molten lava were fragmented and mixed into the conduit, in which case the eruption is physically equivalent to the model presented here and the pyroclast size distributions derived below would apply.

# 2 Methods

## 2.1 Observations of the Prometheus Plume

We use 16 limb views of the Prometheus plume imaged by Voyager 1, Galileo, New Horizons, and Juno between 1979 and 2024 (Table 1, Figure 3). The sunlit plume (incidence angle: 5–81°) is resolved above Io's limb in each observation. The observations cover phase angles from 6° to 151° and pixel scales from 3.6 to 23 km. The three JunoCam views (2024) serve only as a consistency check: JunoCam is not a photometrically calibrated instrument (Section 2.1.4). The images are used in two ways: (1) In each of the 16 views we fit the plume's brightness pixel by pixel, which gives its shape, height and column (Section 2.5). (2) Where the plume was imaged through several filters at nearly the same time, the ratios of its mean brightness between filters give its color, which limits the mass fraction of fine particles (assumed to be 0.2 µm $SO_2$ condensates, per Geissler and McMillan, 2008) in the plume (Section 2.5.1). These color frames are the Voyager 1 sequence of 1979-03-04 (UV, violet, blue, clear, green and orange), the violet, green and red frames taken with the Galileo G8, C9 and E11 views, and the JunoCam blue, green and red channels of PJ60 and PJ62. The Galileo G2 and C22 views and the New Horizons LORRI images have no usable color information of their own, so they use the fines fraction allowed by the G8 colors (G2) or the E11 colors (C22 and New Horizons).

### *2.1.1 Voyager 1 (1979)*

We fit four narrow-angle frames of the Prometheus plume pixel by pixel with our plume models. Two are the clear-filter frames of the 1979-03-05 mosaic (C1637748 and C1637750, 96 s apart; 3.6 km/px; phase 6°). The other two are the clear and violet frames (C1635436 and C1635438) of the 1979-03-04 color sequence (15 km/pixel; phase 8°). That sequence also gives the 1979 plume color, from its UV, violet, blue, clear, green and orange frames (C1635432–42, all taken within 10 min; Section 2.5.3). These colors limit the fines fraction for all four Voyager views. Filter responses (vidicon × optics × filter) are those of the Voyager 1 narrow-angle camera (Danielson et al., 1981, Table 4).

### *2.1.2 Galileo (1996–1999)*

We fit six violet-filter SSI frames pixel by pixel: two from G2 and one each from G8, C9, E11 and C22 (9–19 km/px; phase 47–102°). For G8, C9 and E11 the plume color comes from the violet, green and red frames taken with them, which we calibrated and measured ourselves, and limits the fines fraction for those three views (Section 2.5.1). The C22 color frames give only a lower limit and the G2 frames are violet only, so C22 uses the E11 range and the two G2 frames use the G8 range. The other Galileo SSI images of Prometheus are not fitted:

- In seven images of Prometheus, the vent is on the night side, and only the plume above Io's shadow is lit: G2 s0359402500 and s0359653300, E6 s0383600826, G8 s0394435001, C9 s0401876300, E11 s0420789285 and C21 s0506492200.
- In three images the vent is sunlit but seen from nearly overhead (emission 6–20°), so the plume lies against the disk: C3 s0368558239, E4 s0374575922 and C9 s0401863204.
- In G2 s0359736542 (emission 101.9°) the vent is 12° behind the limb, and the lowest row we can fit lies ~60 km above the vent, so the column is not observed where most of the pyroclast mass is expected to be.
- The green, red and near-infrared frames of the G8, C9, E11 and C22 color sets are used only for the plume colors (Section 2.5.1).

Two further C22 violet frames serve only as checks (Section 2.5.4) and are not in Table 1: s0512466924, taken 90 min before s0512475823 with the vent 7° behind the limb (emission 97.0°; lowest fitted row 42 km above the vent, compared to 31 km for s0512475823), and s0512475824, a replicate crop of the plume region from the same exposure as s0512475823, returned with a smaller compression.

### *2.1.3 New Horizons (2007)*

We fit one LORRI frame pixel by pixel from each of the three sequences that show the plume: 2007-02-28 (phase 102°) and two on 2007-03-02 (phase 150–151°). On 2007-03-02 we use the longest exposure in which Io's disk is not saturated. On 2007-02-28 we use the 75-ms frame lor_0034966580 (released as PIA09248), in which Io's dayside is saturated. Its pointing is taken from the 20-ms frame of the same sequence, 3 s earlier. The calibration pipeline removes the readout smear column by column from the image itself, so the smear is under-removed in CCD columns that cross saturated pixels; we leave those columns out (49 fit pixels near the limb with none on the plume, which lies in columns clear of the saturated disk). Its plume is 0.95 (0.92–0.97) times as bright as in the 20-ms frame, Jupiter-lit terrain on Io's night side is 0.97 times as bright, and its sky noise is 2.2 times lower. LORRI has no color filters, so these views use the fines fraction allowed by the Galileo E11 colors, measured at 102°, the phase of the 2007-02-28 frame; this assumes that the fines fraction did not change after 1997 (Section 2.5.1). In the 2007-02-26 sequence (phase 31°) the plume sits in the halo of light scattered from Io's sunlit disk (about 0.06 in I/F at 20 km above the limb). We remove this halo with the background used for the other New Horizons frames (one level per pixel row plus a linear slope along the limb; Section 2.5.3). The plume is then visible up to about 50 km above the limb in both frames that we fit, one of 20 ms and one of 3 ms. Io's disk is saturated in the 20-ms frame, so we leave out its CCD columns that contain saturated pixels, as for 2007-02-28. Because the vent is 7° in front of the limb, the lowest usable row is 34 km above the vent, and the images are too noisy to constrain the plume shape. We therefore do not use these frames for columns, only to test the phase function (Section 2.5.2).

### *2.1.4 JunoCam (2024)*

We fit the red framelets of the Prometheus limb frames of perijoves 60 and 62 (two frames, 61 s apart) listed by Ravine et al. (2025, Table 4) pixel by pixel (14–23 km/px; phase 94–103°). The blue and green framelets of the same frames give the plume color, which limits the fines fraction for each view. Three further frames from the list in Ravine et al. (2025) are not used: in PJ53 most of the plume lies in Io's shadow; in PJ55 the vent is behind the limb and light scattered from Io's limb overlies the plume; PJ64 (33 km/pixel) shows the plume only a few pixels across, has poor signal/noise, and different color ratios from the other views of Prometheus. JunoCam was built for outreach (Hansen et al., 2017), and its color response has declined in flight by an estimated 22% (red), 45% (green) and 62% (blue) relative to pre-flight calibration, a change attributed to radiation darkening of the optics (Ravine et al., 2025, Section 2.1). It carries no calibration target with which to track this change. We put JunoCam’s red channel on the Galileo and LORRI scale using Io's disk and correct its colors against Galileo (Sections 2.1.5 and 2.5.3), but use the JunoCam views only as a consistency check (Section 3.3), not in the results.

### *2.1.5 Calibration*

The Voyager frames are PDS GEOMED products ($I/F = DN \times 10^{-4}$). The Galileo frames are raw PDS images, calibrated to radiance with ISIS3 (`gllssical`) and converted to I/F with the violet-filter conversion factor and the heliocentric distance. The New Horizons frames are PDS calibrated LORRI images (1×1 mode), converted to I/F as $I/F = \pi (DN/t)/RSOLAR \times r^2/F_\odot$ where DN is the calibrated pixel value, t the exposure time (s), RSOLAR the camera's responsivity to a solar spectrum, r Io's heliocentric distance (AU), and $F_\odot = 176$ erg $cm^{-2}$ $s^{-1}$ $Å^{-1}$ the solar flux at 1 AU (Weaver et al., 2020). We use $RSOLAR = 2.349 \times 10^5$ from the 2016 in-flight calibration (Weaver et al., 2020, Table 2; absolute accuracy ~2% for solar-type spectra, sensitivity stable to ~1% since launch) instead of the $2.664 \times 10^5$ in the headers of the PDS Jupiter data set, and add 0.6 ms to the exposure times of the Jupiter-flyby frames (Weaver et al., 2020). Together these raise the I/F by 12–13% for our 75–82 ms frames. On Io's disk at matched geometry the recalibrated LORRI agrees with Galileo SSI to 1–3%. For JunoCam we use the raw framelets (EDR; strips of the image in one filter). The camera compresses the pixel values to 8 bits with a square-root-like table; we convert them back to linear DN with that table. We then convert DN to I/F, filter by filter, with the DN-to-I/F factor measured from the calibrated product (RDR) of the same flyby, scaled by exposure time. The red values are then multiplied by 1.68, the factor that brings JunoCam's red filter to Galileo's red-filter brightness of Io's disk at matched geometry. The blue and green framelets are used only for the plume's blue/red and green/red ratios, which we multiply by 1.41 and 1.32 from the same kind of comparison (Section 2.5.3). Band centroids (Table 1) are response-weighted for a flat reflector in sunlight.

**Table 1.** The limb views of Prometheus. Panel letters refer to Figure 3.

| Panel | Image | Time (UTC) | Filter (centroid) | Exposure (ms) | Range ($10^3$ km) | Scale (km/px) | Phase (°) | Emission (°) | Incidence (°) | Fit pixels | Noise $\sigma$ (I/F) | On-axis I/F, 50 km |
|---|---|---|---|---|---|---|---|---|---|---|---|---|
| *Voyager 1 ISS narrow-angle camera* | | | | | | | | | | | | |
| a | C1635436 | 1979-03-04 08:14:12 | clear (476 nm) | 120 | 1946 | 15.3 | 8.0 | 85.6 | 77.7* | 324 | 0.023 | 0.089 |
| b | C1635438 | 1979-03-04 08:15:47 | violet (413 nm) | 720 | 1946 | 15.3 | 8.0 | 85.4 | 77.4* | 324 | 0.017 | 0.083 |
| c | C1637748 | 1979-03-05 02:47:48 | clear (476 nm) | 180 | 450 | 3.6 | 6.1 | 84.4 | 79.8 | 2348 | 0.033 | 0.097 |
| d | C1637750 | 1979-03-05 02:49:24 | clear (476 nm) | 180 | 450 | 3.6 | 5.9 | 84.7 | 80.0* | 4848 | 0.020 | 0.11 |
| *Galileo SSI* | | | | | | | | | | | | |
| e | s0359722942 | 1996-09-05 05:15:44 | violet (400 nm) | 196 | 1845 | 18.7 | 73.5 | 81.9 | 8.5 | 154 | 0.0063 | 0.066 |
| f | s0359729642 | 1996-09-05 06:23:29 | violet (400 nm) | 196 | 1872 | 18.9 | 74.0 | 91.9 | 18.0 | 132 | 0.021 | 0.069 |
| g | s0394505123 | 1997-05-07 10:42:13 | violet (400 nm) | 196 | 986 | 10.0 | 86.2 | 91.2 | 5.2 | 574 | 0.023 | 0.10 |
| h | s0401785407 | 1997-06-27 13:33:38 | violet (400 nm) | 396 | 818 | 16.5 | 47.1 | 84.2 | 37.2 | 200 | 0.013 | 0.062 |
| i | s0420730085 | 1997-11-07 14:05:29 | violet (400 nm) | 396 | 916 | 9.3 | 101.8 | 82.0 | 19.8 | 660 | 0.015 | 0.096 |
| j | s0512475823 | 1999-08-13 18:56:21 | violet (400 nm) | 396 | 1583 | 16.0 | 96.2 | 86.9 | 10.2 | 200 | 0.0066 | 0.034 |
| *New Horizons LORRI* | | | | | | | | | | | | |
| k | lor_0034966580 | 2007-02-28 11:04:22 | unfiltered (601 nm) | 75.0 | 2486 | 12.3 | 102.4 | 88.0 | 14.7 | 2892 | 0.00013 | 0.0094 |
| l | lor_0035136929 | 2007-03-02 10:23:31 | unfiltered (601 nm) | 82.0 | 4599 | 22.8 | 150.1 | 94.5 | 55.7 | 833 | 0.00011 | 0.028 |
| m | lor_0035140199 | 2007-03-02 11:18:01 | unfiltered (601 nm) | 79.0 | 4606 | 22.8 | 150.8 | 87.5 | 63.4 | 838 | 0.00012 | 0.022 |
| *Juno JunoCam* | | | | | | | | | | | | |
| n | JNCE_2024100_60C00049_V01 | 2024-04-09 04:48:51 | red (676 nm) | 6.4 | 21.2 | 14.2 | 103.3 | 86.9 | 81.4 | 2354 | 0.00047 | 0.0038 |
| o | JNCE_2024165_62C00102_V01 | 2024-06-13 15:54:06 | red (676 nm) | 6.4 | 33.7 | 22.7 | 93.9 | 91.9 | 76.3 | 861 | 0.00053 | 0.0035 |
| p | JNCE_2024165_62C00103_V01 | 2024-06-13 15:55:07 | red (676 nm) | 38.4 | 33.0 | 22.3 | 93.9 | 94.8 | 76.5 | 897 | 0.00030 | 0.0031 |

Range is to Io's center, from the PDS labels and the geometry index. For Voyager it is the OPUS raw resolution divided by the narrow-angle IFOV; for New Horizons and JunoCam it comes from SPICE.

Scale is the sky-plane pixel scale used in the fit.

Phase, emission and incidence are at the vent of each epoch (Voyager, Galileo and New Horizons 1.5°S, 153.0°W; JunoCam 1.5°S, 152.0°W; see Section 2.1.6). Emission and phase are the values used in the fits. Voyager and Galileo incidence: spherical Io, from the sub-solar point of each frame in the geometry index (OPUS).

* Incidence estimated by moving C1637748's sub-solar point with Io's rotation.

Fit pixels are the pixels more than max(7 km, one pixel) above the limb within the fitted window ($|x| \leq 200$ km for Voyager and Galileo, 450 km for New Horizons and JunoCam).

Noise is the robust scatter of the background-subtracted sky far from the plume.

On-axis I/F is the highest background-subtracted pixel within 30 km of the axis in the row 50 km above the vent.

JunoCam I/F include the ×1.68 cross-calibration.

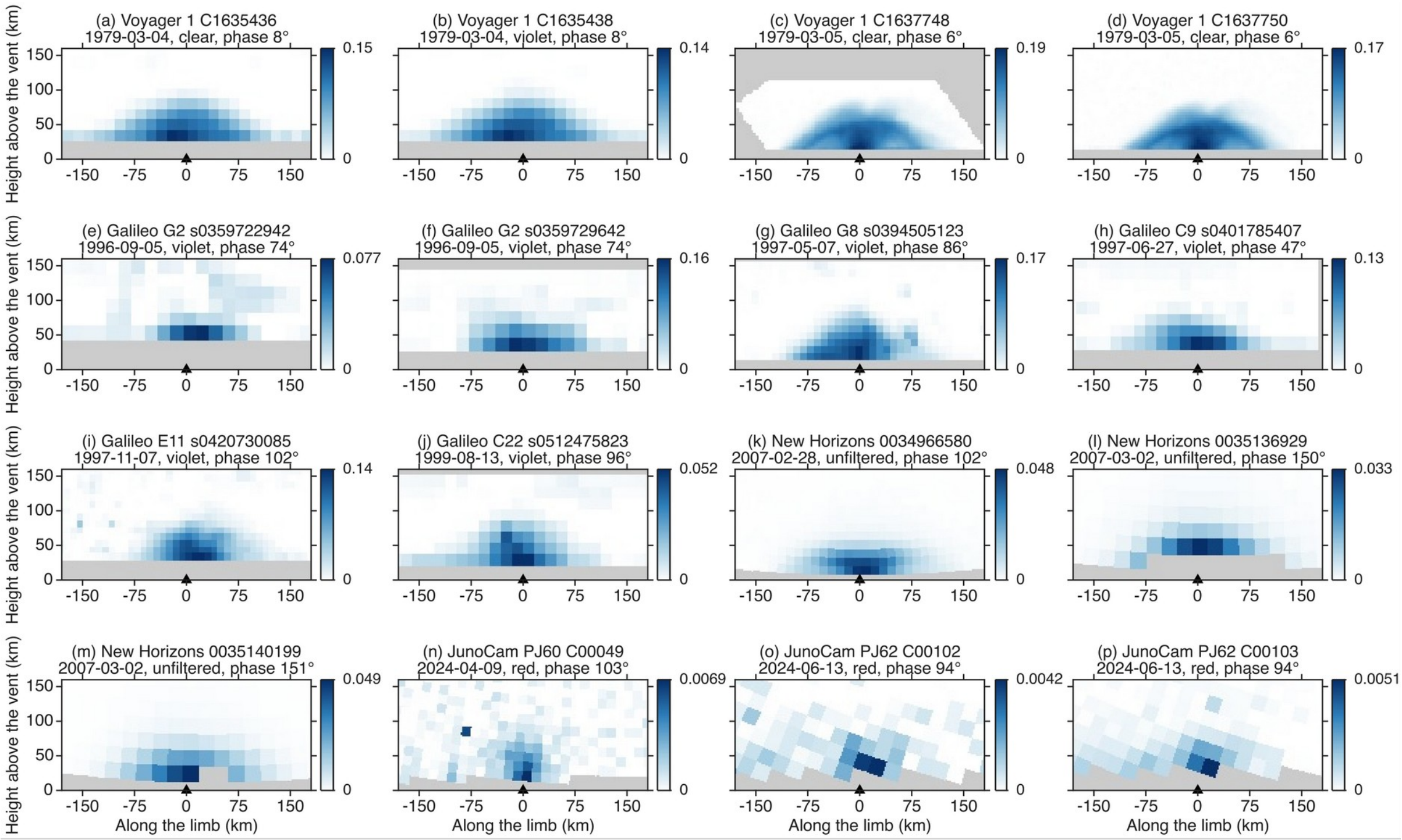

Figure 3. The 16 limb views of Prometheus used in this study, ordered by date. Each panel shows the pixels used in the fit on a sky-plane grid aligned with the limb: distance along the limb from the plume axis against true height above the vent, $z = [(R + y)/\cos \delta] - R$, the conversion used in the fits (Section 2.5.2; the triangle marks the vent). Color is the I/F above a background fitted to the pixels far from the plume ($|x| > 150$ km for Voyager and Galileo, $> 250$ km for New Horizons and JunoCam), with the same form as in the fit: a plane, or a level per pixel row plus a linear term along the limb. Each panel has its own color scale, from 0 to its 99.5th percentile near the plume. Every pixel keeps its own size and orientation on the sky; the JunoCam frames are tilted to the limb. Gray: no data, either rows less than max(7 km, one pixel) above the limb, which are left out of the fits (the lowest fitted row is 10–55 km above the vent, depending on the view), or outside the frame's cut-out. JunoCam I/F include the ×1.68 cross-calibration. Image IDs and geometry are listed in Table 1.

### *2.1.6 Geometry*

For each frame, Io's center is found by fitting a circle of Io's radius to the sunlit limb; for New Horizons and JunoCam this fit corrects the pointing from the labels and the SPICE kernels. Each pixel is then placed on a sky-plane aligned with the limb at the vent: $y$ is its height above the limb, and $x$ its distance along the limb. The origin of $x$ is the plume axis, taken in each frame as the brightest column (smoothed over three pixels) 20–60 km above the limb, so any shift of the vent along the limb is measured rather than assumed.The source of the plume has moved over the years, so we set the vent position for each epoch. For Voyager, Galileo and New Horizons we use 1.5°S, 153.0°W. The 1979 source has been placed about 70 km east of its Galileo-era position: the Galileo G2 images of 1996 show the vent about 70 km west of its 1979 position, at the front of a new dark lava flow (McEwen et al., 1998, pp. 188, 202 and 211, Table V), while Strom et al. (1981, Table 1) placed the 1979 source at 2.9°S, 153.0°W. The two Voyager 1 days test this directly. On 1979 March 4 and 5 the plume was seen from opposite sides (sub-observer longitudes 67.4°W and 237.5°W), so an error in the vent longitude moves the plume up in one view and down in the other. After the March 5 image is blurred to the March 4 resolution (Section 2.5.2), the upper plume has the same height above the vent on both days for a vent at 152.6°W (C1635436) or 153.3°W (C1635438); with the vent at 150.5°W (2.5° east; McEwen et al.'s 70 km is 2.2°) the March 4 plume would be 12–16 km taller than the March 5 one. For JunoCam we use 1.5°S, 152.0°W, about 30 km east of the Galileo position, because changes in the plume deposit and the distribution of hot spots suggest that the source had moved some tens of kilometers east by 2025 (Davies et al., 2025). Ravine et al. (2025) list 1.9°S, 154.2°W for the JunoCam frames; this is the position of a JIRAM hot spot (Davies et al., 2024) rather than a measured plume source. The emission angle at the vent, computed from the vent position and the spacecraft trajectory (not the less certain camera pointing), sets how far the vent lies in front of or behind the limb. A limb image cannot measure this directly, yet it determines how much of the plume base is hidden and the conversion from height above the limb to height above the vent (Section 2.5.2).We fit only pixels more than 7 km (or one pixel, whichever is larger) above the limb. Lower pixels are dominated by light from Io's limb spread by the camera, and are shown gray in Figure 3.In every view the plume is brightest within ~50 km of the limb on its axis. Where the resolution allows (Voyager on 1979-03-05, Galileo G8 and E11), the light also forms a canopy reaching ~80–100 km. The on-axis I/F 50 km above the vent is 0.08–0.11 in the Voyager frames and 0.06–0.10 from G2 to E11. It is 0.034 at C22, and 0.009–0.028 in the New Horizons frames. In the JunoCam frames it is 0.003–0.004. These brightnesses are in different bands and at different phase angles, so they cannot be compared directly; the fits in Section 2.5 convert each one to a column density ($mg/cm^2$). The JunoCam plume is only a few pixels across, and its on-axis I/F 50 km above the vent is 7–10 times the pixel noise.

### *2.1.7 Prometheus Plume Height*

The Prometheus plume has been observed every time observational conditions have been favorable, and the literature contains a range of estimates for the height of the plume shown in Figure 4. The scatter in these estimates is likely due to viewing geometry and other forms of measurement error. We fit a line to the reported heights and calculated the $\pm 2\sigma$ error envelope: the minimum of the envelope is 65 km and the maximum is 87 km. Part of this scatter comes from resolution and phase angle: coarser images and forward-scattering geometries give larger heights (Section 3.2). The diffuse gaseous part of Prometheus-type plumes can be much larger than the dust-rich portions of the plumes (Geissler and McMillan, 2008), but we are concerned with the dust-rich and more optically thick portion of the plume for the model described here.

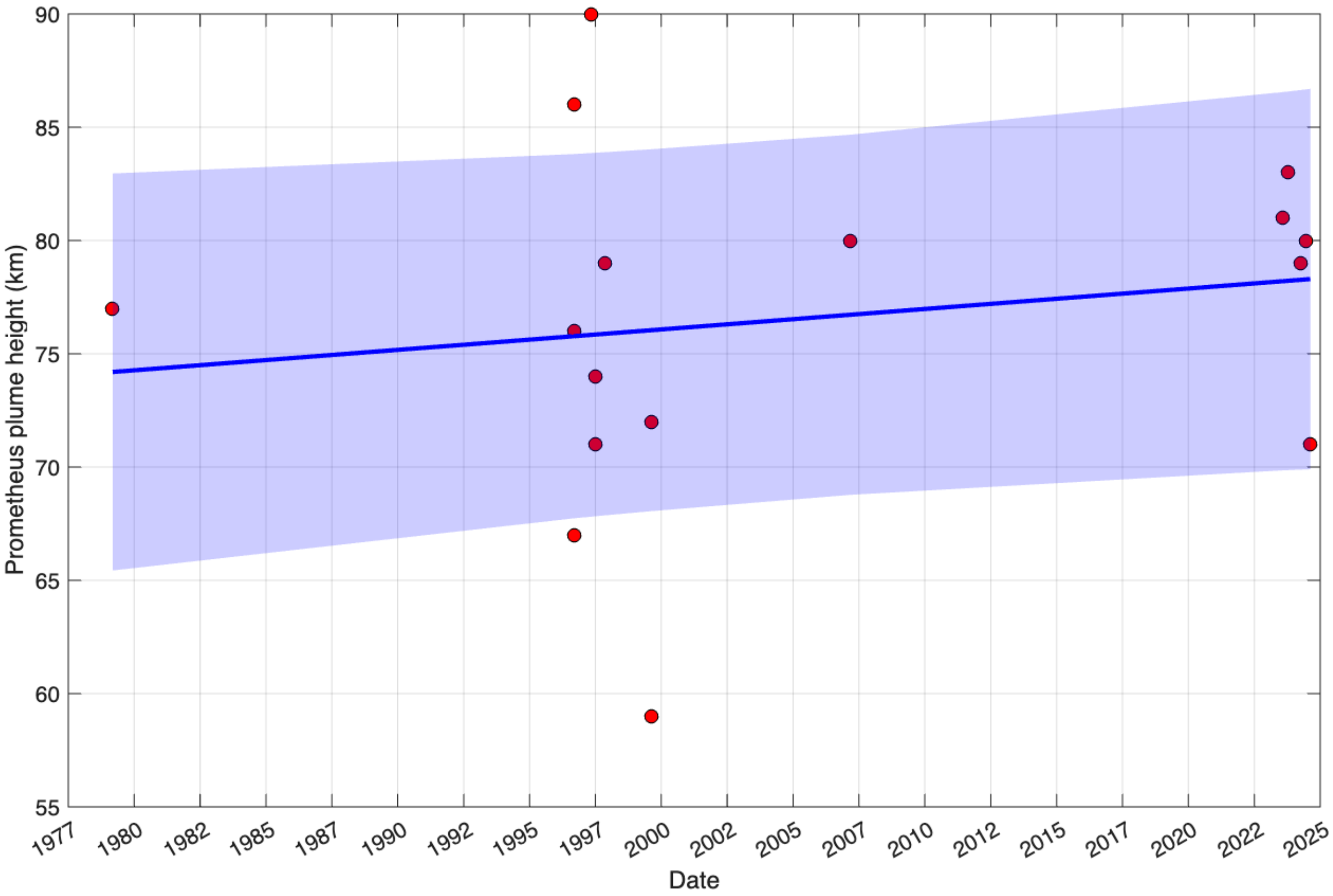

Figure 4. Height of the Prometheus plume over time. Shaded area is the $\pm 2\sigma$ error envelope. Data from: Strom et al., 1981; Spencer et al. 2007; Geissler and McMillan 2008; Ravine et al. 2025.

## 2.2 Explosive Eruption Model for Prometheus

### *2.2.1 Overview of the Model*

We assume that essentially all the plumes on Io, including the Prometheus plume, are driven directly by an explosive eruption of magma from depth through a vent. This scenario is illustrated in Figure 5, along with the rootless conduit model of Kieffer et al. (2000) as described in the previous section.

A plausible mechanism to explain copious volatiles is for the magma rising from depth to entrain volatile liquids from deep "aquifers" (here we will use the word "thiofers" to describe aquifers with sulfur-bearing volatiles instead of water) formed as progressively deeper-buried deposits (from ancient eruptions) are mobilized by the increasing temperature due to the geothermal gradient.

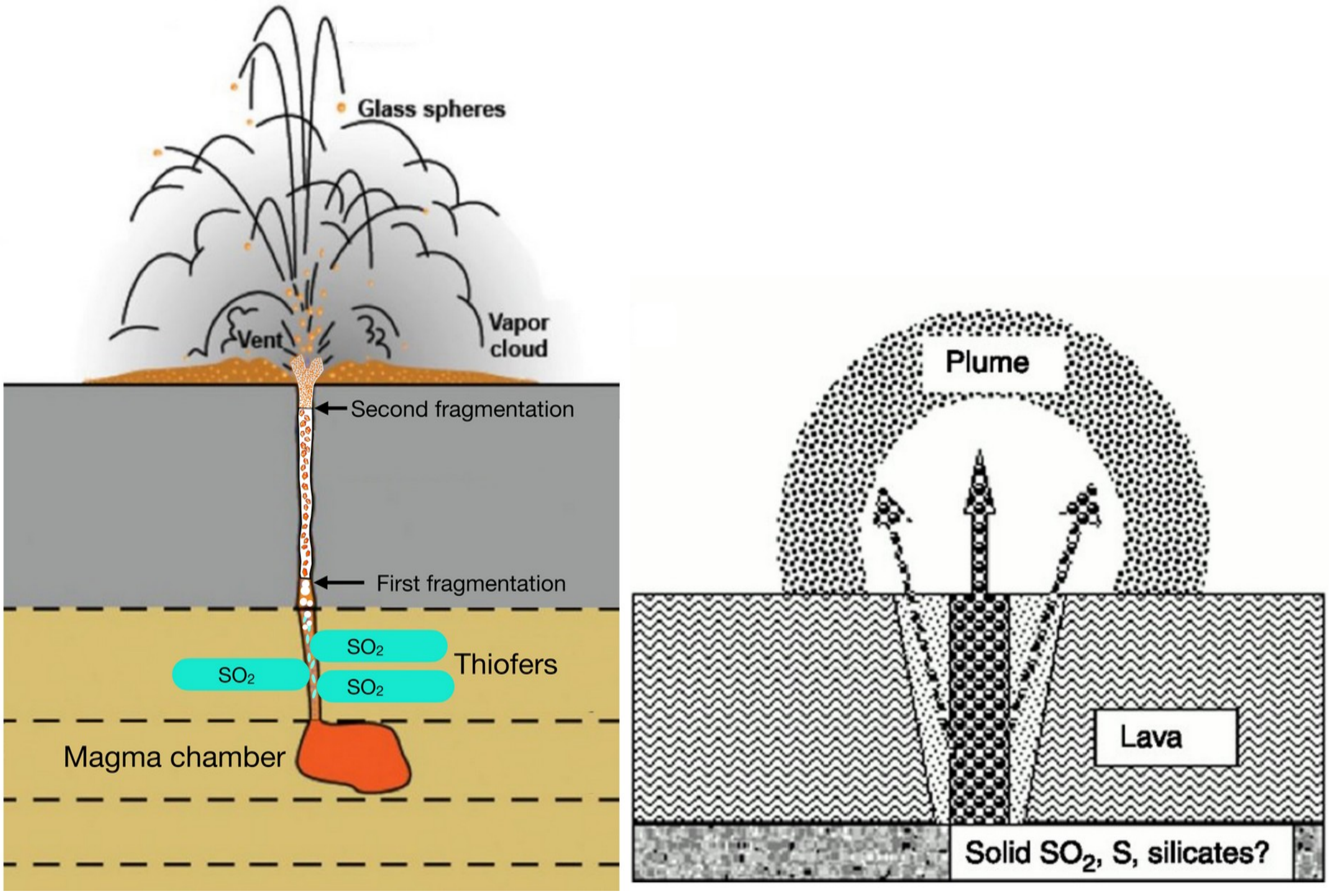

Figure 5. Left) Schematic diagram (not to scale) of our explosive eruption model for Io plumes. Modified from Figure 2.21 in Kring and Durda (2012). Right) Figure 1c from Kieffer et al. 2000 showing the rootless conduit eruption model.

A limitation on such a model is that there is no easy way to predict the spatial scale on which the liquid volatile species is injected into the rising magma through the dike wall. It must be dictated by the spatial scale of the thiofer fabric, and hence by a mixture of the grain sizes, porosities and permeabilities of the buried pyroclast layers and vesicular lava flows from ancient eruptions. We do not have good estimates of these quantities on Io, though the grain size and porosity of the buried pyroclasts will be an output from the model. However, as long as the thiofer fabric scale is small (centimeter or less), sulfur-bearing volatiles can be incorporated into rising magma as assumed in this model. As a precedent, on Earth, the injection of water from an aquifer intersected by the feeder dike was invoked to explain the anomalously high water content of the magma erupted explosively at Tarawera in 1886 (Walker et al., 1984).

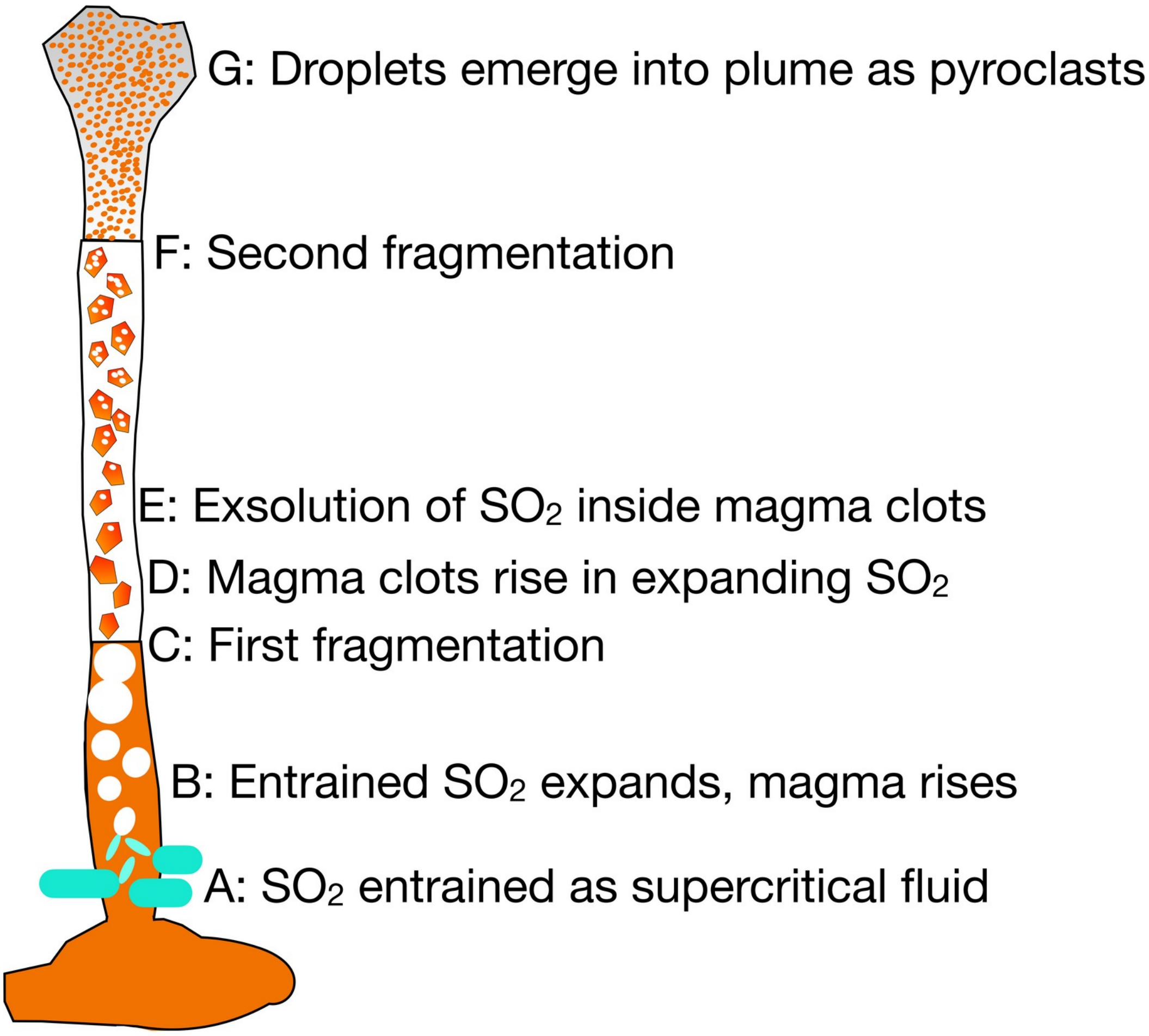

Figure 6. Close up of dike to show phases of eruption model. See text for description of events A–G.

As any liquid $S_2$ or $SO_2$ present in a thiofer makes contact with mafic magma in a dike, its pressure and temperature will reach values making it behave as a supercritical fluid, not an ideal gas. Nevertheless, after volatile pockets are entrained into the magma (“A.” in Figure 6) they will expand as the magma rises and the pressure decreases. They will likely be sheared into smaller pockets if the motion of the magma is turbulent, though we cannot assume that turbulence is always present. The pockets of volatiles may be injected episodically, and so their expansion may lead to the eruption being somewhat unsteady or pulsatory, something commonly seen in Hawaiian lava fountains on Earth (Parfitt and Wilson, 1994). It is the expansion of these injected volatile pockets in the rising magma (“B.” in Figure 6) that provides the early, deep stages of the acceleration of the magma and eventually causes a first phase of magma fragmentation (“C.” in Figure 6), after which we have “clots” of silicate magma entrained in an expanding volatile phase (“D.” in Figure 6). We assume that this occurs when the pressure is low enough for the volatile volume fraction to reach a critical value, taken to be 75% as is commonly assumed for terrestrial magmas (Sparks, 1978).

At shallower depths, $SO_2$ and/or $S_2$ present in the deep mantle magma source, and still dissolved in the purely liquid magma clots formed by the first fragmentation stage, will start to exsolve progressively into vapor bubbles as the magma passes the depth at which the saturation pressure of the volatile occurs (“E.” in Figure 6). Eventually the volume fraction occupied by these vapor bubbles within the liquid clots being transported by the expanding $SO_2$ that was injected from the aquifer reaches the critical volume fraction where a second phase of fragmentation occurs (“F.” in Figure 6), this time converting all of the clots into the magma droplets that emerge as pyroclasts at the surface (“G.” in Figure 6).

So, it is anticipated here, and demonstrated later, that it is this second fragmentation event, driven by the exsolution and expansion of the bubbles of dissolved volatiles from the mantle magma in these final stages of pressure reduction, near, at, and just above the vent, that determines the pyroclast grain sizes incorporated into the Prometheus plume. In contrast, it is the deeper first fragmentation episode involving the much larger amounts of supercritical fluid incorporated from the thiofers that controls the eruption speed.

Below, each stage is described quantitatively.

### *2.2.2 $SO_2$ Injection From Thiofer and First Fragmentation (steps A–C)*

In what follows we use $SO_2$ as the volatile phase, which is the major volatile compound observed in the Prometheus plume ($S_2/SO_2<0.005$, Jessup et al. (2004)). Based on the geotherm (or, iotherm) suggested by Spencer et al. (2020), $SO_2$ will melt at ~19 km depth at a pressure of 102 MPa and a temperature $T_m$ of ~210 K. The temperature increases very quickly below 19 km so liquid $SO_2$ could exist to significantly greater depths, but the buoyancy of $SO_2$ relative to silicate rock means that the liquid will migrate upward into all available void space in the host rock. The vertical extent of the region occupied by the thiofer will depend on the downward burial rate (roughly the Io surface resurfacing rate: ~1 km/Myr, (Spencer and Schneider, 1996)) and the frequency with which dikes intersect and partially drain the thiofer. As any dike from greater depths cuts through this layer, the liquid $SO_2$ will mix with the magma into which it is incorporated and after thermal equilibration will have become a super-critical fluid. We assume that the magma is rising from depth at its liquidus temperature. Then if the mass fraction that the injected $SO_2$ forms of the mixture is $n$, the equilibrium bulk temperature $T_{b0}$ after mixing is given by:

$$(1-n)\left[(T_{liq}-T_{b0})s_r+L\left(\frac{T_{liq}-T_{b0}}{T_{liq}-T_{sol}}\right)\right]=n\left[E(T_{b0}-T_m)\right] \tag{1}$$

where $T_{liq}$, $T_{sol}$, $s_r$ and $L$ are respectively the liquidus and solidus temperatures, the specific heat in the melting range, and the latent heat of melting of the erupted magma, and $E$ is the enthalpy increase per Kelvin between the ~210 K melting temperature of the $SO_2$ and the final $SO_2$ temperature $T_{b0}$. Using data from NIST (2018), extrapolated from the 210-525 K temperature range where data are given, $E$ is 1194 J $kg^{-1}$ $K^{-1}$. We invented a plausible Io magma by taking average values of the properties of the low-MgO terrestrial komatiite and the low $TiO_2$ lunar basalt given by Williams et al. (2000): $T_{liq}$ = 1700 K, $T_{sol}$ = 1420 K, $s_r$ = 1600 J $kg^{-1}$ $K^{-1}$, $L = 6 \times 10^5$ J $kg^{-1}$. Solution of equation (1) shows (Table 2) how the addition of 0.3%, 1%, 5%, 10%, 15%, 20%, 25%, 30% or 40% by mass of $SO_2$ reduces the bulk magma temperature $T_{b0}$ from 1700 K to lower values. We choose this range of $SO_2$ additions because, as is shown later, they span the range likely to be of interest.

**Table 2.** Thiofer $SO_2$ injection: bulk temperature $T_{b0}$ of silicate magma and injected $SO_2$ after thermal equilibration, as a function of $SO_2$ mass fraction.

| $n$ (mass %) | $T_{b0}$ (K) | magma cooling (K) | % crystallized |
| --- | --- | --- | --- |
| 0.3 | 1698.6 | 1.4 | 0.51 |
| 1 | 1695.2 | 4.8 | 1.71 |
| 4 | 1680.5 | 19.5 | 6.98 |
| 5 | 1675.4 | 24.6 | 8.79 |

| $n$ (mass %) | $T_{b0}$ (K) | magma cooling (K) | % crystallized |
| --- | --- | --- | --- |
| 7 | 1665.1 | 34.9 | 12.48 |
| 10 | 1649.0 | 51.0 | 18.22 |
| 15 | 1620.6 | 79.4 | 28.36 |
| 20 | 1589.9 | 110.1 | 39.30 |
| 25 | 1556.8 | 143.2 | 51.15 |
| 30 | 1520.8 | 179.2 | 64.00 |
| 40 | 1438.7 | 261.3 | 93.32 |

At ~1700 K and 102 MPa, the $SO_2$ is so far above its 7.8 MPa critical pressure and 430 K critical temperature that it is a supercritical fluid. As the magma ascends and the pressure decreases, the $SO_2$ volatile pockets expand. As long as the size of the volatile pockets is initially small, as assumed above, the volatile pockets will rise at the same speed as the surrounding silicate liquid. As an example, a volatile pocket with a diameter of 1 cm and a density of 800 kg $m^{-3}$ at 102 MPa has a terminal velocity of 22 mm $s^{-1}$ in a 1 Pa s magma. At some depth and hence pressure, the volatile pockets become close-packed and the magma stream fragments into a continuous volatile phase entraining an initial population of magma clots. We assume that this critical volume fraction for this first fragmentation is 75%. For each value of the injected $SO_2$ mass fraction, $n$, it is then easy to calculate the depth $D_{f1}$ and pressure $P_{f1}$ of fragmentation and, from the pressure change, the dimensionless factor $F_1$ by which the diameter of any given volatile pocket will have increased between the injection depth and the fragmentation depth. Table 3 gives some values for $D_{f1}$, $P_{f1}$ and $F_1$ for different values of $n$. For $n$ = 40%, the magma fragments as soon as the $SO_2$ is incorporated. At the 102 MPa pressure where the $SO_2$ is mixed into the magma, and at the mixture temperature of 1439 K (Table 2), the $SO_2$ has a density of only ~550 kg $m^{-3}$, about one-fifth that of the silicate melt. Forty percent $SO_2$ by mass therefore fills ~78% of the volume of the mixture, already more than the 75% at which we assume the volatile pockets become close-packed. There is no stage of bubbly magma: from the outset, the mixture is a continuous $SO_2$ phase carrying clots of magma. The same is true for any $n$ greater than about 35%. In these cases we take the first fragmentation to occur at the injection depth, so that $P_{f1}$ = 102 MPa, $D_{f1}$ ≈ 19 km and $F_1$ = 1. The expansion described by equations (5)–(8) and (26) then starts from this point.

**Table 3.** First fragmentation: depth and pressure at which fragmentation occur and amount by which injected thiofer $SO_2$ pockets expand prior to fragmentation.

| $n$ (mass %) | $D_{f1}$ (km) | $P_{f1}$ (MPa) | $F_1$ |
| --- | --- | --- | --- |
| 0.3 | 0.12 | 0.64 | 5.42 |
| 1 | 0.41 | 2.15 | 3.62 |
| 4 | 1.69 | 8.78 | 2.26 |
| 5 | 2.12 | 11.06 | 2.10 |
| 7 | 3.02 | 15.72 | 1.87 |
| 10 | 4.41 | 22.98 | 1.64 |
| 15 | 6.89 | 35.88 | 1.42 |
| 20 | 9.57 | 49.86 | 1.27 |
| 25 | 12.50 | 65.10 | 1.16 |
| 30 | 15.69 | 81.76 | 1.08 |
| 40* | 19.58 | 102.00 | 1.00 |

*For $n$ = 40%, the $SO_2$ fills ~78% of the volume at the injection pressure (102 MPa), more than the 75% fragmentation threshold, so the first fragmentation occurs at the injection depth (see text).

This first fragmentation event marks the start of the rapid acceleration of the mixture of $SO_2$ and entrained magma clots rising in the dike/conduit (we assume it will probably be a planar dike at depth, however the geometry near the surface develops, but this does not greatly influence what follows). The acceleration of the volatile-rich mixture initially takes place in much the same way as in the eruption of a volatile-rich (e.g., rhyolitic) eruption on Earth. However, there is a difference, because in this case we have a second volatile source.

### *2.2.3 Release of Dissolved $SO_2$ From the Magma (steps D–F)*

The magma clots formed in the first fragmentation event originated deep in the mantle and can be expected to contain dissolved $SO_2$ (as well as minor $S_2$ and conceivably other volatiles in small amounts, Schaefer & Fegley Jr. (2005)). As the pressure decreases, those dissolved volatiles will saturate, nucleate, and create a new generation of vapor bubbles within the magma clots. These bubbles will expand as the magma rises and eventually reach the critical bubble volume fraction for fragmentation within the magma clot. The clots will fragment and be converted into the droplets of silicate magma that we see as the pyroclasts in the plume.

### *2.2.4 Bubble Formation, Growth, and Coalescence Leading to the Second Fragmentation (steps E–F)*

As the pressure in the rising magma decreases below the $SO_2$ vapor-saturation pressure, $SO_2$ becomes supersaturated in the melt and begins to exsolve and form bubbles. These bubbles grow further as they scavenge gas from the surrounding melt, and as the pressure decreases. Also, new bubbles form and grow as the pressure decreases further. At the critical vesicularity volume fraction, the smaller bubbles rapidly coalesce into larger bubbles. Eventually, the volume fraction of $SO_2$ in each magma clot exceeds the critical fragmentation volume fraction and a second fragmentation occurs. The pyroclasts that become entrained in the plume are formed in this second fragmentation. We seek to estimate the sizes of these pyroclasts, which are formed by the magma interstitial to the bubbles in the magma clot. The pyroclast size distribution is approximately equal to the bubble size distribution in the limit of close packing (Rust and Cashman, 2011), so our goal is to estimate the bubble size distribution in the magma clots at the time of the second fragmentation.

### *2.2.5 Numerical Model of Bubble Nucleation, Growth, and Coalescence (steps E–F)*

The formation, growth, and evolution of bubbles is a well-studied problem in volcanology (Gardner et al., 2023). Efficient computer code (written in Matlab) to simulate bubble formation and evolution in a decompressing magma was developed by Ohashi (2025) based on a method-of-moments approach. Ohashi (2025) shows that numerical simulations closely match the bubble size distribution in experimental rhyolitic magmas. We have modified the Ohashi (2025) code to use $SO_2$ instead of $H_2O$ in our putative Io magma. We optimized the code for robustness against numerical instabilities, including using Matlab’s stiff solver ode15s and employing resampling techniques.We assumed that the magma accelerates at a constant rate from rest at 19 km depth (equal to a pressure of 102 MPa where liquid $SO_2$ melts) up to the eruption speed of 483 m/s (the speed needed to reach the minimum observed height of Prometheus from Section 2.1.7: 65 km). The parameters of the bubble simulations and values we used in our simulations are discussed in Section 2.3.

### *2.2.6 Expansion of $SO_2$ and Eruption Conditions (step G)*

On a planet with an atmosphere, expansion of the gas carrying the pyroclasts ceases when the gas-particle mixture reaches the surface because, after any early transients, the exit pressure at the vent, $P_{\text{vent}}$, will be fixed by the atmospheric pressure. On bodies with no atmosphere there is no such buffer. Instead, as was assumed for lunar eruptions (Wilson and Head, 2018), we assume that $P_{\text{vent}}$ is the pressure $P_{\text{knud}}$ at which the system enters the Knudsen regime. This refers to conditions where the mean free path of the gas molecules, $\lambda$, is greater than the diameters, $\phi$, of the pyroclasts formed by the fragmentation. As the pressure decreases below $P_{\text{knud}}$, gas molecules colliding with pyroclasts can no longer easily transfer their momentum change to other gas molecules, and viscous coupling between clasts and gas rapidly decreases (assuming that the Stokes number is small as is the case for the sizes of pyroclasts considered here, though see Section 2.2.7). The clasts then follow ballistic trajectories under gravity starting from whatever velocity vector they have as they decouple, and the gas ceases to do work and undergoes free, isothermal expansion into the vacuum.

The process is characterized by defining the Knudsen number, *K*n, as:

$$Kn = \frac{\lambda}{\phi} \tag{2}$$

The mean free path $\lambda$ is given by:

$$\lambda = \frac{Q T_{knud}}{2^{1/2} \pi \varphi^2 N_a P} \tag{3}$$

where $Q$ is the universal gas constant, $T_{\text{knud}}$ is the gas temperature (equal to the pyroclast temperature as long as the pyroclasts and gas are thermally well-coupled), $\varphi$ is the diameter of an $SO_2$ molecule, $3.6 \times 10^{-10}$ m, $N_a$ is Avogadro's number, $6.022 \times 10^{26}$ $\text{kmol}^{-1}$, and $P$ is the gas pressure. Substantial decoupling will have occurred by the time $Kn$ has increased to 2, so that $\lambda = 2\phi$ (Cataldo et al., 2002; Morgan et al., 2021). The final result is relatively insensitive to the exact threshold for $Kn$: assuming $Kn = 1$ or 4 changes the final decoupling speed by only ~3% (resulting in a ~6% change in plume height). Inverting equation (3) shows that the pressure $P_{\text{knud}}$ is then given by

$$P_{knud} = \frac{Q T_{knud}}{2^{3/2} \pi \varphi^2 N_a \phi} \tag{4}$$

The value of $T_{\text{knud}}$ in equation (4) is the bulk temperature reached by the time the pressure has decreased from the first fragmentation pressure $P_{\text{f1}}$ to the Knudsen pressure, $P_{\text{knud}}$. We take $\phi = 50$ μm, within the range of pyroclast sizes found in Section 3.5. Kieffer (1981) pointed out that mixtures of small particles and gas undergoing adiabatic, quasi-isentropic expansion can be modelled thermodynamically as a pseudo gas (Wallis, 1969), for which, in the present case:

$$T_{knud} = T_{b0} \left( \frac{P_{knud}}{P_{f1}} \right)^{\left( \frac{\gamma - 1}{\gamma} \right)} \tag{5}$$

Here $T_{\text{b0}}$ is the initial bulk temperature (“b” for bulk, the common temperature of magma and $SO_2$ while they remain in thermal contact; “0” for the start of the expansion): the temperature of the silicate magma and injected $SO_2$ after thermal equilibration (equation 1;

Table 2), which is also their temperature at the first-fragmentation pressure $P_{\mathrm{f1}}$. $T_{\mathrm{knud}}$ is the bulk temperature after adiabatic expansion to $P_{\mathrm{knud}}$. $\gamma$ is defined as:

$$\gamma = \frac{n s_p + (1-n) s_r}{n s_v + (1-n) s_r} \tag{6}$$

Here $s_r$ is again the specific heat of the magma in its melting range, and $s_p$ and $s_v$ are the specific heats of the $SO_2$ gas at constant pressure and constant volume, respectively. The values of the latter two are required for the range of conditions relevant to the problem—pressures between zero and ~30 MPa and temperatures greater than ~1000 K. Extrapolating from data in NIST, suitable values are $s_p$ =850 J $kg^{-1}$ $K^{-1}$ and $s_v$ =720 J $kg^{-1}$ $K^{-1}$. Combining equations (4) and (5) gives:

$$P_{knud} = \left[ \frac{Q T_{b0}}{2^{3/2} \pi \varphi^2 N_a \phi P_{f1}^{\frac{\gamma-1}{\gamma}}} \right]^{\gamma} \tag{7}$$

With the initial and final pressures $P_{\mathrm{f1}}$ and $P_{\mathrm{knud}}$, respectively, defined, the speed $U_{\mathrm{f1}}$ of the gas and entrained pyroclasts as they decompress to the point where the pyroclasts are no longer accelerated is given by (following equation 34 in Wilson and Head, 2017 with the adiabatic gas term of equation 12 in Cataldo et al., 2002):

$$U_{f1}^2 = \left( \frac{2nQT_{b0}}{m} \right) \left( \frac{\gamma}{\gamma-1} \right) \left[ 1 - \left( \frac{P_{knud}}{P_{f1}} \right)^{\left( \frac{\gamma-1}{\gamma} \right)} \right] + \frac{2(1-n)(P_{f1} - P_{knud})}{\rho_r} - 2 g D_{f1} \tag{8}$$

where $m$ is the molecular mass of $SO_2$, 64.066 kg $kmol^{-1}$, $\rho_{\mathrm{r}}$ is the density of the silicate liquid, 2900 kg $m^{-3}$, $g$ is the acceleration due to gravity near Io’s surface, 1.7965 m $s^{-2}$, and $D_{\mathrm{f1}}$ is the depth at which the first fragmentation occurs. Table 4 shows values of the eruption speed $U_{\mathrm{f1}}$ and the temperature and pressure, $T_{\mathrm{knud}}$ and $P_{\mathrm{knud}}$, respectively, as a function of the incorporated thiofer $SO_2$ mass fraction, $n$. Note that equations (5), (7) and (8) make no assumption as to where in space the Knudsen regime is reached. In principle this could be either above the vent or some distance below the surface, the exact location being linked to the variation with depth of the geometry of the dike or conduit involved in the eruption. We return to this issue later in connection with heat loss from the erupted gas and pyroclasts (see Section 2.2.9).

**Table 4.** Final speed $U_{\mathrm{f1}}$ of the gas and entrained pyroclasts as a result of $SO_2$ expansion and temperature and pressure, $T_{\mathrm{knud}}$ and $P_{\mathrm{knud}}$, at the point where gas-pyroclast coupling, and hence pyroclast acceleration, stops.

| $n$ (mass %) | $U_{\mathrm{f1}}$ (m $s^{-1}$) | $T_{\mathrm{knud}}$ (K) | $P_{\mathrm{knud}}$ (Pa) |
| --- | --- | --- | --- |
| 0.3 | 99 | 1696 | 407 |
| 1 | 194 | 1683 | 404 |
| 3 | 355 | 1645 | 395 |
| 5 | 467 | 1605 | 385 |
| 7 | 558 | 1564 | 375 |

| $n$ (mass %) | $U_{f1}$ (m $s^{-1}$) | $T_{knud}$ (K) | $P_{knud}$ (Pa) |
| --- | --- | --- | --- |
| 10 | 672 | 1501 | 360 |
| 20 | 942 | 1282 | 307 |
| 30 | 1119 | 1061 | 254 |
| 40 | 1229 | 851 | 204 |

The speed $U_{f1}$ represents the bulk kinetic energy of the erupting mixture of expanding $SO_2$ and entrained magma clots. Although the terminal velocities of pyroclasts in the 10 to 100 micron range in hot $SO_2$ are small they are not zero. We calculate the terminal speed, $v_t$ , from Stokes’ law for the terminal settling speed of a sphere in a viscous fluid:

$$v_t = \frac{2}{9} \left( \frac{(\rho_r - \rho_{gas}) g (\phi/2)^2}{\mu} \right) C_c \tag{9}$$

where Cc is the Cunningham correction factor (Davies, 1945) and $\mu$ is the dynamic viscosity of $SO_2$ gas (Sutherland, 1893; with constants from Crane, 1988 and Rumble, 2024):

$$\mu = 1.27 \times 10^{-5} \left( \frac{T}{300} \right)^{3/2} \left( \frac{300 + 416}{T + 416} \right) \tag{10}$$

### ***2.2.7 Details of Pyroclast-Gas Decoupling***

The next level of sophistication is to model in more detail the way pyroclasts decouple from the gas flow as a function of their size, as implied by equation (4) above. We implemented equations (2) through (10) in a Matlab routine that calculates the Knudsen number for each particle size as the gas expands and decompresses. As the Knudsen number for each particle size reaches the value 2, the mass of that size class is removed from the total particle mass. This effectively increases the gas mass fraction in the erupting mix of gas and particles. This in turn changes the effective value of $\gamma$ in equation (6) and alters the subsequent gas speed evolution. We note the gas speed at which each particle size decouples and then subtract the terminal velocity of that particle size from the gas speed to get the clast speed. That clast size then rises ballistically to its maximum height above the vent. Since the height above the surface where the Knudsen point is reached is around 100 m, which is much smaller than the variation in the height of the plume (65-87 km), for this simulation of ballistic trajectories we assume that the Knudsen speed is reached at the surface.

All the indications are that most of the decoupling occurs over a short vertical distance at the level of the vent, but the gas stream and entrained pyroclasts must be expanding laterally in this region at a rate that is determined by a combination of the vent geometry and basic thermodynamics. This must increase the spacing between the pyroclasts, and the number density of the clasts determines the extent to which the gas-particle jet exiting the vent is optically dense. If there is enough clast crowding, only a thin outer shell of the jet can radiate heat into space and equations (5) to (8) apply. But if this is not true, the particles are so small that they (and the gas itself) can radiate heat efficiently, and much more thiofer volatile input would be needed to produce the velocities we see. We return to this point in Section 2.2.9.

### ***2.2.8 Ballistic Trajectory of Pyroclasts in the Prometheus Plume***

Once we have calculated the speed of each clast size as it decouples from the gas and follows a ballistic trajectory, it is an application of ballistics to calculate the opacity profile of the Prometheus plume. We simulate about one million particles per plume model; because each particle's position is recorded every 0.1 s along its trajectory, this yields plume models that are smooth on the 1.6-km simulation grid, finer than the smallest scale of the observations (3.6 km per pixel). We track their $x$ (horizontal distance from vent) and $z$ (height) position from eruption until they land on the surface. We do not track $y$ because we are interested in the plume’s profile. We assume, as in the previous section, that particles are launched at these speeds spread out over a constant solid angle up to 45°. We calculate the total column density of particles in an *x-z* cross-sectional grid of the plume from the vent outwards, and assume the plume is left-right symmetric about the vent (an oversimplification for Prometheus, as seen in Figure 2b). At every 0.1-s time step we add each particle still aloft to its x–z bin (1.6 × 1.6 km) by size, and we follow each particle until it lands, so that its full time aloft is counted. The model plume is steady: a plume erupting at a constant rate holds, in each bin, the eruption rate multiplied by the time each erupted particle spends in that bin. The counts summed over all time steps, multiplied by the time step and the eruptive mass flux and divided by the total mass launched, give the steady-state mass of pyroclasts in each bin.

### ***2.2.9 Heat Loss From Erupting Gas-Pyroclast Mixture***

Finally, we examine the loss of heat from the jet of gas and pyroclasts emerging from the vent. In addition to developing some thermal characteristics of the plume, these calculations will explain why the $SO_2$ deposits (white rings) and pyroclast deposits (dark rings) are at different radii from the vent, and provide constraints on the size of the conduit and the location of the gas-pyroclast decoupling. The development is based on the treatment of fire fountains formed on bodies without atmospheres developed by Wilson and Head (2001; 2017) and Wilson and Keil (2012).

The key issue is that, in the absence of a significant atmosphere, heat can only be lost by radiation, and the ability of any pyroclast to lose heat requires there to be a continuous unobscured line of sight between the pyroclast and the edge of the jet. Pyroclasts without such a line of sight can still lose heat by radiative diffusion, as thermal photons are absorbed and re-emitted by other pyroclasts. We show in Section 3.7 that this loss is negligible before the pyroclasts decouple from the gas. Assume that the average inter-pyroclast distance in the jet is $s$ and that the pyroclasts are arranged in a cubic lattice. The fractional cross-sectional area obscured by droplets assumed to be spheres uniformly spaced in one flat layer is

$$k = \left(\frac{\pi}{4}\right)\left(\frac{d^2}{s^2}\right) \tag{11}$$

where all of the droplets have the same diameter $d$. A photon crossing one layer is intercepted with probability $k$, so on average it crosses about $1/k$ layers before it is intercepted. With a layer spacing $s$, this distance is the photon mean free path in the jet:

$$l = \frac{4 s^3}{\pi d^2} \tag{12}$$

One mean free path does not make the jet opaque. Because the droplets are placed at random, some foreground droplets block background droplets rather than the gaps between droplets. The first layer obscures a fraction $k$ of the area beyond it, leaving a fraction $(1 - k)$ visible; the second layer leaves $(1 - k)^2$ visible, and so on. If $J$ layers are needed to reduce the visible area to a fraction $\delta$, we have:

$$(1 - k)^J = \delta \tag{13}$$

$$J = \frac{\ln(\delta)}{\ln(1 - k)}$$

Because $k$ is much less than unity, $\ln(1 - k) \approx -k$, and we have

$$J = -\frac{\ln(\delta)}{k} \tag{14}$$

Reducing the visible fraction to $\delta$ therefore takes $K = -\ln(\delta)$ times the $1/k$ layers of one mean free path, that is, a depth of $K$ mean free paths. The variation of $K$ with $\delta$ is shown in Figure 7 (left). $K = 12$ reduces the fraction of the sky visible to a droplet to $e^{-12} \approx 6 \times 10^{-6}$.

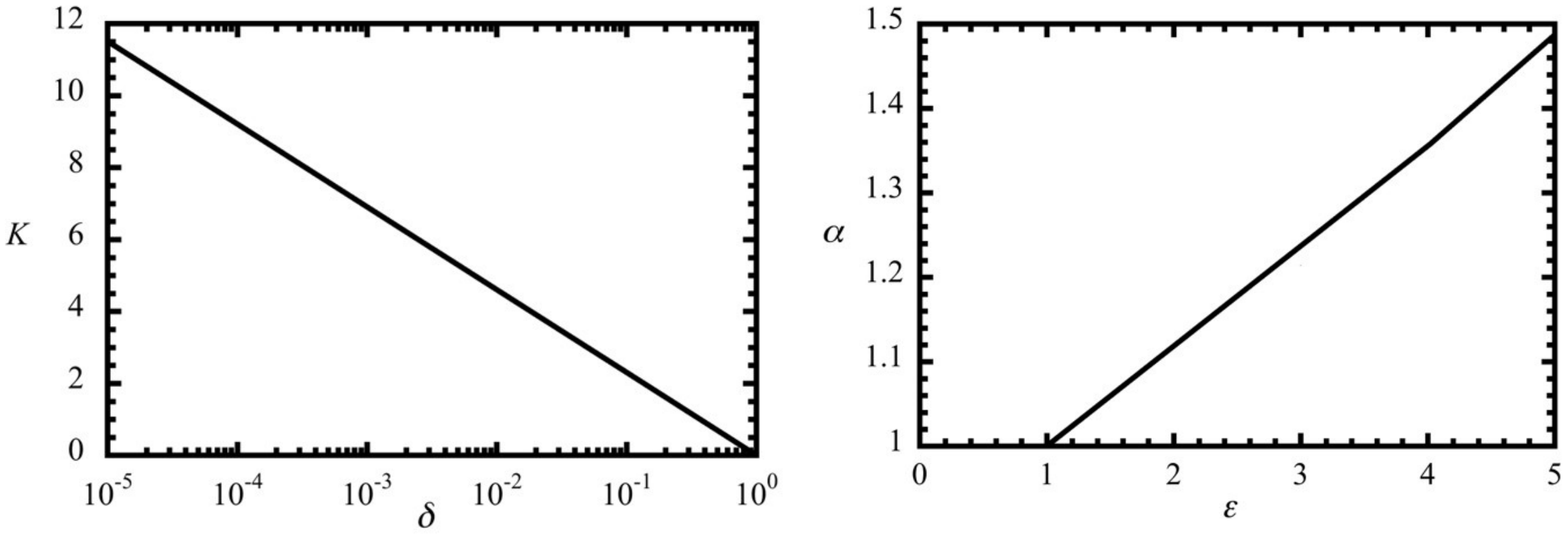

Figure 7. K (obscuration correction factor) vs. $\delta$ (reduction factor for the fraction of the sky visible to the droplets). Right) $\alpha$ (correction to the total cross-sectional area) vs. $\varepsilon$ (the constant defining the range of sizes in the log-normal distribution).

Jet opacity is also influenced by the size distribution of droplets: a given mass distributed as a large number of small droplets obscures the space between droplets more effectively than the same mass distributed as a small number of large droplets. If the size distribution is log-normal it can be modeled by letting the droplets have sizes that span the range ($d$ / ) to ( $d$), where is a constant, with an equal mass of material residing in each of $(2j + 1)$ size classes, a condition similar to that found in mafic pyroclast size distributions on Earth (Wilson, 1999). The average droplet size in class $i$ is $[d\ ^{(i - 1 - j)/j}]$, where $i$ runs from 1 to $(2j + 1)$. The number of particles in a class is proportional to the class diameter raised to the power -3, whereas the cross-sectional area of each droplet in the class is proportional to the class diameter squared. Thus, the total area contributed by the droplets in any class is proportional to $(\text{class diameter})^{-1}$ and the total cross-sectional area contributed by all classes is proportional to $a_1$ where

$$a_1 = \sum_{i=1}^{2j+1} \varepsilon^{\frac{-i+1+j}{j}} d^{-1} \tag{15}$$

If all droplets had the same diameter, the equivalent total area would be proportional to $a_2$ where

$$a_2 = \sum_{i=1}^{2j+1} d^{-1} = (2j+1) d^{-1} \tag{16}$$

It follows that the droplets have a total cross-sectional area greater than that implied by assuming them all to have the median diameter by a factor $\alpha$ given by

$$\alpha = \frac{a_1}{a_2} = (2j+1)^{-1} \sum_{i=1}^{2j+1} \varepsilon^{\frac{-i+1+j}{j}} \tag{17}$$

A continuous size distribution can be simulated by taking the limit of this sum as $j$ goes to infinity, and the resulting variation of $\alpha$ with $\varepsilon$ is shown in the right plot of Figure 7. The plume models that match the observations have mass-median pyroclast diameters of 36–123 μm (central 95%; median 58 μm; Section 3.5), and we take d = 50 μm, as in equation (4). Because we approximate each bubble size distribution by a Gaussian, the simulated pyroclast sizes span only a narrow range, and alone would give $\alpha \approx 1.0$. Natural mafic pyroclast populations are much broader (Wilson, 1999), so we take $\varepsilon = 3$, for which the right plot of Figure 7 gives $\alpha = 1.25$. This implies that the value of $\varepsilon$ should be close to 3, and the right plot of Figure 7 therefore suggests adopting $\alpha = 1.25$. The size distribution increases the cross-sectional area of the droplets by this factor, so the photon mean free path is shortened to $\ell/\alpha$. The depth $B$ into the jet needed to ensure near-perfect opacity is therefore $K$ mean free paths:

$$B = K l / \alpha = \frac{4 K s^3}{\pi \alpha d^2} \tag{18}$$

with the values $K = 12$ and $\alpha = 1.25$.

It remains to determine the average droplet spacing, $s$, in the jet of gas and pyroclasts exiting the vent. The pyroclasts can be treated as incompressible, and their spacing is a function of the gas density, in turn a function of the pressure. With an average spacing $s$ in a cubic array, each pyroclast can be regarded as occupying the center of a cube of side $s$. The pyroclast occupies a volume $(4/3)\,\pi\,(d/2)^3$ so its mass is

$$M_r = \frac{\pi}{6} d^3 \rho_r \tag{19}$$

The gas occupies a volume $[s^3 - (\pi/6)\, d^3]$ and its mass is

$$M_g = \left[ s^3 - \frac{\pi}{6} d^3 \right] \rho_g \tag{20}$$

where the gas density, $\rho_g$, is approximated by the perfect gas law,

$$\rho_g = \frac{mP}{QT} \tag{21}$$

It will be convenient to introduce the bulk density of the particle-gas mixture, $\beta$

$$\beta^{-1} = \frac{n}{\rho_g} + \frac{1-n}{\rho_r} \tag{22}$$

where the mass fractions of gas and rock in the system are $n$ and $(1 - n)$, respectively. By definition, $M_r / M_g$ must equal $[(1 - n) / n]$, and substituting the above expressions for the masses and $\rho_g$ we find, after some algebra:

$$s^3 = \frac{\pi d^3 \rho_r}{6 \beta (1-n)} \tag{23}$$

We now substitute this expression into equation (18) to find

$$B = \frac{2 K d \rho_r}{3 \alpha \beta (1-n)} = \frac{6.4\, d \rho_r}{\beta (1-n)} \tag{24}$$

We evaluate equation (24) with d = 50 μm, the pyroclast diameter used in equation (4).

We have two options for the pressure of the erupting jet at the vent, and hence $\beta$. If the walls of the dike or conduit bringing an accelerating mixture of pyroclasts and gas to the surface are parallel or converging, the speed of the mixture will not be able to increase above a value equal to the local effective speed of sound in the mixture and the system is said to be choked. This effective speed of sound will be much smaller than the speed of sound in either the gas phase or the silicate phase alone (Kieffer, 1977). If choking occurs, by definition the choke point is at the surface, and the choking condition prescribes the pressure and speed of the erupting gas-pyroclast mixture (Wilson and Head, 1981a; Giberti and Wilson, 1990). However, if there is some point below the surface where the walls become divergent by more than a critical amount, a transition from sub-sonic to supersonic flow can occur; the pressure can then decrease to less than $P_{\text{choke}}$ and the gas-pyroclast mixture can continue to accelerate. For planets with an atmosphere, the acceleration essentially ceases when the surface is reached, because the variation of pressure with height in the atmosphere is orders of magnitude smaller than the pressure gradient beneath the surface. However, in the absence of an atmosphere, as in the case of Io, the only control on the pressure and speed at the vent is then the shape of the conduit between the depth where the transition occurs and the surface. Decompression of the gas continues above the surface until the Knudsen condition is reached and acceleration of pyroclasts ceases. The gas, however, continues to decompress in complex ways discussed by Kieffer (1982).

Consider first the case where choking occurs at the surface. The effective speed of sound, $U_s$, in the pyroclast-gas mixture is dictated by the value of $n$ and by the local values of the pressure, $P$, and temperature, $T$, and is given by (Wilson & Head, 1981b, 2017; cf. Kieffer, 1977):

$$U_s^2 = \left(\frac{nQT}{m}\right)\left\{1 + \left(\frac{(1-n)mP}{nQT\,\rho_r}\right)\right\}^2 \tag{25}$$

Thus, the conditions at the choke level can be found by taking a range of trial values of the pressure at the choke point and using each of these in turn to evaluate both the bulk flow speed from equation (8) and the sound speed from equation (25). $P_{\text{choke}}$ is the trial pressure for which the two speeds are equal, and the common value is the choked speed, $U_{\text{choke}}$. The corresponding bulk temperature is then given by the equivalent of equation (5), viz.,

$$T_{choke} = T_{b0}\left(\frac{P_{choke}}{P_{f1}}\right)^{\left(\frac{\gamma-1}{\gamma}\right)} \tag{26}$$

The corresponding value of $\beta_{\text{choke}}$ can be found from equations (21) and (22) and substituted into equation (24) to find $B_{\text{choke}}$, the path length through the gas-pyroclast mixture needed to ensure near-perfect opacity, ensuring negligible heat loss from the mixture into the conduit walls. Table 5 gives, as a function of the mass % of thiofer $SO_2$ entrained, the values of the flow speed, $U_c$, pressure, $P_{\text{choke}}$, temperature, $T_{\text{choke}}$, bulk density $\beta_{\text{choke}}$, and opacity path length $B_{\text{choke}}$ in the bulk pyroclast-gas mixture when the choking condition is reached. The values of $B_{\text{choke}}$ are all ~2.4 mm (2.35–2.74 mm). When a choked eruption occurs, the jet of gas and pyroclasts emerging from the vent can only lose heat by radiation from an extremely thin boundary layer at the edge of the jet. However, as soon as the stream of gas and pyroclasts exits the vent, the gas phase expands through a complex pattern of shocks as discussed by Kieffer (1982). It is not clear how the pyroclasts react to these conditions. Kieffer (1982) assumes that they follow the gas-flow streamlines and does not consider the issue of decoupling due to the Knudsen effect.

**Table 5.** Conditions at the choke point when conduit shape does not allow sub-sonic to supersonic transitions and the choke point is at the surface.

| $n$ ($SO_2$ mass fraction, %) | $U_{\text{choke}}$ (m $s^{-1}$) | $T_{\text{choke}}$ (K) | $P_{\text{choke}}$ (MPa) | $\beta_{\text{choke}}$ (kg $m^{-3}$) | $B_{\text{choke}}$ (mm) |
| --- | --- | --- | --- | --- | --- |
| 3 | 93.7 | 1682 | 3.08 | 406 | 2.35 |
| 5 | 120.5 | 1670 | 5.20 | 414 | 2.36 |
| 7 | 142.0 | 1658 | 7.36 | 423 | 2.36 |
| 10 | 168.6 | 1638 | 10.72 | 436 | 2.37 |
| 20 | 233.0 | 1568 | 22.84 | 486 | 2.39 |
| 30 | 277.3 | 1486 | 36.58 | 548 | 2.42 |

| $n$ ($SO_2$ mass fraction, %) | $U_{\text{choke}}$ (m s$^{-1}$) | $T_{\text{choke}}$ (K) | $P_{\text{choke}}$ (MPa) | $\beta_{\text{choke}}$ (kg m$^{-3}$) | $B_{\text{choke}}$ (mm) |
| --- | --- | --- | --- | --- | --- |
| 40 | 304.5 | 1394 | 46.22 | 564 | 2.74 |

Fortunately, some insight into the subsequent behavior of the erupting material can be obtained by considering the case where a sub-sonic to supersonic flow transition occurs beneath the surface and the gas-pyroclasts mixture accelerates to the surface and continues to accelerate until the Knudsen condition is reached. We already have the Knudsen point pressures and temperatures in Table 4, so it is a simple matter to evaluate $\beta_{\text{knud}}$ from equations (21) and (22) and $B_{\text{knud}}$ from equation (24). These are shown in Table 6. The values of $T_{\text{knud}}$ and $P_{\text{knud}}$ are repeated for comparison with the corresponding pressures and temperatures in Table 5. Also given are the speed of the gas-pyroclast mixture at the Knudsen point, $U_{\text{f1}}$, and an estimate of $D_{\text{choke}}$, the depth at which the subsonic to supersonic transition occurs. $D_{\text{choke}}$ is found by assuming that the sub-surface pressure distribution in the erupting material is equal to the lithostatic load of the crustal rocks. There is no specific requirement for this to be true, and clearly it cannot be true exactly at the vent if the external pressure is zero. Nevertheless, consideration of the likely maximum excess pressures in magma source regions, and maximum stress differentials across dike walls, both limited by the strength of host rocks, suggest that it is approximately true (Giberti and Wilson, 1990; Wilson and Head, 1981a, 2017).

**Table 6.** Conditions at the point where pyroclasts cease to be accelerated by the expanding gas when conduit shape permits subsurface sub-sonic to supersonic transitions.

| $n$ (mass %) | $D_{\text{choke}}$ (km) | $U_{\text{f1}}$ (m s$^{-1}$) | $T_{\text{knud}}$ (K) | $P_{\text{knud}}$ (Pa) | $\beta_{\text{knud}}$ (kg m$^{-3}$) | $B_{\text{knud}}$ (m) |
| --- | --- | --- | --- | --- | --- | --- |
| 3 | 0.59 | 355 | 1645 | 395 | 0.062 | 15.5 |
| 5 | 1.00 | 467 | 1605 | 385 | 0.037 | 26.4 |
| 7 | 1.41 | 558 | 1564 | 375 | 0.026 | 37.8 |
| 10 | 2.06 | 672 | 1501 | 360 | 0.018 | 55.8 |
| 20 | 4.38 | 942 | 1282 | 307 | 0.0092 | 126 |
| 30 | 7.02 | 1119 | 1061 | 254 | 0.0062 | 215 |
| 40 | 8.87 | 1229 | 851 | 204 | 0.0046 | 335 |

Comparison of Tables 5 and 6 shows that the opacity path length increases enormously as the pressure decreases, from millimeters at the choke point to tens to hundreds of meters when the Knudsen decoupling condition is reached. Unfortunately, without detailed knowledge of the shape of the conduit system and, particularly, the vent structure, we cannot say how the opacity of the stream of pyroclasts and gas changes along the path from the choke point to the Knudsen point. However, we can obtain useful information by making plausible assumptions about the radius of the assumed circular conduit at the choke point, $R_{\text{choke}}$, whether it is at the surface or at depth. Specifically, we choose values ranging from 1 to 30 meters, the choice to be justified shortly. Since we already know the speed, $U_{\text{choke}}$, and density, $\beta_{\text{choke}}$, of the flowing gas-pyroclast mixture at the choke point (Table 5), the mass flux $M$ passing through the choke level is

$$M = \pi R_{choke}^{2} \beta_{choke} U_{choke} \tag{27}$$

and in a steady or near-steady eruption this flux must be the same as that passing through the vent and passing through the Knudsen level above the vent. But we already know the speed, $U_{\text{f1}}$, and density, $\beta_{\text{knud}}$, at the Knudsen level (Table 6), so the radius of the erupting jet at that point must be $R_{\text{knud}}$ where

$$R_{knud} = \left( \frac{M}{\pi \beta_{knud} U_{f1}} \right)^{1/2} \tag{28}$$

## 2.3 Range of Parameters Used in the Explosive Eruption Model

There are seven free parameters in the explosive eruptive model described in Section 2.2, which are summarized in Table 7. The bubble-surface contact angle, $\theta_C$, is also listed but is not a free parameter: for each combination of the other parameters it is set to the smallest value that allows bubbles to nucleate (Section 2.3.3). We also looked at other parameters such as the film thickness required for bubbles to merge and determined that the ultimate pyroclast size distribution was not sensitive to these parameters, so we chose a single representative value. Each of the parameters is described in detail in Sections 2.3.1–2.3.6.

**Table 7.** Description of parameters used in the explosive eruption model and a description of the constraints on each parameter that determined the allowed input range.

| Parameter | Process | Constraint | Input Range |
|---|---|---|---|
| $n$ ($SO_2$ mass fraction) | Incorporation of volatiles into magma | --- | 2–12% |
| $C_S$ (sulfur solubility) | Exsolution of volatiles from magma | Experiments | 2,000–10,000 ppmw |
| $f_{O2}$ (oxygen fugacity of magma) | Exsolution of volatiles from magma | HST observations: $S_2/SO_2$ <0.005 | FMQ+1.2 to FMQ+3.7 |
| $\sigma_{LB}$ (liquid-bubble surface tension) | Bubble growth | Experiments | 0.025–0.110 |
| $\theta_C$ (bubble-surface contact angle) | Heterogeneous bubble nucleation | Minimum value that allows bubble nucleation | Not a free parameter: set for each combination of other parameters |
| $V_{CV}$ (volume fraction threshold for bubble coalescence) | Bubble coalescence | Natural samples and experiments | 50–80% |
| $V_F$ (volume fraction threshold for fragmentation) | Pyroclast formation | Natural samples and experiments | 50–85% |
| Eruptive mass flux | Eruption | Eruption models; plume ballistic models | $10^4$ –$10^8$ kg/s |

### *2.3.1 Thiofer $SO_2$ Mass Fraction (n)*

The mass fraction of $SO_2$ incorporated from the thiofers, $n$, is also the gas mass fraction of the pyroclasts-gas mixture rising in the dike. The volume fraction of gas changes as the gas expands, but the mass fraction of gas does not change. The dust/gas ratio is $(1-n)/n$. We vary $n$ over a range from 2% to 12% (50 values), chosen to be large enough to include the range of likely solutions.

### *2.3.2 Sulfur Solubility ($C_S$) and Oxygen Fugacity of the Magma ($f_{O2}$)*

We assume that there is sufficient buried sulfur in thiofers available to the rising magma that S is essentially saturated in the melt. The observation that the Prometheus plume has a very high $SO_2/S_2$ ratio implies that the sulfur is dissolved in the magma in its oxidized form. The maximum concentration of oxidized sulfur dissolved in a silicate melt, $C_S$, is relatively constant as a function of pressure down to its vapor saturation pressure, $P_v^{sat}$ (Zajacz and Tsay, 2019). We assume that $C_S$ is 5000 ppmw, similar to measurements of anhydrite S solubility in a basaltic melt by Zajacz and Tsay (2019) at ~60 MPa, and the same as the assumed initial concentration of the basalt considered by Hughes et al. (2023). However, the sulfur concentration at saturation varies with the magma composition, particularly with oxygen fugacity ($f_{O2}$) (O'Neill and Mavrogenes, 2022). We consider $C_S$ values from 2,000 to 10,000 ppmw. With less dissolved S the exsolved gas does not reach the fragmentation threshold: even for the most oxidized magma (FMQ+3.7) and the lowest liquid-bubble surface tension (0.025 N/m), none of the simulations that fragment at 2000 ppmw still fragment at 1000 or 500 ppmw. Our total explored range covers the range of measured S concentrations in silicate melts of various compositions (O'Neill and Mavrogenes, 2022; Hughes et al. 2023; Zajacz and Tsay, 2019).

To simulate bubble formation and growth using our modified code from Ohashi (2025), we need the sulfur solubility in our Io magma as a function of pressure. As the magma rises and pressure decreases, $SO_2$ is released causing bubbles to nucleate and grow. The solubility of sulfur in silicate melts is complex (Baker and Moretti, 2011) because dissolved S can occur in different valence states ($S^{2-}$ or $S^{6+}$) depending on the oxygen fugacity of the magma (Wallace et al., 2015). At higher pressures (>100 MPa) and oxidizing conditions, the solubility of $S^{6+}$ depends very weakly on pressure (Zajacz and Tsay, 2019), whereas for reducing conditions, where $S^{2-}$ dominates, the solubility increases with decreasing pressure (Smythe et al., 2017). Experiments of S solubility with variable pressure at tens of MPa down to 1 atm (0.1 MPa) are sparse and often yield conflicting results (Li and Ripley, 2009). Sulfur solubility experiments below 1 atm, important for Io with no appreciable atmosphere, are absent. In their exploration of Io’s Pele plume, Battaglia et al. (2014) estimated that sulfur-bearing gases driving the plume may be degassing at 2 km depth (~10 MPa). This estimate was based on the pressure of sulfurous vapor exsolution in experiments on terrestrial silicate melts reported by Gerlach (1986), Dixon et al. (1997), and Spilliaert et al. (2006), which showed a fast decrease in S solubility at pressures below ~50 MPa. This is consistent with results from the Sulfur_X degassing model (Ding et al., 2023), which show that reducing ($S^{6+}/\Sigma S < 0.1$), $H_2O$-poor ocean island basalts degas below ~50 MPa.

Hughes et al. (2023) explored the solubility of S using a silicate-$S_2$-$O_2$ ternary model. Figure 8 shows the predicted S solubility vs. pressure curves (Figure 8c in Hughes et al. (2023)) for the range of initial oxygen fugacities that yield a vapor with $SO_2/(S_2+O_2+SO_2)$ greater than 0.95, consistent with the gases seen in the Prometheus plume (a conservative lower bound based on the measurements of Jessup et al. (2004)). The starting concentration is 5000 ppmw, as above. However, the amount of dissolved S may be considerably lower, which we will also explore below.

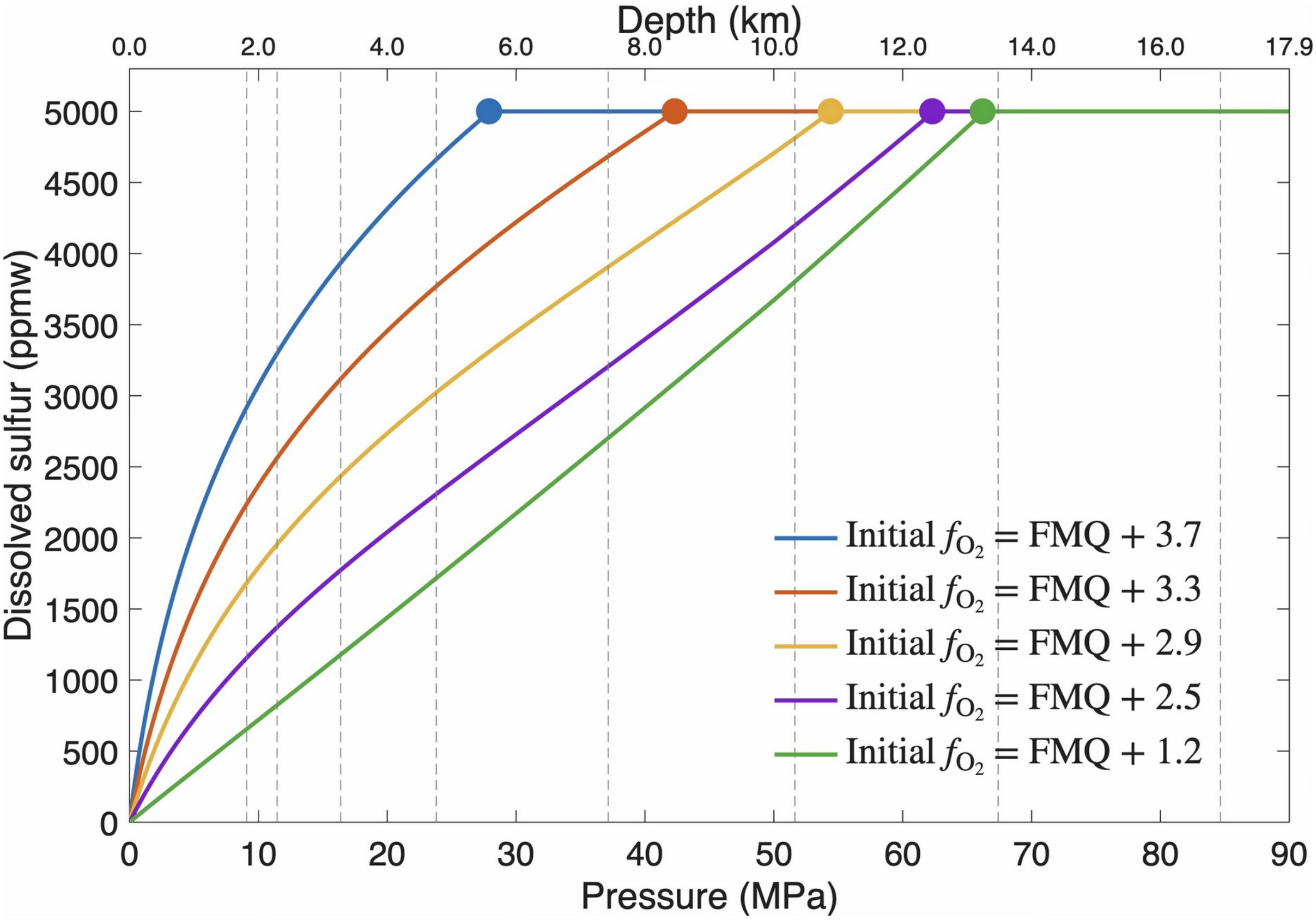

Figure 8. Dissolved sulfur in a magma of Hawaiian basalt composition as a function of pressure for a range of fO2, expressed relative to the Fayalite–Magnetite–Quartz buffer (FMQ). Data is from Hughes et al. (2023) for closed-system degassing (open-system degassing yields similar results). Filled circles represent the pressure of vapor-saturation ($P_v^{sat}$) for the five different $f_{O2}$ values. Above these values the silicate melt contains 5000 ppmw S. Vertical dashed lines represent the different fragmentation pressures listed in Table 3

Though our assumed Io magma has a different composition from that of the Hawaiian basalt used to generate the curves in Figure 8, the S solubility and S degassing behavior of the magma is most sensitive to oxygen fugacity, as described previously. For the S solubility model of Hughes et al. (2023), $f_{O2}$ from FMQ+1.2 to FMQ+3.7 (where FMQ is the Fayalite-Magnetite-Quartz buffer) generates a vapor that is >95% $SO_2$, so we use this range of S solubility vs. pressure curves in the model calculations.

### *2.3.3 Bubble-Surface Contact Angle ($\theta_C$)*

The contact angle, $\theta_C$, between the bubble and the surface it is nucleating on can promote the formation of bubbles in heterogeneous nucleation (Shea, 2017). Effectively, heterogeneous nucleation facilitates bubble formation by lowering the nucleation energy that is a trigonometric function of the contact angle. The contact angle varies with mineral type and crystal morphology. Fe-Ti oxides, especially magnetite, are among the best mineral types to promote bubble nucleation (Rust and Cashman, 2011). This microscopic quantity is nearly impossible to directly measure experimentally. Rather, the contact angle is constrained by measurements of the difference in pressure at which bubbles start to nucleate compared with homogenous nucleation (Gardner and Denis, 2004). Hajimirza et al. (2021) found that the bubble number densities in a wide range of Plinian silicic eruptions require heterogeneous nucleation on magnetite (perhaps as nanocrystals, Shea (2017)), which has a contact angle between 145 and 160 degrees. Heterogenous nucleation seems to be the dominant process for bubble formation in terrestrial magmas (Shea, 2017). For our Io magma, we will likewise allow for heterogeneous nucleation of bubbles. We start with $\theta_C = 0$ and increase $\theta_C$ until we find the minimum $\theta_C$ that results in bubble nucleation. Bubbles may not nucleate because, for example, the nucleation energy threshold is too high for a given surface tension or contact angle.

### *2.3.4 Liquid-Bubble Surface Tension ($\sigma_{LB}$)*

The liquid-bubble surface tension, $\sigma_{LB}$, is a microscopic parameter that differs from the macroscopic surface tension between a liquid surface and vapor (Hamada et al., 2010). The value of $\sigma_{LB}$, can change with magma composition, volatile content, temperature, and other factors. For heterogeneous bubble nucleation, the liquid-bubble surface tensions have been measured in experiments to vary between ~0.025 and ~0.110 N/m for various types of silicate melts (Shea, 2017; Nishiwaki, 2025), with most values in the middle of this range (~0.07). This range of values is what we will assume for our Io magma.

### *2.3.5 Volume Fraction Threshold for Bubble Coalescence ($V_{CV}$)*

Percolation theory predicts the critical vesicularity volume, $V_{CV}$, may be as low as 30%, but measurements in natural samples are significantly higher (Rust and Cashman, 2011). Estimates of $V_{CV}$ between 60% and 83% in silicic Plinian eruptions are based on the vesicularity measurements in preserved pumice clasts (Kaminski and Jaupart, 1997; Gardner et al., 1996; Sparks, 1978). Decompression experiments by Hamada et al. (2010) indicate that $V_{CV}$ is at least 40-50%. If $V_{CV}$ is above the fragmentation threshold ($V_F$), it will have no effect on the bubble size distribution. In our Io magma, we assume that the $V_{CV}$ is between 50% and 80%.

### *2.3.6 Volume Fraction Threshold for Fragmentation ($V_F$)*

As the magma rises in the dike, the expanding gas will take up a larger volume of the gas-pyroclast mixture until it reaches some critical volume fraction $V_F$ and the mixture catastrophically fragments, forming the pyroclasts we see in the plume. This value is usually taken as ~75% (Sparks, 1978), although Jaupart and Vergniolle (1989) suggest 85%, the value adopted by Wilson and Head (2017) for lunar basaltic eruptions. Plinian pumices indicate fragmentation at vesicularities as low as ~64% (Gardner et al., 1996), and decompression experiments show that magma with lower $V_F$ fragments if the pressure drop exceeds a threshold that varies inversely with porosity (Spieler et al., 2004; Gonnermann, 2015). We therefore consider a wide range of 50% to 85% for $V_F$.

## 2.4 Computer Simulations of Pyroclast Sizes

Using the Matlab bubble code described in Section 2.2.5, we calculated the final bubble size distribution when $V_F$ is reached for the ranges of $C_S$, $f_{O2}$, $\sigma_{LB}$, $V_{CV}$, and $V_F$ described in the previous sections. Eight uniformly spaced values were chosen over the allowed ranges for each of $C_S$, $\sigma_{LB}$, $V_{CV}$, and $V_F$; for $f_{O2}$ the simulations used the five curves shown in Figure 8. This resulted in 20,480 total bubble simulations which were run on the Stokes CPU cluster (Intel Xeon processors) at the University of Central Florida's Advanced Research Computing Center. Tolerances and array sizes in the Matlab code were set so that the final size distribution was smooth and precise. The time it took to run a simulation varied (due to variable step size in the ode solver), but typically it was a few to several minutes. Of all the simulations run, 13% did not nucleate bubbles, 77% do not reach the critical fragmentation threshold by 1 m depth (uncertainty in the final size distribution was too high for the simulations that ended shallower than this), and 10% (1,302 simulations) are valid. We took these 1,302 conduit cases as the 1,302 valid pyroclast size distributions that were then used to simulate the Prometheus plume.

## 2.5 Simulated Plumes Constrained to Prometheus Observations

The candidate plumes are our pyroclast plume simulations (Section 2.4): 1,302 conduit cases, each giving a pyroclast size distribution from bubble fragmentation, at 50 gas mass fractions n = 2–12%, yielding 65,100 simulations in all. Each simulation gives the number of pyroclasts per size bin (each conduit case has its own size bins) on a 1.63 km grid in height above the vent and distance from the plume axis, scaled to an eruptive mass flux of $10^6$ kg $s^{-1}$. The simulations contain only these coarse pyroclasts.

### *2.5.1 Colors Constrain the Concentration of Fines in the Plume*

Various studies (see Section 1.1.3) have claimed that the plumes require a population of submicron particles as well, which the magma fragmentation simulations do not produce. We therefore add a separate fines component to each simulated plume when computing its image: 200-nm $SO_2$ particles (based on the color analysis of plumes imaged by Galileo in Geissler and McMillan, 2008) launched within 45° of the vertical at the plume's own speed, $(2gH)^{0.5}$ with H the simulated plume height, and following ballistic paths. Their mass is a fraction $f$ of the pyroclast mass. A plume model is thus a simulation, a fines fraction $f$ and a mass multiplier $W$ (Section 2.5.3). The color of the plume depends sensitively on the concentrations of fines in the plume. $f$ is not an output of the simulations; it is limited by the plume's colors, and the image fit then selects within that range (Section 3.1).In the optically thin plume, a model's color depends on the simulation and $f$ but not on $W$: the nearly gray pyroclasts (model blue/red ≈ 0.85 in the JunoCam filters) and the blue fines (≈ 2.4–2.7) are mixed in a proportion set by $f$ and by how much light the simulation's pyroclasts scatter per unit mass. The colors therefore fix the allowed $f$ for each simulation, and the image (Section 2.5.3) fixes $W$.We do not also require a fines/gas mass ratio, $f(1 - n)/n$ with $n$ the simulation's gas mass fraction, because none has been measured for Prometheus. HST measured Prometheus's gas, $0.6 \pm 0.4 \times 10^7$ kg of volcanic $SO_2$ aloft in December 2001 (Jessup et al., 2004; Jessup and Spencer, 2012, Table 5), but not its dust. HST did measure fine-dust/gas mass ratios in three other plumes (Jessup and Spencer, 2012, Section 5.2): 0.006–0.11 for Tvashtar (2007), 0.013–0.25 for Pele, and 0.02–0.18 for Pillan (1997). Tvashtar and Pele are Pele-type plumes; the dust mass HST found in Pele in 1999 is 4–30 times below that of Pillan in 1997 (Jessup and Spencer, 2012). Pillan's 1997 eruption is the closest analog: a Prometheus-type plume (Geissler and McMillan, 2008), seen 99 km high by Galileo and up to 200 km by HST, which left a dark, quasicircular deposit of silicate ash 245 km in radius surrounded by a bright rim 35 km wide (Geissler et al., 2004). Prometheus's deposits of 1996–1998 were likewise dark and bright rings around the vent: a ring 155 km in radius that darkened between Galileo orbits G2 and E4, with new bright deposits inside it (Geissler et al., 2004). Pillan's fines/gas ratio comes from $1.8–5.5 \times 10^{10}$ g of $SO_2$ dust with mean radii 0.035–0.05 µm (Mie fits to the plume's 0.30–0.42 µm brightness) and $3–8 \times 10^{11}$ g of gas (from the plume's absorption at 0.26 µm). We compare the fines/gas ratios of our fitted models with these values (most importantly, Pillan), in Section 3.4.Because the plume's color may have changed over time (Section 3.1), we apply the color constraint separately for each view, using plume colors from the same image where they exist, and otherwise the most suitable colors available:

- the four Voyager 1 views: the plume color of the 1979-03-04 color sequence (UV, violet, blue, clear, green and orange frames taken within 10 min; Section 2.5.3); the 1979-03-05 frames, taken a day later in the clear filter only, use the same range;
- Galileo G8, C9 and E11: the plume I/F on the axis, 15–35 km above the vent, in our own calibrated violet, green and red frames taken with the fitted frame (Section 2.5.3);
- Galileo G2, which has violet frames only: the G8 range, simulation by simulation (G8 was taken eight months later at a similar phase, 86° against 74°);
- Galileo C22 and the three New Horizons views: the E11 range, simulation by simulation. C22's own color frames bound f only from below, and the LORRI camera has no color filters. E11 was seen at 102°, the phase of the 2007 February 28 LORRI frame (C22: 96°). For New Horizons this assumes that f did not change after 1997;
- JunoCam PJ60: the plume's blue/red and green/red ratios from the blue, green and red framelets of the same image, corrected for JunoCam's filter-to-filter calibration error (Section 2.5.3); the two PJ62 frames use the PJ60 range with their own lower limit.

For each view, a simulation is a candidate only if some value of f matches the colors used for that view. The colors also limit the pyroclast size. No value of f matches the G8 and C9 colors for 7,336 of the 65,100 simulations, mostly those with a mass-median pyroclast diameter above about 150 µm. Large pyroclasts were also absent in 1979: the Voyager colors exclude all 4,100 simulations with mass-median diameters above 300 µm, as do the G8 and C9 colors. We therefore assume that the pyroclasts stayed within this size range after 1997, and for E11, C22 and New Horizons, whose E11 colors alone would allow larger pyroclasts, a simulation is a candidate only if the G8 and C9 colors also allow it. This gives 57,764–64,406 candidate simulations per view: 60,850 for Voyager, 59,801 for G2 and G8, 57,764 for C9, E11, C22 and New Horizons, and 64,258–64,406 for JunoCam.Each candidate is fitted to the image twice, with the smallest and the largest $f$ its colors allow, except for the Voyager views. There the colors rule out only small and very large f, leaving a wide range (median 0.66–9.9% over the candidate simulations), so we fit each candidate at six values of f spaced evenly in log f between the two ends. Within that range, models with f ≈ 0.5–2% match the images best, and 95% of the models we keep have f = 0.6–2.5% (Sections 2.5.3 and 2.5.4).

### *2.5.2 Model Images*

For each view we compute the image that each candidate plume would produce in that camera. The optical depth of each grid cell along the line of sight follows from the mass per size bin and the Mie extinction of basalt pyroclasts, averaged over the camera band and the solar spectrum; for the fines we use 200-nm $SO_2$ spheres (Geissler and McMillan, 2008). The single-scattered I/F of a cell is its optical depth times $ω P(Θ)/4$ at the view's scattering angle $Θ = 180° −$ phase, weighted over the size distribution. Where the plume is not optically thin, the I/F is multiplied by the ratio of multiple- to single-scattered I/F from Monte Carlo radiative transfer, as a function of the effective pyroclast size, the fines' share of the extinction, the optical depth and the phase angle (tabulated phases within 6° of the view's; the two New Horizons views at 150–151° lie beyond the table and are treated as thin, where their low optical depths make this accurate). The phase functions of smooth spheres make the plume's brightness change too strongly with phase angle, resulting in phase-dependent estimates of the plume mass. The New Horizons LORRI images were taken over about four days, so it is likely that the plume's mass (and the relative contributions of gas, pyroclasts, and fines) was constant during this time. Fitted with the Mie phase functions, however, the same models give an apparent plume mass, $m_Mie(α)$, that changes with phase angle $α$: 1.7–2.0× the 102° value at 31°, and 0.23–0.30× the 102° value at 150–151°. Nonspherical particles, including volcanic ash, have much flatter phase functions at side-scattering angles than equivalent spheres (Mishchenko et al., 1997; Muñoz et al., 2004). Crystallites inside the pyroclasts or volatile coatings on their surfaces may also contribute. To account for the flatter-than-Mie phase function, we assume that the true phase curve is $s'(α) = s(6°)^{b} s(α)^{(1-b)}$. Here $s(α) = ω P(180° - α)/4$ is the Mie model's light per unit optical depth, with $ω$ the single-scattering albedo and P the phase function, averaged over the model's own mixture of pyroclast sizes and fines. This is the Mie curve flattened toward its value at 6°, the phase of the Voyager March 5 frames. With the flattened curve the plume mass is $m'(α) = m_Mie(α) [s(α)/s(6°)]^{b}$, and a least-squares fit gives b = 0.69 (allowed range 0.40–0.77), for which the masses from all the LORRI frames agree with the 102° value to within about 16%. LORRI is unfiltered, so b is measured only in its broad band. We assume that the correction factor found in that band, $[s(6°)/s(α)]^{b}$, applies in every band and at every epoch, to both the pyroclasts and the fines. The correction therefore does not change the model colors at a given phase, and the fines fractions derived from them (Section 2.5.1) are those of the Mie model. The correction is applied to the single-scattered light only. The factor R by which multiple scattering changes the I/F comes from Monte Carlo tables (above) computed with the standard Mie phase functions.The model is placed on the sky plane using the view geometry: a point at height z above a vent lying $δ = |e - 90°|$ in front of or behind the limb (e the emission angle at the vent) appears at $y = (R + z) \cos δ - R$ above the limb (R = 1821.5 km), and nothing is seen below the limb. The image is smoothed to the frame's pixel scale and point-spread function and sampled at the observed pixels. For the two 1979 March 4 frames the point-spread function is measured from Io's limb away from the plume: the limb profile of the sharp March 5 frame C1637748 matches theirs when blurred by a further Gaussian of $σ$ = 16 km (C1635436) and 19 km (C1635438), which gives a point-spread function of 1.05 and 1.25 pixels. This blur also raises the measured height of the plume: C1637748 blurred to the March 4 resolution has its 10%-of-peak height 83–88 km above the limb instead of 71 km.

### 2.5.3 Fit to Each View

Each plume model has one free parameter, the mass multiplier $W$. $W$ scales the mass in every grid cell of the simulation, pyroclasts and fines alike, so the model’s eruptive mass flux is $W \times 10^{6}$ kg $s^{-1}$ and every optical depth in the model is proportional to $W$. We compare the model image (Section 2.5.2) with the observed image at every pixel more than 7 km or one pixel (whichever is larger) above the limb. A background is first removed from each image: a plane for Voyager and Galileo, and a level per pixel row plus a linear term along the limb for New Horizons and JunoCam, whose frames contain scattered light from Io’s disk. The background is fitted by linear least squares to the observed and the model image separately and subtracted from each, so that any plume light removed with the background is removed from both. With $I_i^{obs}$ the observed and $I_i(W)$ the model I/F in pixel $i$, both after background removal, we choose the $W$ that minimizes

$$\chi^2(W) = \sum_i \frac{\left[I_i^{obs} - I_i(W)\right]^2}{\sigma^2} \tag{29}$$

where $σ$ is the scatter of the background-subtracted sky more than 150 km (Voyager, Galileo) or 250 km (New Horizons, JunoCam) from the plume axis. Where the plume is optically thin, the model I/F is proportional to the optical depth, so $I_i(W) = W I_i(1)$. $\chi^2$ is then a quadratic in $W$, and its minimum is at $W = \sum_i I_i^{obs} I_i(1) / \sum_i I_i(1)^2$. Where the plume is optically thick, the model I/F grows more slowly than $W$, and we find the minimum

numerically.The fines fraction used for each view is its allowed range, as described in Section 2.5.1. For Galileo G8, C9 and E11 we fit the mean plume I/F in our own violet, green and red frames, measured within 17 km of the plume axis and 15–35 km above the limb, with a line of sight through fines and pyroclasts of a single size, the simulation's Sauter mean diameter ($\Sigma n_i d_i^3/\Sigma n_i d_i^2$, the size with the same volume-to-area ratio as the full distribution) on the plume axis 25 km above the vent. For each $f$ the mass column along the line of sight is a free parameter, and multiple scattering is included, so the plume may be optically thin or thick. A value of $f$ is allowed if the best-fitting I/F agrees with the data in all three filters within $3\sigma$, with errors of 10% of the I/F plus the noise of the region mean.For JunoCam PJ60 and the two PJ62 frames we use the plume's blue/red and green/red ratios, summed over the plume core 25–80 km above the vent and within ~45 km of the axis after background removal. We correct the relative calibration of the JunoCam filters using Io's disk: the disk spectrum in the Galileo E11 violet, green and red frames (102° phase, against 103° for PJ60), interpolated to the JunoCam band centers (from the bandpasses of Ravine et al., 2025, and an approximate detector response), gives factors of 1.41 for blue/red and 1.32 for green/red. The model color is calculated over the same region, for an optically thin plume, and f is allowed where the model agrees with the two corrected color ratios within their noise plus a 10% relative calibration uncertainty ($\chi^2 \leq 5.99$, 95% for two ratios). PJ60 (blue/red 1.75 ± 0.16, green/red 1.78 ± 0.10 after the correction) then allows f = 0.41–2.9% (median over the simulations), which overlaps the Galileo-era ranges and extends higher. The PJ62 colors (2.01 ± 0.32 and 1.32 ± 0.23 for C00102; 1.46 ± 0.54 and 2.03 ± 0.62 for C00103) are noisier and, after the correction, place no upper bound on $f$; the PJ62 frames therefore use PJ60's range, each keeping its own lower limit. Over the kept models $f$ = 0.01–5.3% in all three JunoCam frames, against 0.26–2.4% for the Galileo views of 1997 (Section 3.1). For the four Voyager views we use the 1979-03-04 color sequence: the UV, violet, blue, clear, green and orange frames C1635434, C1635438, C1635440, C1635436, C1635432 and C1635442 (band centroids 338, 413, 481, 476, 567 and 592 nm), taken within 10 min at 8° phase and 15 km/px. In each frame we fit Io's limb, subtract from each pixel the mean I/F at the same height 150–190 km along the limb on both sides of the plume, and average the remaining (excess) I/F over the plume core, 25–80 km above the vent and within 45 km of the plume axis. Relative to the clear frame the plume is 0.67 (UV), 0.93 (violet), 0.99 (blue), 0.92 (green) and 0.78 (orange) times as bright. The noise of these ratios is 1–3%, and they change little with the region chosen. The model and test are the same as for the Galileo color frames. The errors are 10% of the I/F (25% for the UV frame) plus the measured noise.

### *2.5.4 Selecting the Models That Fit Each View*

For each view, a model (simulation and $f$) is kept if:

1. Its plume top lies inside the simulation grid: the on-axis optical depth in the top cell (103.6 km) is below 10% of its peak above 15 km, so the model's height is not set by the grid edge;
2. Its fitted mass multiplier $W$ is less than 500 (an eruptive mass flux below $5 \times 10^8$ kg $s^{-1}$). The fit reaches larger $W$ only for models that stay fainter than the observed plume no matter how much mass is added;
3. Its fit is not saturated: the fitted mass is at most 5 times the mass the same model needs in the optically thin limit. Beyond this the plume core is so thick that its brightness no longer measures its mass;
4. For the Voyager views only, the on-axis optical depth above 95 km is at most 0.05 ($3\sigma$ of the Voyager sky noise), since Voyager's sky is dark enough to show no plume there;

5. For the JunoCam views only, its plume height, measured on the model image as on the data (the highest point where the on-axis I/F is still 10% of its peak above 15 km), lies within $2\sigma$ of the published height of that frame (Ravine et al., 2025, Table 4). The faint JunoCam images cannot tell plume heights from 40 to 110 km apart by themselves;
6. Its $\chi^2$ is within 50% of the lowest $\chi^2$ among the models passing 1–5.

For step 6 we use a relative $\chi^2$ cutoff instead of an absolute one because the misfits are dominated by systematic differences in plume shape rather than pixel noise. We set the tolerance from how reproducibly the models are ranked in pairs of images of the plume taken 1.5 minutes to about an hour apart: the two Voyager frames of 1979 March 5, the Voyager clear and violet frames of 1979 March 4, the two Galileo G2 frames and the New Horizons 150° and 151° frames (Table 1). The plume likely does not change much in such a short time interval, so differences between the two images of a pair reflect noise, pointing, background, calibration, the modeling of slightly different viewing geometries, and, for March 4, the different filters. In each image we score every model by how much worse it fits than the best model: $100 \times (\chi^2 / \chi_{best}^2 - 1)$. If these scores reflected real differences in fit of the plume, a model would score about the same in both images of a near-simultaneous image pair. Instead, a model's score changes between the two images by a median of 35% (Voyager, March 5), 44% (Voyager, March 4), 45% (New Horizons) and 207% (Galileo G2), for models within a factor of 2 of the best $\chi^2$ in either image (a median of 44% across the four pairs). The model that fits the Voyager March 4 clear image best scores 45% in the violet image. Differences in score below about 50% therefore do not show that one model fits better than another, and we keep every model that scores within 50% of the best.Between 2,812 and 30,450 models are kept per view (Table 8). Figures 9 and S1–S3 show, for every view, the observed image, the best kept model, the residual and the on-axis profile with a sample of the kept models. For New Horizons the error bars are smaller than the symbols, and the best $\chi^2$ per pixel (15–51) is large because the sky noise is very small, so the residuals are dominated by model–data differences rather than noise.

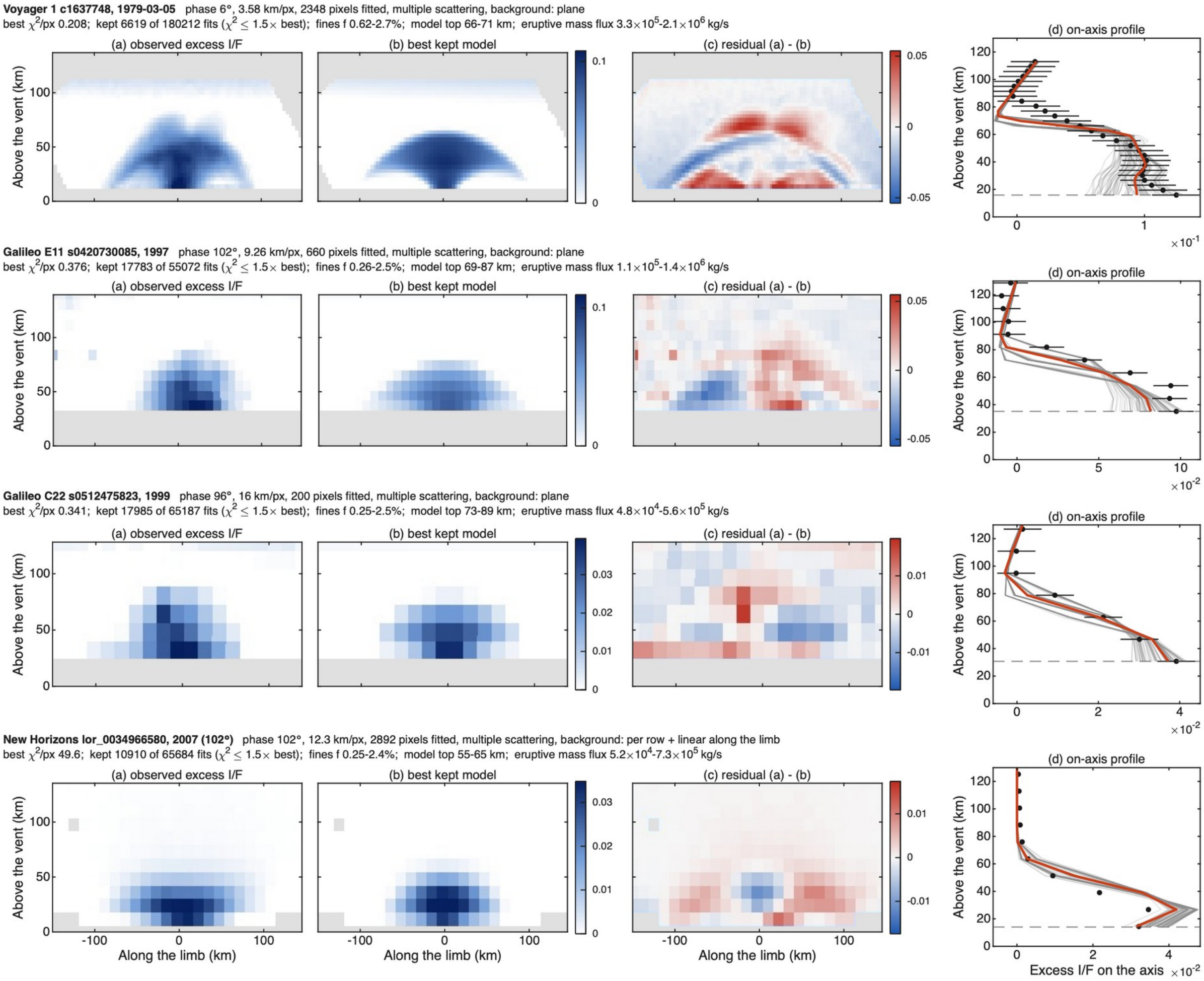

Figure 9. Plume models fitted to four observations. (a) Observed I/F with the fitted background removed. (b) The best-fitting plume model kept for the view, on the same intensity scale. (c) Residual: (a) − (b). (d) Height above the vent vs. I/F. Black points are the data, with $\pm 1\sigma$ sky noise; the red line is the best fit; gray lines are 100 randomly drawn kept models; the dashed line marks the lowest observed row, below which columns are extrapolated.

### ***2.5.5 Pyroclast Column Densities***

For each kept model we compute the pyroclast column density $\Sigma(z)$: the pyroclast mass per unit area along a horizontal line of sight through the plume axis at height z above the vent, as the plume is seen from the side. A collector flying through the plume along that line would collect a mass of $\Sigma$ per unit area. $\Sigma$ is the mass of the simulated pyroclasts along that line, scaled by the fitted mass multiplier $W$. The fines are not included (~1% of the pyroclast mass). Heights below the lowest observed row are obscured by Io's limb, so the column there comes from the model alone. We correct it with the brightness on the axis in the lowest observed row: if the observed plume there is, for example, 20% brighter than the model, the model column below that row is raised by 20%. The correction decreases linearly to zero one pixel above the lowest observed row. The quoted allowed ranges for the column densities at different altitudes above the vent are derived from the spread of plume models that fit each image.

# 3 Results

We first use the plume colors to estimate the fraction of fine particles in the plume (Section 3.1), because a change in plume brightness between epochs could come from a change in the concentration of sub-micrometer fines rather than in the pyroclast mass. With the fines fraction set by the colors, the images give the pyroclast column through the plume axis (Section 3.2). Section 3.3 follows the column through time, and Section 3.4 compares the implied fines and gas with HST observations. Sections 3.5–3.8 give the pyroclast sizes, the $SO_2$ mass fraction and eruptive mass flux, the heat loss of the erupting mixture, and the energetics of the rootless conduit model**.**

## 3.1 Concentration of Fine Particles in the Plume Derived From Plume Colors

Large pyroclasts alone cannot reproduce the color of the Prometheus plume. In every view with a color set of its own, a plume of basaltic-glass pyroclasts alone is too red (Figure 10). Adding 200-nm $SO_2$ fines at a fraction $f$ of the pyroclast mass makes the plume bluer, and too many fines make it too blue. The allowed range of $f$ depends on the pyroclast size. Figure 10 shows the allowed range for 50-µm pyroclasts in each observation with color data (for JunoCam, for the example simulation 37_13). In the comprehensive model fits, $f$ is found for each simulation from its own pyroclast size distribution. Across the fits kept in each view (Table 8), $f$ is 0.6–2.7% in 1979 and 0.26–2.5% in 1997. For G8 and C9 the color ratios alone allow almost any $f$ for some pyroclast size distributions. The limits on $f$ then come from the brightness profile of the plume, because an optically thick plume levels off at a brightness set by $f$ (Section 2.5.3). The G8 and C9 colors also rule out most size distributions with mass-median diameters above about 150 µm (Sections 2.5.1 and 3.5).

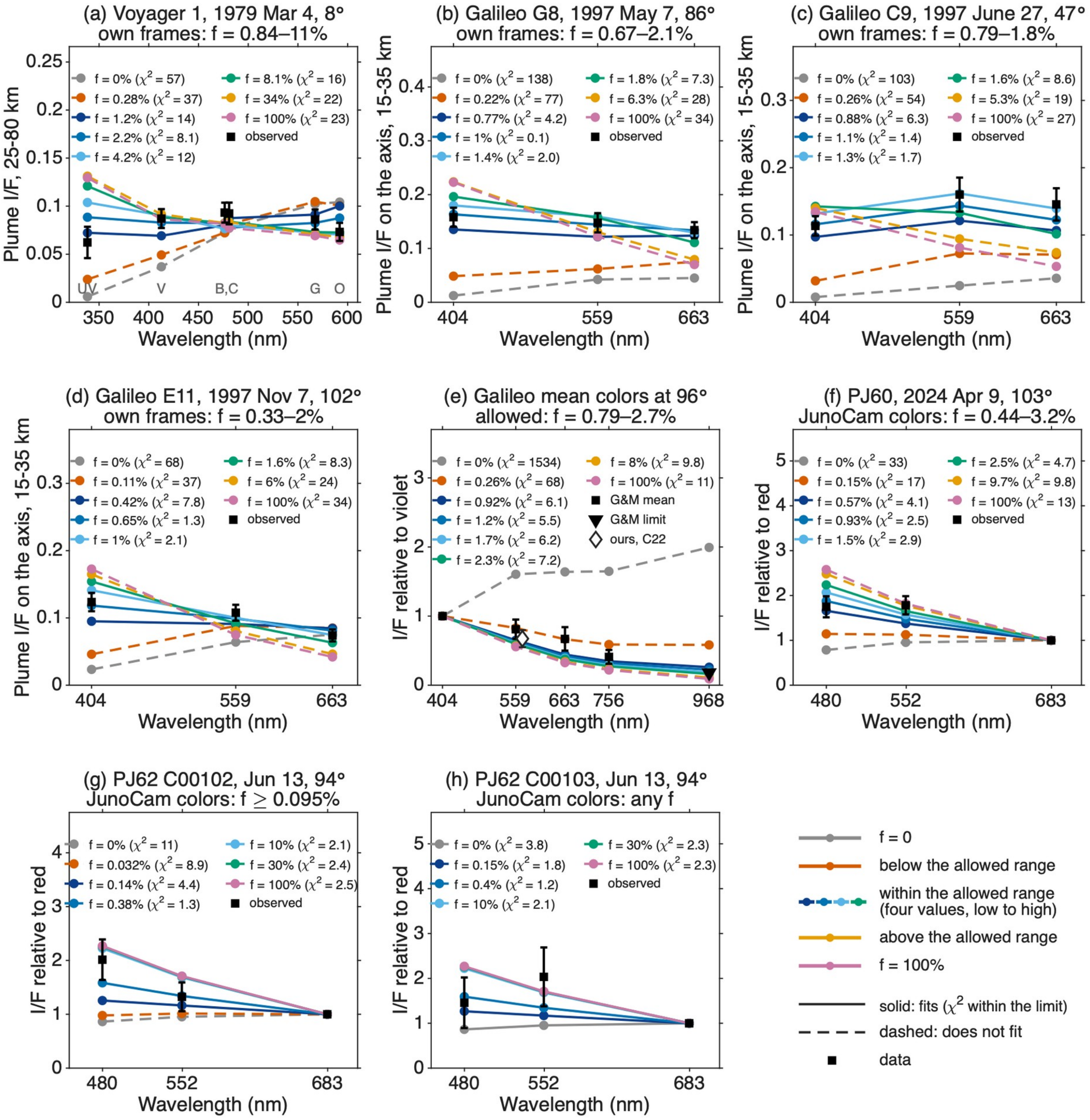

Figure 10. Fines fraction f allowed by the plume colors, for every view with a color set of its own. (a) Voyager 1, 1979 March 4. (b–d) Galileo G8, C9 and E11, from our own frames. In (a–d) the model is a line of sight through 50-µm pyroclasts and 200-nm $SO_2$ fines at a fraction f of the pyroclast mass. (e) The mean Galileo plume colors (Geissler and McMillan, 2008) at the 96° phase of C22, for comparison only. (f–h) JunoCam PJ60 and PJ62, for the example simulation 37_13 (optically thin pyroclasts over the measured region, fines in their 45° cone). Solid curves fit the colors; dashed curves do not. G2 (violet only) takes the G8 range (8 months apart, similar phase); C22 and New Horizons take the E11 range (similar phase).

Two views have no usable color set of their own. The Galileo G2 frames were taken in the violet filter only, and the New Horizons LORRI camera is panchromatic. For these views we use the fines fraction constrained by another observation: G2 (1996 September, 74° phase) uses the G8 range of fines (1997 May, 86°), and the three New Horizons frames use the E11 range (1997 November), which was measured at 102°, the same phase as the 2007 February 28 frame from LORRI. We also use the E11 range for C22 (1999 August, 96°).As a consistency check, we also calculate the fines fraction allowed by the mean Galileo plume colors (Geissler and McMillan, 2008), tested at the 96° phase of C22 (Figure 10e). They allow f = 0.79–2.7% for 50-µm pyroclasts, which overlaps the ranges from our own G8, C9 and E11 color frames (0.33–2.1%). The green/violet ratio we measured for C22, 0.67 ± 0.12, agrees with the mean ratio, 0.81 ± 0.14. At other phases the mean colors set no upper limit (74° and 86°) or no mixture fits them (47° and 150°), so we do not use them in the fits.The fines fraction is therefore the same within the uncertainties at every epoch where it can be measured: the 1979, 1997 and 2024 ranges overlap at about 1–2%. The ranges are wide, so the colors are consistent with a constant $f$, but also cannot exclude a change of a factor of a few. We take $f$ as unchanged between epochs and interpret the changes in plume brightness as changes in pyroclast mass.

### 3.2 Pyroclast Column Densities

With the fines fraction constrained by the colors, each plume image (Figure 3) constrains the pyroclast column density. For every simulation and allowed fines fraction, we fit the mass multiplier to the image, and the column densities of all the models that fit (Section 2.5.4) give the range of allowed column densities for that view. Table 8 lists, for each view, the median and central 95% of the column at 10, 25 and 50 km above the vent over the plume models kept for that view, and Figure 9 shows the full profiles. At 50 km the lower limits reach zero in several views, because some kept models are shorter than 50 km. Plume heights depend on how and at what resolution they are measured. Measured in the same way in every frame, as the highest point on the plume axis where the I/F is still 10% of its peak (Table 8), the New Horizons plume is 61 ± 12 km high in the 2007 February 28 frame (102° phase, 12.3 km per pixel) and 84–88 ± 23 km in the two March 2 frames (150–151°, ~23 km per pixel). The 80 km reported by Spencer et al. (2007) lies between these values. Coarser resolution raises the measured height, as blurring the Voyager March 5 frame to the March 4 resolution raises its height from 71 to 83–88 km (Section 2.5.2). For the same reason, most of the models kept for the February 28 frame end below 50 km, yet blurred to its 12.3-km pixels they still reach the observed 61 km, so the column at 50 km is not determined for that frame. Phase angle also matters: with the February 28 frame blurred to the resolution of the March 2 frames, the plume still appears ~18 km taller at 150–151° than at 102°, and its upper part, 70–100 km above the vent, is 1.5–1.9 times brighter relative to the core. Our models, in which the fines are distributed like the pyroclasts, do not reproduce this; it would require an upper plume with few fines, or with additional grains ~0.5 µm across. Because the model images are blurred to the resolution of each frame and fitted pixel by pixel, the fitted columns do not depend on how the height is measured.

**Table 8.** Plume models fitted to each limb view: fines fraction, pyroclast size, $SO_2$ mass fraction, eruptive mass flux, and pyroclast mass column through the plume axis (mg $cm^{-2}$, side view) at 10, 25 and 50 km above the vent, the last as median (central 95%) of the plume models kept for each view.

| | | | | | | | | Pyroclast mass column (mg $cm^{-2}$) | | |
|---|---|---|---|---|---|---|---|---|---|---|
| View | Date | Height (km) | Models kept | Fines $f$ (%) | Mass-median diameter (µm) | $SO_2$ mass fraction $n$ (%) | Eruptive mass flux ($10^5$ kg $s^{-1}$) | 10 km | 25 km | 50 km |
| *Voyager 1* | | | | | | | | | | |
| c1637748 | 1979-03-05 | 83 ± 5 | 6,619 | 0.62–2.7[a] | 52 (37–76) | 4.9 (4.7–5.3) | 8.7 (3.6–19) | 24 (6.9–92) | 9.9 (3.8–24) | 6.5 (2.5–16) |
| c1637750 | 1979-03-05 | 81 ± 5 | 5,590 | 0.62–2.6[a] | 52 (37–76) | 4.9 (4.4–5.3) | 11 (4.0–31) | 32 (7.8–118) | 13 (4.4–42) | 8.6 (2.9–27) |
| c1635436 | 1979-03-04 | 97 ± 15 | 7,756 | 0.66–2.2[b] | 57 (39–121) | 5.3 (4.4–5.9) | 24 (9.6–66) | 45 (14–218) | 23 (7.2–121) | 17 (6.1–69) |
| c1635438 (violet) | 1979-03-04 | 99 ± 15 | 2,812 | 1.4–2.3[b] | 59 (39–107) | 5.1 (4.4–5.5) | 25 (15–50) | 50 (25–132) | 26 (12–71) | 18 (9.8–42) |
| *Galileo SSI* | | | | | | | | | | |
| G2 s0359722942 | 1996-09-05 | 79 ± 19 | 30,450 | 0.64–2.5[c] | 58 (38–119) | 4.9 (3.6–6.1) | 3.6 (1.4–19) | 7.6 (2.3–95) | 4.0 (1.1–63) | 2.1 (0–9.8) |
| G2 s0359729642 | 1996-09-05 | 87 ± 19 | 11,651 | 0.64–2.5[c] | 59 (39–116) | 4.9 (4.2–5.5) | 6.2 (2.7–20) | 12 (4.6–69) | 6.5 (2.4–39) | 4.5 (1.6–22) |
| G8 s0394505123 | 1997-05-07 | 98 ± 10 | 17,237 | 0.64–2.5[b] | 58 (39–121) | 4.7 (3.8–5.5) | 4.4 (1.8–13) | 9.8 (3.4–46) | 5.4 (1.9–23) | 3.2 (0.87–12) |
| C9 s0401785407 | 1997-06-27 | 74 ± 17 | 8,300 | 0.66–2.2[b] | 57 (38–90) | 5.1 (4.7–5.5) | 6.4 (2.9–13) | 13 (5.3–34) | 6.8 (2.8–18) | 4.6 (1.9–11) |
| E11 s0420730085 | 1997-11-07 | 93 ± 9 | 17,783 | 0.26–2.5[b] | 57 (38–106) | 5.5 (4.7–6.3) | 3.8 (1.2–12) | 8.5 (2.3–39) | 4.3 (1.2–20) | 2.6 (0.76–9.7) |
| C22 s0512475823 | 1999-08-13 | 73 ± 16 | 17,985 | 0.25–2.5[d] | 58 (38–111) | 5.5 (4.7–6.3) | 1.7 (0.53–4.7) | 3.2 (0.93–12) | 1.6 (0.47–5.8) | 1.1 (0.33–3.8) |
| *New Horizons LORRI* | | | | | | | | | | |
| lor_0034966580 | 2007-02-28 | 61 ± 12 | 10,910 | 0.25–2.4[d] | 60 (39–113) | 3.8 (3.2–4.2) | 1.4 (0.58–5.5) | 4.3 (1.4–26) | 2.8 (0.96–16) | —[e] |
| lor_0035136929 | 2007-03-02 | 88 ± 23 | 14,428 | 0.25–2.5[d] | 58 (38–110) | 5.1 (4.4–5.7) | 1.3 (0.61–3.8) | 2.6 (1.1–9.4) | 1.3 (0.56–4.9) | 0.95 (0.40–3.4) |
| lor_0035140199 | 2007-03-02 | 84 ± 23 | 19,471 | 0.25–2.5[d] | 58 (38–109) | 4.4 (3.6–5.5) | 1.2 (0.59–3.7) | 2.9 (1.3–10) | 1.7 (0.69–6.1) | 0.85 (0–3.3) |

Height: the plume height measured on the image (highest point where the on-axis $I/F$ is 10% of its peak above 15 km), for reference; it is not imposed. Models kept: plume models whose image $\chi^2$ is within 50% of the best fit to that view (Section 2.5.4). Fines $f$: central 95% of the fines fraction of the kept models, % of the pyroclast mass; Voyager: six values of $f$ per simulation. E11, C22 and New Horizons keep only the simulations whose pyroclast sizes the G8 and C9 colors also allow (mass-median below about 150 µm). Mass-median diameter, $n$ and eruptive mass flux: median (5–95%) over the kept models. Mass-median diameter: of the pyroclasts aloft in each simulated plume (the same at the vent within 1%); over all 65,100 simulations it is 61 (39–526) µm. [a] From the 1979-03-04 color sequence, taken a day earlier. [b] From the view’s own color (Voyager 1979-03-04 sequence; Galileo G8, C9 and E11 color frames). [c] G8’s range, simulation by simulation: G2 has violet frames only, and at its 74° phase the mean Galileo plume colors set no upper limit on $f$. [d] E11’s range, simulation by simulation, with $f$ assumed unchanged since 1997: LORRI has no color, and E11 was seen at the same 102° phase; C22 (96°) has its own color frames, but they bound $f$ only from below.

All fits include phase correction (Section 2.5.2). A lower limit of 0 at 50 km means some kept models end below 50 km, not that the plume does. [e] Not determined: with 12.3-km pixels, most kept models end below 50 km, yet blurred to this resolution they still reach the observed 61 km (Section 3.2).

The allowed column density ranges per view are wide, typically a factor of 10–30 at 10 km, because simulations with different pyroclast sizes, launch angles and speeds reproduce the same image about equally well. The phase correction (Section 2.5.2) is applied in all fits. Over its allowed range ($b = 0.40–0.77$) the columns change by factors of 0.93–1.29, most for Galileo C9 and G2, and by 0.65–1.14 for the 150–151° New Horizons frames.

**Repeated observations of Prometheus have similar column density:** The two consecutive Voyager 1 clear frames of 1979 March 5 give 24 (6.9–92) and 32 (7.8–118) mg $cm^{-2}$ at 10 km. The clear and violet frames of March 4 give 45 (14–218) and 50 (25–132) mg $cm^{-2}$. The two G2 frames of 1996 give 7.6 (2.3–95) and 12 (4.6–69) mg $cm^{-2}$, and the New Horizons frames at 150° and 151° give 2.6 (1.1–9.4) and 2.9 (1.3–10) mg $cm^{-2}$. The March 4 clear and violet frames agree even though the fines supply a larger share of the light in violet, so the fines fraction set by the colors and the column fitted to the images are consistent. For 1979 we use the better-resolved March 5 frames and quote March 4 for comparison.

**The shadow of the plume gives an independent check of the 1997 column density:** On 1997 June 28, 13 h after the C9 limb frame, Galileo imaged Prometheus near the terminator, with its shadow extending ~250 km east of the vent (Figure 11; frames s0401863178, s0401863200, s0401863204 and s0401863207, the source of PIA00703). The Sun was 16° above the horizon at the vent, and the vent was seen almost from overhead. The shadow measures the transmission of sunlight through the plume, $T = e^{-\tau}$, without any assumption about the phase function. We converted all 8,300 plume models kept for C9 into axisymmetric distributions of extinction and traced sunlight through them onto Io's surface. For pyroclasts much larger than the wavelength, half of the light they remove from a beam is diffracted into a narrow forward cone of $\sim\lambda/d \approx 0.01$ rad. Over the $\leq 200$ km path from the plume to the ground, this light is displaced by $\leq 2$ km, less than a ground pixel (6–12 km), so it still falls within the shadow. The shadow therefore measures only the geometric cross-section of the pyroclasts, and we use an extinction efficiency of 1 rather than 2. Within 155 km of the vent, where the sunlight crosses the plume axis 25–38 km above the vent, the observed red transmission is 0.59–0.61. Including the sunlight that the plume scatters into its own shadow, which we overestimate by ignoring its attenuation within the plume, the models predict a transmission of at most 0.41–0.65 (95% range; median 0.54–0.56). The observed shadow is therefore within the model range, in its upper part, which corresponds to an optical depth along the axis ~1.2–2 times lower than that of the median model. The observed shadow is also narrower (~±40 km) and shorter than predicted: it ends where the sunlight passes ~55 km above the vent, whereas the models still give ~50% transmission there. Either the models place too much material in the canopy and above ~50 km, or the plume changed in the 13 h between the two observations. This comparison is approximate: the models are axisymmetric, whereas the plume has arms (Figure 2b). Within these limits, the shadow confirms the C9 columns near the axis to within a factor of ~2, independently of the phase function.

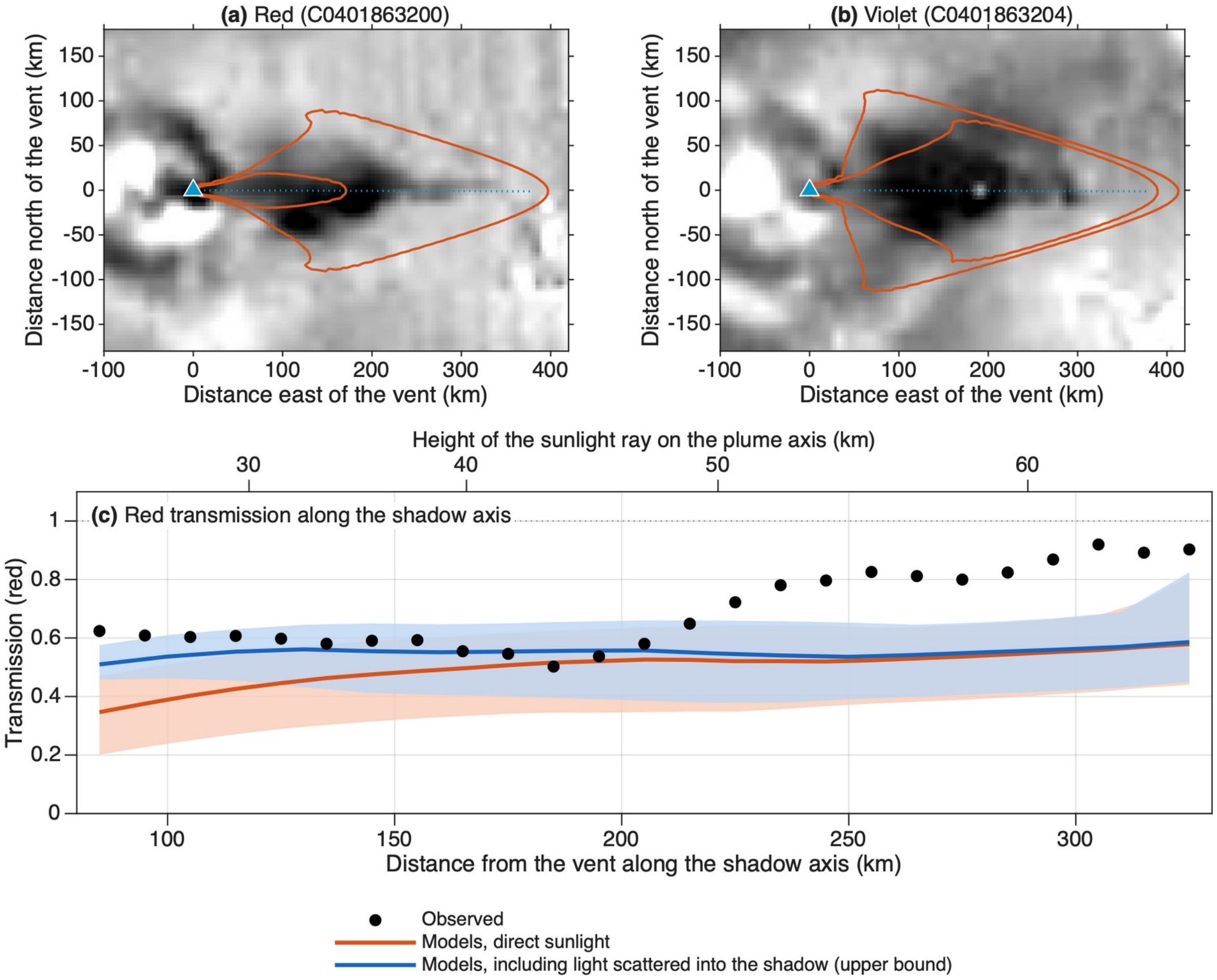

Figure 11. Shadow of the Prometheus plume on 1997 June 28 (Galileo C9) compared with the 8,300 plume models kept for C9. (a) Red and (b) violet images, corrected for the brightness gradient toward the terminator; triangle: vent; orange contours: predicted shadow depth ($1 - T = 0.2, 0.5$; median model). (c) Red transmission along the shadow axis: observed (black) and predicted for direct sunlight (orange) and including sunlight scattered into the shadow (blue, upper bound); lines are medians, shading 95% ranges.

### 3.3 Time Variation of the Prometheus Column Density

At 10 km above the vent, the median column densities are:

- Voyager 1 (1979 March 5): 24–32 mg $cm^{-2}$
- Galileo G2, G8 and C9 (1996–1997): 7.6–13 mg $cm^{-2}$
- Galileo E11 (1997 November): 8.5 mg $cm^{-2}$
- Galileo C22 (1999): 3.2 mg $cm^{-2}$
- New Horizons (2007): 2.6–4.3 mg $cm^{-2}$

The column density fell by a factor of ~2.5–3 between 1979 and 1996–1997, and by a further factor of ~3.5 between mid-1997 (G8 and C9) and 1999 (C22). After 1999, the column density held steady at about 2.5–4.5 mg $cm^{-2}$ at 10 km, with the fines fraction for New Horizons taken from E11, since LORRI has no color. The JunoCam columns (2024) are consistent with those of 2007 but are not part of these results, because JunoCam is not photometrically calibrated and its images are affected by radiation damage (Sections 2.1.4 and 2.1.5).

### 3.4 HST Constraints of Gas and Fines in Io Plumes

The colors set each kept model's fines fraction (Section 3.1), and the image sets its simulation and mass multiplier (Section 3.2). Each model therefore predicts a fines/gas ratio and a mass of gas in the plume, both of which have been estimated from HST spectra.

Because the images allow only a narrow range of $SO_2$ mass fraction n (3.4–6.1%; Section 3.6), the fines/gas ratio, $f (1 − n)/n$, is set mainly by f. Over all kept models of the Voyager, Galileo and New Horizons views it is 0.19 (16th–84th percentiles: 0.06–0.40). HST found ratios of 0.006–0.25 in other plumes and 0.02–0.18 in Pillan in 1997, the closest analog to Prometheus (Jessup and Spencer, 2012). Of our kept models, 58% fall in the full HST range and 49% in Pillan's, and none fall below it. The comparison is approximate, because HST's dust masses assume particles of 0.035–0.05 µm mean radius, while ours are 200 nm. Our kept models carry about $5.4 × 10^6$ kg of fines in 1979, $1.4–3.5 × 10^6$ kg in 1996–1997 and $0.6 × 10^6$ kg in 1999–2007. Pillan in 1997 carried $1.8–5.5 × 10^7$ kg, 3–90 times more.

If the gas stays aloft as long as the pyroclasts, the gas mass aloft is the pyroclast mass aloft multiplied by $n/(1 − n)$. Median (16th–84th percentiles), this gives:

- 4.5 (1.9–8.7) $× 10^6$ kg for C22 in 1999;
- 3.0 (1.7–5.8) $× 10^6$ kg for New Horizons in 2007;
- 11 (5.7–21) $× 10^6$ kg for 1996–1997;
- 24 (13–42) $× 10^6$ kg for 1979.

HST measured $(6 ± 4) × 10^6$ kg of $SO_2$ in the Prometheus plume in December 2001 (Jessup et al., 2004), between C22 and New Horizons. Of the kept models, 72% of those for C22 and New Horizons together fall in that range, 45% of those for 1996–1997 and 8% of those for 1979. The model gas masses follow from the fitted pyroclast masses, so this independent measurement supports the low level of 1999–2007 and the decline since 1979.

### 3.5 Pyroclast Sizes and Depth of Second Fragmentation

Representative bubble size distributions from the conduit simulations are shown in Figure 12. The distributions can contain minor peaks at diameters smaller than the main peak, but for simplicity we approximate each by a Gaussian. In 90% of the 1,302 conduit cases the mean bubble diameter is about 30–140 µm; in the remaining 10% it is 140–890 µm. The mass-median diameter of the pyroclasts in the simulated plumes is 32–146 µm in 90% of the conduit cases and up to 1,045 µm in the rest.

The plume observations narrow this range only from above. The images themselves barely distinguish between pyroclast sizes, but the plume colors exclude the largest pyroclasts. The Voyager (1979), G8 and C9 (1997) colors each reject all 4,100 simulations with mass-median diameters above 300 µm, and the C9 colors also reject 2,636 of the 7,317 between 100 and 200 µm (Section 2.5.1). Aggregated over the Voyager, Galileo and New Horizons views, the kept models have mass-median pyroclast diameters of 36–123 µm (central 95%; median 58 µm; Table 8). In 97.5% of them, the largest pyroclasts carrying a significant share of the mass are smaller than 145 µm. No model with a mass-median diameter above 212 µm is kept in any view, so we conclude that 212 µm is the upper limit on the mass-median pyroclast diameter in the Prometheus plume.

Very large pyroclasts were therefore absent from the plume both in 1979 and in mid-1997, and we assume they stayed absent afterward. For E11, C22 and New Horizons, whose E11 colors alone would allow large pyroclasts, we therefore keep only the sizes that the G8 and C9 colors allow (Section 2.5.1).

The pyroclast size distribution is set at the second and final fragmentation, where the gas volume fraction of the bubbles reaches the critical fragmentation value. Its depth, calculated for each conduit case, is 5–440 m (5–95%; median 137 m). This is much shallower than the first, coarse fragmentation that creates the magma clots. The plume observations favor the deeper part of this range. Over all of the kept models of the Voyager, Galileo and New Horizons views, the final fragmentation depth is 39–450 m (5–95%; median 154 m). Only 0.9% of the kept models fragment within 10 m of the surface, against 8% of all conduit cases.

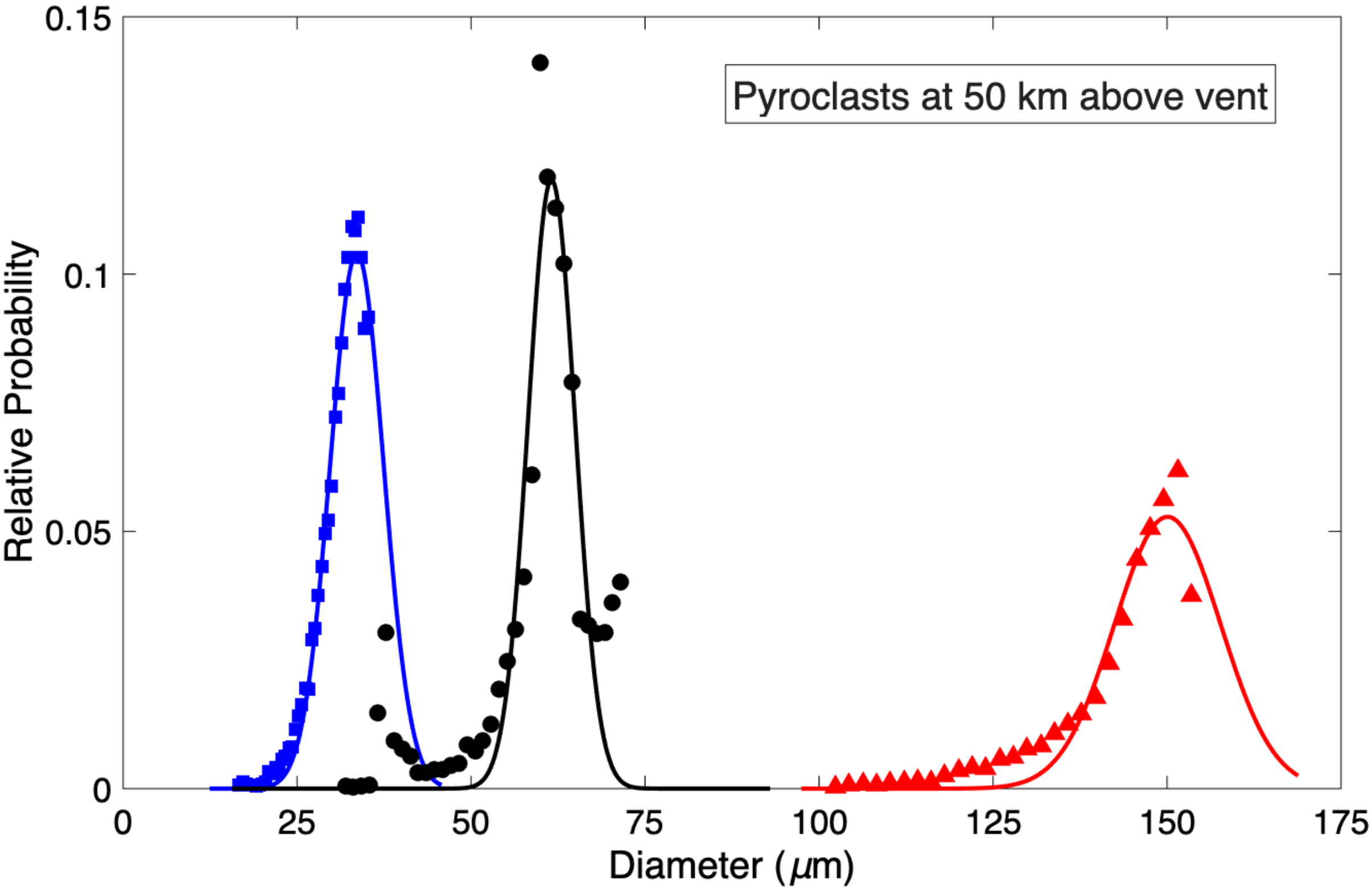

Figure 12. Pyroclast size distributions and Gaussian fits for three simulations.

### 3.6 $SO_2$ Mass Fraction and the Eruptive Mass Flux

The plume images tightly constrain the $SO_2$ mass fraction of the erupting basalt-$SO_2$ mixture, $n$. Of the 2–12% spanned by the simulations, the kept models have n = 3.4–6.1% (central 95%; median 4.9%), and none lies outside 2.4–6.9%. The range is the same in every epoch, with per-epoch medians of 4.5–5.5%. Because n sets how much gas expands, it sets the eruption speed and therefore the plume height. This $SO_2$ mass fraction is several times larger than the 0.2–1 wt% (2000–10,000 ppmw) exsolved from the magma clots (Section 2.3.2). Most of the volatile must therefore be incorporated from the subsurface thiofers, and it is the expansion of this supercritical $SO_2$, in good thermal contact with the heat reservoir of the silicate melt, that accelerates the gas and pyroclasts leaving the vent.

The fitted mass multiplier, $W$, of each kept model gives its eruptive mass flux of pyroclasts (Section 2.5.3). Including the gas raises it by $n/(1 - n)$, about 5%. Within each view the flux and the column at 10 km are nearly proportional, so the eruptive mass flux therefore follows the column through the different epochs (Table 8). Pooled by epoch, the median (5–95%) eruptive mass fluxes for Prometheus are:

- 0.97 (0.38–2.3) $\times 10^6$ kg $s^{-1}$ in 1979 March 5 (March 4: 2.4 (1.0–5.9) $\times 10^6$ kg $s^{-1}$);
- 4.5 (1.7–16) $\times 10^5$ kg $s^{-1}$ in 1996–1997 (G2, G8 and C9);
- 3.8 (1.2–12) $\times 10^5$ kg $s^{-1}$ in 1997 November (E11);
- 1.4 (0.57–4.3) $\times 10^5$ kg $s^{-1}$ in 1999–2007 (C22 and New Horizons).

Only the 1979 fluxes reach the $10^6$–$10^7$ kg $s^{-1}$ of earlier estimates (Section 1.1). The share of kept models above $3.8 \times 10^5$ kg $s^{-1}$, the minimum if plumes alone resurface Io (Section 1.1.2), falls from 95% in 1979 to 59% in 1996–1997, 51% for E11 and 7% in 1999–2007. Few models in any epoch reach the upper end of that estimate, $2 \times 10^6$ kg $s^{-1}$: 8% on 1979 March 5, 3% in 1996–1997 and none afterward. The fluxes of fines and gas fall over the same period:

- fines (f times the pyroclast flux): 1.1 (0.81–1.8) $\times 10^4$ kg $s^{-1}$ in 1979, 5.0 (2.2–14) $\times 10^3$ in 1996–1997 and 1.3 (0.41–1.8) $\times 10^3$ kg $s^{-1}$ in 1999–2007;
- $SO_2$: 5.0 (2.0–11) $\times 10^4$, 2.3 (0.90–7.0) $\times 10^4$ and 6.8 (2.8–21) $\times 10^3$ kg $s^{-1}$.

The decline after 1997 assumes that the fines fraction did not change, because C22 and New Horizons take theirs from E11 (Section 3.1).

## 3.7 Heat Loss From Gas-Pyroclast Mixture Constrains Size of $SO_2$ Deposit Ring

To utilize the relationships derived in Section 2.2.9, we note that our plume models constrain $n$, the mass fraction of thiofer $SO_2$ absorbed by the erupting magma, to 3.4–6.1% (central 95%; median 4.9%; Section 3.6). We therefore use $n$ = 5%, for which Tables 5 and 6 give $\beta_{choke}$ = 414 kg $m^{-3}$, $U_{choke}$ = 120 m $s^{-1}$, $\beta_{knud}$ = 0.037 kg $m^{-3}$, $U_{f1}$ = 467 m $s^{-1}$, and $B_{knud}$ = 26.4 m. For each of the chosen conduit radii, Table 9 gives the corresponding mass flux, $M$, from equation (27), the dense-rock-equivalent (DRE) magma volume flux, $V$, calculated using a density of 2900 kg $m^{-3}$, the jet radius $R_{knud}$ at the Knudsen level, and the fraction, $F_{cool}$, of the annular outer part of the jet volume consisting of gas and pyroclasts able to radiate heat out of the jet, given by

$$F_{cool} = \frac{\pi R_{knud}^2 - \pi \left( R_{knud} - B_{knud} \right)^2}{\pi R_{knud}^2} = \frac{2 R_{knud} B_{knud} - B_{knud}^2}{R_{knud}^2} \tag{30}$$

**Table 9.** Mass flux M, dense-rock-equivalent volume flux V, jet radius $R_{\text{knud}}$ at the Knudsen level, fraction $F_{\text{cool}}$ of the jet able to radiate heat, and heights $H_{35}$, $H_{45}$ and $H_{55}$ of the Knudsen level for jet-edge angles of 35°, 45° and 55°, as functions of the choke radius $R_{\text{choke}}$, for n = 5%.

| $R_{\text{choke}}$ (m) | $M$ (kg $s^{-1}$) | $V$ ($m^3$ $s^{-1}$) | $R_{\text{knud}}$ (m) | $F_{\text{cool}}$ | $H_{35}$ (m) | $H_{45}$ (m) | $H_{55}$ (m) |
| --- | --- | --- | --- | --- | --- | --- | --- |
| 1 | $1.57 \times 10^5$ | 54 | 54 | 0.742 | 75 | 53 | 37 |
| 1.5 | $3.53 \times 10^5$ | 122 | 81 | 0.548 | 113 | 79 | 55 |
| 2 | $6.27 \times 10^5$ | 216 | 108 | 0.431 | 151 | 106 | 74 |
| 3 | $1.41 \times 10^6$ | 487 | 161 | 0.301 | 226 | 158 | 111 |
| 5 | $3.92 \times 10^6$ | 1352 | 269 | 0.187 | 377 | 264 | 185 |
| 7 | $7.68 \times 10^6$ | 2650 | 376 | 0.136 | 528 | 369 | 259 |
| 10 | $1.57 \times 10^7$ | 5407 | 538 | 0.096 | 754 | 528 | 369 |
| 15 | $3.53 \times 10^7$ | 12167 | 807 | 0.064 | 1130 | 792 | 554 |
| 20 | $6.27 \times 10^7$ | 21630 | 1075 | 0.049 | 1507 | 1055 | 739 |
| 25 | $9.80 \times 10^7$ | 33796 | 1344 | 0.039 | 1884 | 1319 | 924 |
| 30 | $1.41 \times 10^8$ | 48666 | 1613 | 0.033 | 2261 | 1583 | 1108 |

Also given in Table 9 are the heights above the surface, $H_{35}$, $H_{45}$, and $H_{55}$, at which the Knudsen point is reached if the maximum slope from the vertical of the edge of the jet is either 35°, 45°, or 55°, a possible range of angles consistent with Galileo image PIA00703 (Figure 2a). Because this image was taken in 1997, we use the median eruptive mass flux of our kept plume models for 1996–1997, including the gas: $4.7 \times 10^5$ kg $s^{-1}$ (5–95%: 1.8–17 $\times 10^5$ kg $s^{-1}$; Section 3.6). Table 9 shows that this flux requires a choke radius of only ~1.7 m (1.1–3.2 m over the 5–95% range), much narrower than the 20-m-wide conduit that Kieffer et al. (2000) assumed for a flux of $5 \times 10^6$ kg $s^{-1}$. The implied jet radius at the Knudsen level is ~95 m, at which point ~50% of the jet contents would be able to radiate heat into space. This condition would be reached ~65–130 m above the surface. The medians of the other epochs correspond to choke radii from ~0.95 m (1999–2007) to ~2.6 m (1979), and to jet radii at the Knudsen level from ~50 m to ~140 m.The fraction $F_{cool}$ counts only the pyroclasts that can see space directly. Pyroclasts deeper in the jet can still lose heat by radiative diffusion, as thermal photons are absorbed and re-emitted by pyroclasts, but this loss is small before the Knudsen level is reached. At $n$ = 5%, the photon mean free path at the Knudsen level, allowing for the size distribution, is $l/\alpha = B_{knud}/K$ = 2.2 m (equation 18). The heat capacity of the mixture per unit volume is $C = \beta_{knud}\left[(1-n)s_r + n s_p\right]$ = 58 J $m^{-3}$ $K^{-1}$ (the pyroclasts hold 97% of this heat capacity). The radiative diffusivity is then:

$$\chi = \frac{16\sigma(l/\alpha)T_{knud}^3}{3C} \approx 48\, m^2\, s^{-1} (31)$$

where $\sigma$ is the Stefan–Boltzmann constant. The time for heat to diffuse across the jet, $R_{knud}^2/\chi$, is ~210 s for $R_{knud}$ ≈ 100 m, and ~60–$5 \times 10^4$ s for the range of jet radii in Table 9. The time it takes for the mixture to move from the vent to the Knudsen decoupling altitude is about 0.4 s (0.1–8 s for the conduit radii and jet angles in Table 9). In that time radiation diffuses only $(\chi t)^{1/2}$ ≈ 2–19 m into the jet. An upper limit that does not depend on $l$ comes from assuming that the whole surface of the jet between the vent and the Knudsen level radiates as a blackbody at the vent temperature, $T_{choke}$ ≈ 1670 K. Even then the jet loses less than 2% of its heat before the pyroclasts decouple from the gas, for every row of Table 9. Radiative cooling of the interior of the jet is therefore negligible until the Knudsen level is reached.Continuing jet expansion with increasing height above the vent would rapidly increase the ability of the pyroclasts and gas to radiate heat. At some point the temperature of all of the jet components, both pyroclasts and gas, would equilibrate to the ambient Io surface temperature average of ~110 ± 20 K. This temperature would give rise to a Maxwell-Boltzmann velocity distribution in the gas with a most probable velocity of $U_{\mathrm{MB}} = [(2\ Q\ T)/m]^{1/2}$ = 169 m $s^{-1}$. This velocity, and the associated distribution about this value, would be added to the stream velocity, approximated by $U_{\mathrm{f1}}$. The variance of the distribution is $\sigma^2 = [(3\ \pi - 8)/\pi]\ [(Q\ T)/m]$ = 6481 $m^2$ $s^{-2}$ so the one-standard-deviation value is 80.5 m $s^{-1}$, and we use this to define the effective limit of the $SO_2$ deposit on the ground.We saw earlier that the difference between the velocities of sub-mm pyroclasts and $SO_2$ is extremely small compared with the average of their speeds, $U_{\mathrm{f1}}$. Hence the maximum speed of the $SO_2$ deposited at the maximum range of the bright ring is ($U_{\mathrm{f1}}$ + 80.5) m/s. Figure 1 (right image) shows that the maximum bright deposit range is $R_{\mathrm{b}}$ = 144 km, so with the optimum launch angle of 45°, $(U_{\mathrm{f1}} + 80.5)^2 = g \times R_{\mathrm{b}}$ = (1.7965 × 144000) $m^2$ $s^{-2}$, meaning $U_{\mathrm{f1}}$ + 80.5 = 508.6 m $s^{-1}$, so $U_{\mathrm{f1}}$ = 428.1 m $s^{-1}$. This expression assumes a parabolic trajectory over a flat, airless surface. On Io, the curvature of the surface and the decrease of gravity with height lower the required speed by only ~2%, which is small compared with the uncertainties in $\mathrm{R_b}$ and in the thermal speed of the $SO_2$. Table 4 shows that this speed corresponds to an entrained thiofer $SO_2$ content in the rising magma of $n$ = 4.3%. The speed $U_{\mathrm{f1}}$ = 428.1 m/s should represent the maximum launch speed of pyroclasts, corresponding to a maximum dark deposit range of 102 km. In fact, the dark deposit fades into the bright deposit at a range of 90 km, suggesting that the outer part of the dark deposit is masked by a predominance of bright material. $SO_2$ molecules should have been deposited on the ground at all ranges from 144 km inwards to the vent. However, they will have been accompanied by dark pyroclasts at all ranges less than 102 km, and apparently the dark pyroclasts dominate the observed brightness until a range of ~71 km where $SO_2$ evaporated from the pre-existing surface by the advance of the Prometheus lava flows was deposited in bright patches, now masking the inner part of the dark deposit.The calculations in the previous two paragraphs assumed that the maximum ranges correspond to pyroclasts and molecules being ejected at zenith distances up to at least 45° (consistent with ballistic simulations of the Prometheus plume as imaged by Voyager, Strom and Schneider, 1982). However, we noted above that a smaller angle, ~35°, might be relevant. In that case the maximum range of the bright ring implies that $(U_{f1} + 80.5 \text{ m s}^{-1})^2 = [(g \times R_b) / \sin 70°] \text{ m}^2 \text{ s}^{-2}$, $U_{f1} + 80.5 \text{ m s}^{-1} = 524.7 \text{ m s}^{-1}$, so $U_{f1} = 444.2 \text{ m s}^{-1}$ and $n = 4.6\%$ instead of the 4.3% found previously. Both values lie within the range of $n$ allowed by the plume images (3.4–6.1%; median 4.9%; Section 3.6), so the size of the bright ring and the shape and brightness of the plume independently give the same $SO_2$ content. Narrowing the launch cone of the plume simulations from 45° to 35° changes the C22 column densities at 10 and 25 km by less than 5%.

## 3.8 Energetics of the Rootless Conduit Model for Prometheus

Kieffer et al. (2000) proposed that the Prometheus plume is fed through a rootless conduit. In their model, $SO_2$ frost under an advancing lava flow melts and forms a “boundary-layer slurry” that drains to the conduit. In this section we investigate the question: Does the slurry carry enough energy to launch pyroclasts to the observed plume height?

### *3.8.1 Required Eruption Speed*

After the pyroclast decouples from the gas, it follows a ballistic trajectory and reaches a maximum height. The range of heights of the Prometheus plume considered here is 65–87 km which, given Io's value of $g$, requires an initial speed of 475–550 m/s. Any model of the Prometheus plume must be able to erupt material at this speed.

### *3.8.2 Thermal State of the Slurry*

In Kieffer et al.’s (2000) steady-state model, the slurry is drained to the conduit fast enough that the snowfield–lava interface stays at the $SO_2$ phase boundary. Liquid $SO_2$ in contact with unmelted frost cannot be hotter than its boiling temperature at the local pressure. Any extra heat either melts more frost or makes vapor, so the slurry is thermally buffered. Under a flow of thickness $H_l$ and density $\rho_l$, the pressure at the base of the flow is $P_b = \rho_l g H_l$. The highest possible starting temperature is therefore:

$$T_0 = T_{sat}(P_b) (32)$$

where $T_{sat}$ is the $SO_2$ boiling temperature at pressure $P_b$. Kieffer et al.’s thickest flow (100 m), at our denser magma density (2900 kg $\text{m}^{-3}$), gives $P_b = 521$ kPa and $T_0 = 309$ K from our $SO_2$ saturation curve (Section 3.8.4), close to the 307 K of the reference equation of state (Gao et al., 2016). Superheated vapor can exist briefly in a thin layer against the lava, but its mass is negligible compared to the liquid it mixes with.

### *3.8.3 Maximum Eruption Speed*

Kieffer’s boundary-layer slurry is a mixture of $SO_2$ (mass fraction $n$) and silicate pyroclasts (mass fraction $1 - n$), with specific heat $c_r$. As in equations (5)–(8), we treat it as a homogeneous mixture expanding isentropically, here with $SO_2$ also changing phase in equilibrium. The starting specific enthalpy and entropy are:

$$h_0 = n h_l(T_0) + (1 - n) c_r T_0 (33)$$

$$s_0 = n s_l(T_0) + (1-n) c_r \ln\left(\frac{T_0}{T_{ref}}\right) (34)$$

where $h_l$ and $s_l$ are the specific enthalpy and entropy of saturated liquid $SO_2$, and $T_{ref}$ is an arbitrary reference temperature that cancels in the isentropic condition. Here we treat the slurry as a homogeneous mixture in thermal and phase equilibrium whose specific properties are mass-weighted sums over its components (Wallis, 1969; Kieffer, 1982, Appendices A and B). The pyroclasts are treated as an incompressible solid of constant specific heat, for which $\mathrm{d}h = c_r\,\mathrm{d}T$ and $\mathrm{d}s = c_r\,\mathrm{d}T/T$. We take $c_r$ = 1000 J $kg^{-1}$ $K^{-1}$, the value Kieffer et al. (2000) assumed for the lava at 1600 K. The pyroclasts in the slurry are much colder, so this value overstates the heat they can supply and increases launch speeds in the rootless conduit model.At the final pressure $P_f$ the mixture has the same entropy $s_0$ as at the start (the isentropic condition). Two cases are possible:

(i) If some $SO_2$ condenses, solid and vapor $SO_2$ coexist, so the temperature is fixed at $T_f = T_{sat}(P_f)$, and the vapor fraction $x$ of the $SO_2$ can be calculated from the isentropic condition:

$$s_0 = n\left[(1-x) s_c(T_f) + x s_v(T_f, P_f)\right] + (1-n) c_r \ln(T_f/T_{ref}) \quad (35)$$

where $s_c$ and $s_v$ are the specific entropies of the condensed phase and of the vapor, respectively, at $T_f$ and $P_f$.

(ii) If solving equation (35) for $x$ gives $x > 1$, the ash holds enough heat to keep all the $SO_2$ as vapor. Then $x = 1$, the vapor is warmer than $T_{sat}(P_f)$, and $T_f$ is instead found from:

$$s_0 = n\left[s_v(T_f, P_f)\right] + (1-n) c_r \ln(T_f/T_{ref}) \quad (36)$$

Case (ii) applies to the pyroclast-rich slurries. In both cases the final specific enthalpy is:

$$h_f = n\left[(1-x) h_c(T_f) + x h_v(T_f)\right] + (1-n) c_r T_f (37)$$

Conservation of energy for an isentropic boiling fluid mixture flowing up a vertical conduit, starting from rest (neglecting changes in gravitational potential energy) yields the following expression for the mixture’s speed after expansion (Kieffer, 1982, eqs. 84–85):

$$U = \left[2(h_0 - h_f)\right]^{1/2} (38)$$

### ***3.8.4 $SO_2$ Properties***

Each phase has a constant specific heat: liquid 1360, solid 1000, and vapor 590 J $kg^{-1}$ $K^{-1}$. The enthalpy of fusion is 115.5 kJ $kg^{-1}$ and the triple point is 197.64 K, 1.67 kPa. The vapor is treated as an ideal gas, and the saturation curve comes from equating the Gibbs energies of the vapor and the condensed phase. The latent heat of vaporization at the triple point, $L_{v,tp}$ = 445.9 kJ $kg^{-1}$, is set so that the normal boiling point is 263.13 K; this is within 0.4% of the tabulated value (NIST 2018). The resulting model gives $L_v$(263 K) = 396 kJ $kg^{-1}$ and $P_{sat}$(298 K) = 378 kPa, within 4% of tabulated values (NIST, 2018). Below the triple point, where the final states lie, the model's sublimation temperatures are within 2.2 K of the laboratory-based relation of Fray and Schmitt (2009) down to 100 K, and substituting their relation changes the speeds in Table 10 by less than 0.1%.

As a check, we applied the model to the pure-$SO_2$ ($n = 1$) reservoirs of Kieffer (1982):

- For reservoir I ($T_0$=350 K), the model gives 327 m $s^{-1}$ at the triple point and 567 m $s^{-1}$ at $10^{-2}$ Pa, compared with 277–407 m $s^{-1}$ and 500 m $s^{-1}$ in Kieffer (1982).
- For reservoir II ($T_0$=393 K), the model gives 402 m $s^{-1}$ and 631 m $s^{-1}$ at the triple point and $10^{-2}$ Pa, compared with 414–430 m $s^{-1}$ and 615 m $s^{-1}$ in Kieffer (1982).

Our model therefore reproduces Kieffer's (1982) speeds to within ~15%.

### 3.8.5 Final Pressure

Pyroclasts stop accelerating at the Knudsen pressure, defined in equation (4). This pressure depends on the pyroclast diameter, $\phi$, and final temperature, $T_f$. For the cold final temperatures here ($T_f \approx 170–280$ K), $P_{knud} \approx 40–70$ Pa ($\phi = 50$ µm), much lower than in our magmatic eruptions because the gas is much colder. Due to the low-viscosity Darcy-like flow feeding the plume in the Kieffer et al. (2000) model, only fine-grained (sub-mm) silicate particles from the surface could be incorporated into the plume. Nonetheless, we will consider pyroclasts up to 10 mm in size.

**Table 10.** Under the rootless conduit eruption model of Kieffer et al. (2000), maximum eruption speed $U$ (m $s^{-1}$) at the Knudsen pressure, $P_{knud}$, versus pyroclast diameter $D_p$, for the 100 m flow ($T_0 = 309$ K). $n$ is the $SO_2$ mass fraction of the slurry.

| | Pyroclast diameter (µm) | | | | | | | | | | | |
|---|---|---|---|---|---|---|---|---|---|---|---|---|
| $n$ ($SO_2$) | 0.1 | 0.5 | 1 | 5 | 10 | 25 | 50 | 100 | 250 | 1000 | 5000 | 10,000 |
| 100% | 155 | 217 | 239 | 299 | 322 | 349 | 367 | 383 | 403 | 430 | 457 | 467 |
| 90% | 153 | 214 | 236 | 294 | 316 | 341 | 358 | 374 | 394 | 419 | 446 | 456 |
| 75% | 150 | 210 | 231 | 285 | 306 | 330 | 346 | 361 | 379 | 404 | 429 | 439 |
| 50% | 145 | 202 | 223 | 270 | 288 | 309 | 324 | 337 | 354 | 376 | 400 | 409 |
| 20% | 138 | 193 | 212 | 249 | 263 | 280 | 292 | 304 | 318 | 337 | 357 | 366 |
| 10% | 124 | 162 | 176 | 204 | 215 | 228 | 238 | 247 | 258 | 274 | 291 | 298 |
| 5% | 96 | 123 | 133 | 153 | 161 | 171 | 178 | 185 | 194 | 206 | 219 | 225 |
| 2.5% | 70 | 90 | 97 | 112 | 117 | 125 | 130 | 135 | 141 | 150 | 160 | 164 |
| 1% | 45 | 58 | 62 | 72 | 75 | 80 | 83 | 87 | 91 | 96 | 103 | 105 |

Table 10 shows the results of evaluating $U$ from equation (38) as a function of $n$ (SO2) for twelve choices of the maximum pyroclast size in this range. The table shows that no combination of pyroclast diameter and $SO_2$ fraction reaches the range of speeds (475–550 m/s) required to explain the observed dust height of the Prometheus plume. Only plumes with very high gas mass fractions (90-100%) get close, under the deepest possible lava flows (100 m). However, as argued in Section 1.1, several observations support a large amount of dust in the Prometheus plume, and therefore much lower gas mass fractions than the Kieffer et al. (2000) model would need to reach the observed heights.

The underlying reason for the low heights in the Kieffer et al. (2000) model is the slurry’s low starting enthalpy. In our model, the expanding $SO_2$ starts near 1650–1680 K (Table 2) and draws heat continuously from the silicate pyroclasts (equations 5–8). In the rootless model, the $SO_2$ starts at its boiling point under a few tens of meters of lava, $\leq 309$ K. Any ash it carries is a weak heat source that cannot heat the $SO_2$ above that temperature.

### 3.8.6 Fuel–Coolant Interaction

The rootless-conduit model could supply enough energy to drive the Prometheus plume to observed heights if molten lava fragmented and mixed into the conduit, as in fuel–coolant interactions at terrestrial rootless cones (Thorarinsson, 1951). The silicate melt would then be the heat reservoir, and the primary energy source of the eruption becomes similar to the model presented here. It would then need $n$ = 3-7%, meaning 93–97% of the erupted mass is molten lava: about $4.7 \times 10^6$ kg $s^{-1}$ (~1600 $m^3$ $s^{-1}$) at the mass flux value used by Kieffer et al., 2000 ($\dot{M} = 5 \times 10^6$ kg $s^{-1}$). In that case, the pyroclast sizes derived here would still apply.

# 4 Discussion

## 4.1 Lateral Migration of the Vent

Many eruptions on Io issue from fissures rather than point sources, as at Tvashtar Catena in November 1999, where a lava fountain 360–900 m high erupted along a fissure about 25 km long (McEwen et al., 2000; Wilson and Head, 2001). The dike that feeds the Prometheus plume must propagate mainly upward to intersect a sub-horizontal thiofer and then reach the surface, but once it has reached the surface it may also migrate laterally. Such migration is required to explain the apparent east-west movement of the Prometheus plume since the first Voyager observations. Kieffer et al. (2000) explained this movement with the rootless conduit model, but in Section 3.8 we showed that a rootless conduit eruption cannot create tall dusty plumes. We suggest the following mechanism. Consider a vertical dike, roughly penny-shaped, that intersects a thiofer only near one edge. Magma rises slowly through the dike until it reaches the thiofer. There, the thiofer liquid vaporizes on contact with the magma, the local pressure rises, and magma ascends faster in that part of the dike, so the dike first breaches the surface above the contact. The surface vent may therefore be a short fissure whose most explosive part lies above the dike–thiofer contact at depth.

The interaction depletes the thiofer of liquid near the contact. If the thiofer liquid is pressurized above lithostatic pressure, liquid flows into the depleted region from elsewhere, and the thiofer, as a whole, becomes less pressurized. This changes the stresses in the host rock. The host rock responds visco-elastically, at a rate set by its temperature, but far more slowly than the liquid can flow. If the net effect is to reduce the compressive stress that the country rock exerts on the dike while the pressure of the magma inside the dike has increased, the dike may fracture the rock ahead of its lateral tip within the thiofer. The stress field then readjusts, the dike as a whole advances sideways, and the most active part of the surface vent migrates horizontally with it. The vent of Prometheus moved ~70 km between the Voyager and Galileo observations (McEwen et al. 1998, Kieffer et al., 2000), about 4–5 km per year, or 0.13–0.16 mm $s^{-1}$. A visco-elastic response of the host rock at this rate seems plausible. More generally, the plume source could be a point that moves along a fissure vent, first in one direction and then in another. Wherever magma ascent in the dike is fastest, the thiofer is depleted fastest. This alters the pressure distribution in the thiofer and the stresses that set the local width of the dike, and hence the local magma flux and the subsequent depletion rate. Such feedbacks could make the active vent wander along the fissure.

A vent that migrates in this way may also explain the change in eruptive mass flux derived here (Section 3.6). The flux fell by about half between 1979 and 1996–1997, while the vent moved ~70 km, and by a further factor of ~3 between mid-1997 and 1999, after which it held steady (Sections 3.3 and 3.6). If the most active part of the fissure moves away from the dike–thiofer contact, or over a part of the thiofer already depleted of liquid $SO_2$, the local dike width and magma flux would decrease. The eruptive mass flux would then fall even if the total supply of magma to the dike did not change.

## 4.2 Eruptive Mass Flux of Prometheus and Plume Resurfacing

Earlier estimates of the eruptive mass flux of Prometheus span almost two orders of magnitude, from ~$3 \times 10^5$ to ~$1.6 \times 10^7$ kg $s^{-1}$, because each assumed either a particle size or a vent geometry (Section 1.1). Ballistic models of the plume brightness needed ~$1.6 \times 10^7$ kg $s^{-1}$ for 0.2-mm particles (Wilson and Head, 1981a) and ~$3 \times 10^5$ kg $s^{-1}$ for 0.1-mm particles (James and Wilson, 1998). Kieffer et al. (2000) obtained $5 \times 10^6$ kg $s^{-1}$ by assuming choked flow through a 20-m-wide conduit. In our models the pyroclast sizes and the $SO_2$ content are not assumed; they follow from the conduit model and are constrained by the plume colors and shape (mass-median diameter ~60 µm, $n \approx 5\%$). The fitted fluxes, with epoch medians of $1.4 \times 10^5$ to $9.7 \times 10^5$ kg $s^{-1}$ (Section 3.6), lie at the low end of the earlier estimates and in the $10^4$–$10^8$ kg $s^{-1}$ range we allowed (Table 7). They agree best with James and Wilson (1998). Because the brightness profile constrains the flux divided by the particle diameter (Section 1.1.3), the flux from James and Wilson (1998) scaled to our 60-µm pyroclasts, ~$1.8 \times 10^5$ kg $s^{-1}$, lies within our allowed range. The flux of Wilson and Head (1981a) is more than ten times our 1979 value, and only a factor of ~3 of this comes from their larger particles. Our fluxes need a choke radius of only ~1–3 m (Section 3.7), and even the 1979 March 5 flux is ~5 times lower than that of Kieffer et al. (2000). Most of the erupted mass is in pyroclasts that UV and visible spectra cannot detect. The pyroclast-to-gas mass ratio of our models, $(1 - n)/n \approx 19$, is 80 to 3000 times the dust-to-gas ratios of 0.006–0.25 that HST measured for sub-micrometer particles (Jessup and Spencer, 2012). Our fines alone give ratios within that range, and the $SO_2$ mass aloft agrees with the HST measurement for Prometheus (Section 3.4). If plumes alone resurface Io, each of the ~10 simultaneously active plumes must erupt at least $3.8 \times 10^5$ kg $s^{-1}$, and up to $2 \times 10^6$ kg $s^{-1}$ for the higher cratering rates of Nesvorný et al. (2023) (Section 1.1.2). In 1979, nearly all of the kept plume models exceed the minimum (95% on March 5 and all on March 4), and 64% of those for March 4 also exceed the upper bound. The share above the minimum fell to 59% in 1996–1997 and 51% for E11 (1997 November), and then to 7% in 1999–2007 (8% for C22 and 6% for New Horizons). Averaged over the available observations in 1979–2007, with the epoch medians joined by straight lines, Prometheus erupted ~$5 \times 10^5$ kg $s^{-1}$. These requirements convert a resurfacing thickness into mass using the density of solid lava, 2900 kg $m^{-3}$, but plume fallout is not solid lava. Juno microwave observations give a bulk density of only 0.7–1.1 g $cm^{-3}$ for Io's surface layer (the top ~10 cm), consistent with porous scoria or ash (Brown et al., 2026). If the fallout that buries craters has this density, the same thickness needs 2.6–4.1 times less mass. The minimum per plume then falls to 0.9–$1.4 \times 10^5$ kg $s^{-1}$, and the upper bound to 4.8–$7.6 \times 10^5$ kg $s^{-1}$. All of the 1979 models and 98–100% of the 1996–1997 models then meet the minimum, as do 49–74% of those for 1999–2007. Brown et al. (2026) also find that the low-density layer probably overlies denser material a few meters down, so buried fallout is likely compacted.

## 4.3 A Priori Range of the Present-Day Prometheus Pyroclast Column

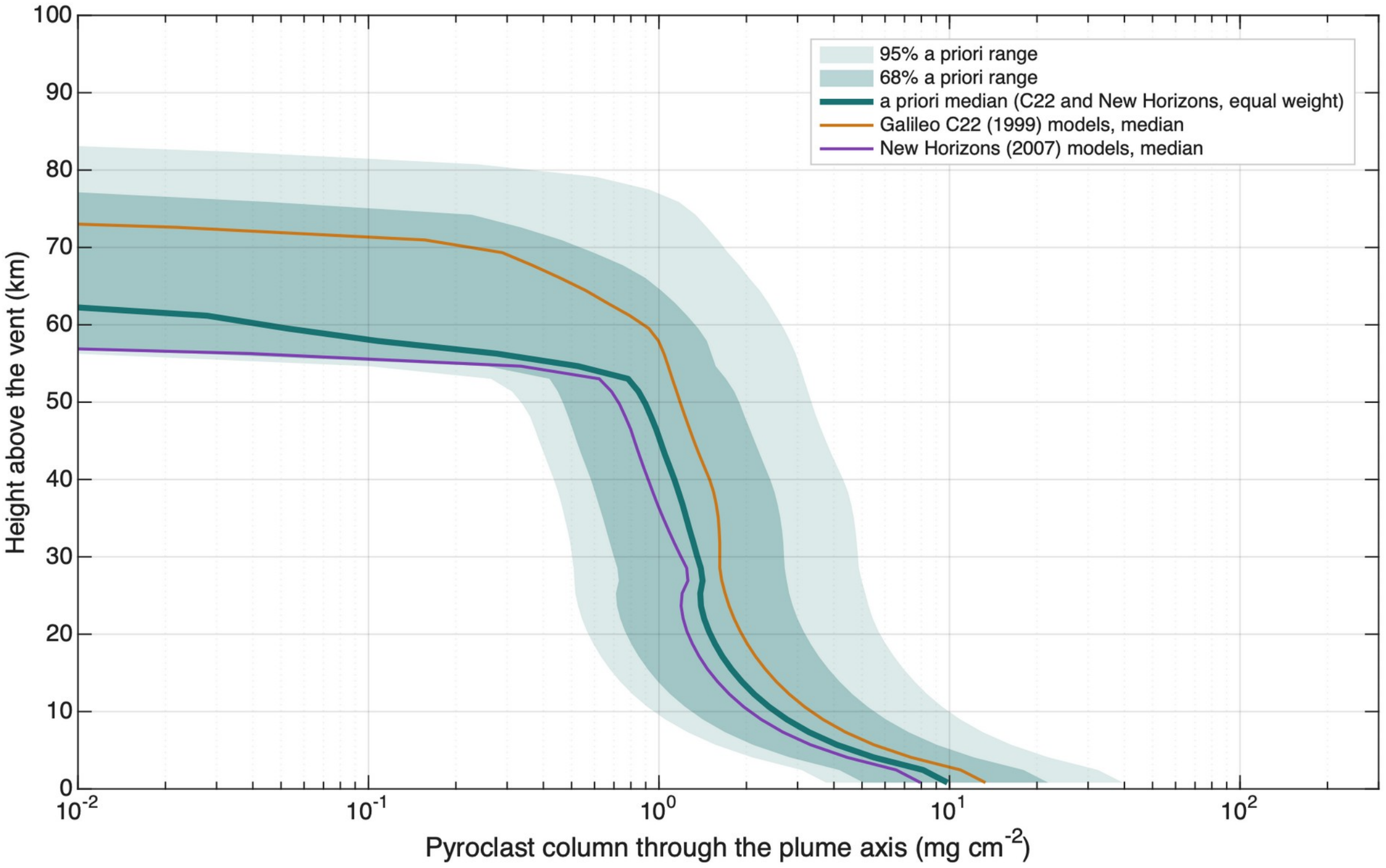

Figure 13. A priori estimate of height vs. column density of pyroclasts for the modern-day Prometheus plume based on Galileo C22 and New Horizons observations.

A spacecraft that samples the Prometheus plume must both survive flying through it and collect enough mass for useful laboratory cosmochemistry. A collector flying through the plume along a line parallel to Io's surface, passing directly above the vent, collects a mass $\Sigma(z)$ per unit area (Section 3.2). We assume that the decline in column density (or, equivalently, in eruptive mass flux) between 1979 and 1999 is real, and not due to errors in the plume colors or uncertainties in the scattering phase function. We therefore calculate the present-day Prometheus column densities from the Galileo C22 (1999) and New Horizons (2007) observations alone. Neither has usable colors of its own, so both take the fines fraction allowed by the Galileo E11 colors (1997 November), and keep only the pyroclast sizes that the G8 and C9 colors allow (Section 2.5.1). The JunoCam columns of 2024 are consistent with these column densities but are not used because JunoCam is not photometrically calibrated (Section 2.1.4).We draw 40,000 column profiles ($\Sigma(z)$ vs. z, above the vent), so that columns at different heights stay correlated. Each profile comes from a kept model of C22 or of one of the three New Horizons frames, with equal weight per epoch. For New Horizons, whose three frames span four days, the model must use a simulation that is kept in all three frames, so that one plume shape fits every image; this requires a $\chi^2$ tolerance of 55% rather than the 50% used for single views (Section 2.5.4). Each profile keeps its frame's fitted mass multiplier ($W$), fines fraction ($f$) and correction below the lowest observed row (Section 2.5.5). It is then scaled by the phase correction (Section 2.5.2), with $b$ drawn uniformly from 0.40–0.77 and shared by all frames, and by a lognormal calibration error of 3% for LORRI, slightly above its 2% absolute accuracy (Weaver et al., 2020), or 5% for Galileo SSI (4–6%; Klaasen et al., 1999).Figure 13 shows the resulting distribution. At 10 km above the vent the median column density is 2.5 mg $cm^{-2}$ (95% range: 0.96–10). It falls to 1.4 (0.52–5.2) mg $cm^{-2}$ at 25 km and 0.89 (0.33–3.3) mg $cm^{-2}$ at 50 km. The column density varies little between ~20 and ~50 km and drops steeply at the top of the plume. The uncertainty above 60 km is due to the different height of the plume at the four observations considered here. The width of this range comes almost entirely from the spread of plume models that fit each image, not from the systematic errors. With the phase function parameter b fixed at 0.69 and no calibration error, the 95% range at 10 km is 1.0–9.5 mg $cm^{-2}$, almost the same as 0.96–10 mg $cm^{-2}$ with variable b.

## 4.4 Observational Strategy for Sample Return From the Prometheus Plume

The present-day column density of pyroclasts (Section 4.3; Figure 13) determines both the collected sample mass and the hazard. A critical constraint on shielding is the maximum particle size, which we have derived as the maximum mass-median diameter is at most 212 µm, and in 97.5% of the kept models the largest pyroclasts carrying a significant share of the mass are smaller than 145 µm (Section 3.5), far smaller than the 1-cm-sized particles Stardust’s Whipple shield was designed to protect against. A Stardust-sized collector of 0.1 $m^2$ flown through the axis of the plume at 50 km above the vent would collect ~0.9 g of pyroclasts (95% range: 0.33–3.3 g), and ~2.5 g at 10 km (95% range: 0.96–10 g). At the median diameter of ~60 µm (Section 3.5), 0.9 mg $cm^{-2}$ corresponds to roughly 2700 pyroclasts per $cm^2$ of exposed surface. Our a priori estimates from Section 4.3 are uncertain by a factor of ~10 at possible sampling altitudes. Both spatial (the spider arms in Figure 2b) and temporal (Section 3.3) variability of the plume column add to this uncertainty. Observations of the plume prior to collection are necessary to estimate the column density with acceptable uncertainty (e.g., within a factor of 2). Burchell et al. (2026) describe the shock processing for an Io plume collection for different orbits. They find that a Jovian orbit (see also: Davis et al., 2024) with Io flybys at ~7 km/s would yield unmelted pyroclasts collected in aerogel, and melted but unvaporized material collected in soft and porous materials like pure gold foam. The aerogel-captured sample can be used for grain-by-grain analyses (similar to Stardust) for mineralogy, major and minor element composition, analyses of inclusions and SIMS analyses of isotopes of major elements like oxygen. Material captured in pure metal foams can be dissolved and measured for isotopes using high-precision MC-ICP-MS techniques.

An Io sample return mission in Jovian orbit has the benefit of first making reconnaissance observations of the Prometheus plume before sampling. Several kinds of observations during this flythrough would enable a precise estimate of pyroclast sizes and a column density map of the plume.

(1) High-resolution limb images (better than 2 km/pixel) of the plume over a wide range of phase angles over hours, during approach. Forward scattering depends strongly on particle size, so the phase curve constrains the sizes that carry the light and fixes the phase correction for the current plume. Images of the plume within 10 km of the vent and the shape of the canopy will help constrain the plume profile, and therefore, the fines and pyroclasts in the plume.

(2) Measurements of the plume's optical depth from its shadow on Io's surface (Figure 2a). We analyzed a Prometheus plume shadow image in Section 3.2, and it was within a factor of 2 of our inferred column density using the limb image. The shadow measures the fraction of sunlight transmitted through the plume, $T = e^{-\tau}$, so it gives the optical depth $\tau$ along the line to the Sun without any assumption about the phase function. For pyroclasts much larger than the wavelength, $\tau$ is proportional to the total cross-sectional area of the pyroclasts along that line, and therefore to the mass column divided by the pyroclast diameter. The scattered brightness of the plume in the images is $\tau$ multiplied by the light the pyroclasts scatter toward the camera, which depends on the phase function and therefore on their size. The ratio of the brightness to $\tau$ measures how the pyroclasts scatter at that phase angle, which constrains their size; $\tau$ then gives the mass column. A shadow observed at the same time as limb images, in red or near-infrared light where the fines contribute less of the extinction, would constrain both size and mass in a way the limb images alone cannot. Relatedly, the plume’s optical depth can be measured in transmission directly by occultation of the Sun or bright star, as Cassini did for the gas in the Enceladus plume (Hansen et al., 2006).

(2) A dust flux monitor (e.g., Della Corte et al., 2023) that records particle hits during the reconnaissance flyby. This would provide “ground truth” for the spectroscopic estimates of column density. The target for this measurement would be the dimmest upper reaches of the plume, above the canopy, with reflected light from dust just above the detection limit of high-resolution color imaging of the plume. This region would have a very low column density and would present no hazard with even nominal spacecraft shielding.

(3) Spectroscopy of the plume from the ultraviolet to the sub-mm would help separate small from large particles in the plume. Reflected light from fines dominate at short wavelengths, but larger pyroclasts (Section 2.5.1) dominate at longer wavelengths. Some observations of the Prometheus plume can possibly be done from the ground, for example, with VLT (e.g., King et al., 2025) or ALMA (e.g., Proudkii et al., 2026).

(4) A measurement of $SO_2$ in the plume at the same time as the images are collected. The $SO_2$ abundance can be estimated by UV spectroscopy with HST (Jessup et al., 2004; Section 3.4). The images constrain the $SO_2$ mass fraction tightly, so the gas mass gives the pyroclast mass, about $(1 - n)/n \approx 19$ times larger, independent of the scattering properties of the pyroclasts.

(5) Images of the plume deposits. The radius of the dark, likely pyroclastic ring constrains the range of the pyroclasts, and therefore their speeds (Sections 1.1.4 and 3.7), and changes in the deposits record changes in the eruption rate. This can possibly be done from the ground using LBT (e.g., Conrad et al., 2024).

(6) More sophisticated numerical models of the Prometheus plume, using directly simulation Monte Carlos models (Zhang et al., 2004; McDoniel et al., 2017; Adeloye et al., 2025). A sophirticated numerical can simulate a more physically realistic plume (e.g., grain-grain collisions) and better predict pyroclast column densities along any trajectory. Such a model can incorporate fines, pyroclasts, gas, an assymetric vent, variable launch speeds, and more accurately model an assymetric plume like that shown in Figure 2b (see also, our misfits of the Prometheus observations in Figure 9c). An approximate model can be built prior to the first flyby of Prometheus, then updated with the observational data from the first flyby. The numerical model would be recomputed in time for a sampling event at lower altitude on the next flyby.

(7) An assessment of the sample mass collected after the first sampling plume flythrough (either by a dust monitor or by imaging the collector). This estimate can be used to determine if a second sampling pass is required to collect the required mass for the science objectives.

## 5 Conclusions

We have developed a multi-stage explosive eruption model for Io's large, vertical, dusty plumes and fit the plumes it predicts to Voyager 1 (1979), Galileo (1996–1999) and New Horizons (2007) images of Prometheus. The plume colors limit the fraction of sub-micrometer fines. The plume models that fit the images have median pyroclast diameters of 36–123 µm (median 58 µm), and none has a median diameter above 212 µm. These sizes are close to those of the lunar volcanic glass beads, 10, 40 and 160 µm at the 5th, 50th and 95th percentiles (McIntosh et al., 2024), consistent with similar volatile-driven fragmentation on two bodies of similar gravity and without substantial atmospheres. The $SO_2$ mass fraction of the erupting mixture, 3.4–6.1%, is several times what the magma can exsolve, so most of the volatile must come from the subsurface thiofers. The average eruptive mass flux over 1979–2007 was $\sim 5 \times 10^5$ kg/s, and the derived column densities of pyroclasts at 10 km above the vent are a few to tens of mg $cm^{-2}$. Two independent tests support these columns: the plume's shadow in a 1997 Galileo image, which does not depend on the scattering phase function, and the mass of $SO_2$ aloft measured by HST (Sections 3.2 and 3.4).

Most of the mass of a dusty Io plume is therefore in pyroclasts tens of micrometers across, which add little to the plume's brightness and nothing to its color at ultraviolet and visible wavelengths. Our models carry ~19 times more pyroclasts than gas by mass, 80–3000 times the dust-to-gas ratios derived from HST spectra, while their fines alone match those ratios. Eruptive mass fluxes and resurfacing rates inferred from the colors of Io's plumes, or from their sub-micrometer particles, may therefore be underestimated by orders of magnitude.

Io is resurfaced by both plume fallout and lava flows, and the two operate on different scales. Averaged over 1979–2007, Prometheus erupted ~$5 \times 10^5$ kg $s^{-1}$ of pyroclasts, which exceeds the minimum each of Io's ~10 active plumes needs if plume fallout alone erases its impact craters (Section 4.2). Spread over the ~$6.5 \times 10^{10}$ $m^2$ inside the white ring, this flux adds ~0.09 m of dense-rock equivalent per year, or ~0.2–0.4 m of fallout as porous as Io's surface layer (Brown et al., 2026). By comparison, the Prometheus lava flows cover at least 5 $m^2$ $s^{-1}$ (McEwen et al., 2000), ~160 $km^2$ per year, or ~0.25% of the area of the plume deposit. Lava flows bury craters completely but only where they flow, and many of Io's flows are confined to paterae (Lopes et al., 2004). Plume fallout buries the surface more thinly, but over areas hundreds of kilometers across, and wandering vents (Section 4.1) together with the ~10 active plumes can spread plume fallout over all of Io within the crater-retention time. The two processes are also linked at Prometheus itself. The dike that feeds the lava flow field also feeds the plume, and the plume is driven by $SO_2$ from the thiofers, not by lava advancing over surface frost (Section 3.8). Fallout and lava flows therefore bury the $SO_2$ frost that plumes deposit, building the porous, volatile-rich layers that drive later eruptions.

Robotic sample-return missions have so far collected material only from small bodies: the asteroids Itokawa (330 m), Ryugu (865 m) and Bennu (490 m), and comet Wild 2 (5 km); Genesis also returned samples of the solar wind. Missions to the asteroid Kamo‘oalewa (20 m) and the Martian moon Phobos (22 km) are under way. Samples from the surface of the Moon have been returned by both crewed and robotic missions (Apollo, Luna, Chang'e 5 and Chang'e 6). Returning samples from the surfaces of planets and large satellites is complicated and costly (e.g., Freeman et al., 2026), yet such samples are essential for a deep understanding of the formation and evolution of the Solar System.

Modern laboratory mass spectrometers can measure isotope ratios to cosmochemical precision (e.g., one part in $10^4$) on sub-nanogram quantities of analyte. Useful analyses can therefore be made on elements present at sub-ppb levels in a gram-sized sample, provided contamination and backgrounds are kept low. Io's dusty, Prometheus-style plumes thus offer a way to return a fresh sample of subsurface material from a large and fascinating world in the unsampled giant-planet region of the Solar System, without the cost and complexity of landing. The Stardust samples from comet Wild 2 showed that silicates survive hypervelocity capture in aerogel at ~6 km/s, and the same approach should work at Io (Burchell et al., 2026). As with the Genesis collectors, pyroclasts may be best collected on several substrates, each optimized for a particular isotope system.

Nucleosynthetic isotope anomalies in Cr, Ti, Ca and other elements would show whether the rocky building blocks of the Jovian system resemble the non-carbonaceous meteorites, the carbonaceous meteorites or a mixture of the two, or whether an unsampled population of rocky material built the worlds of the outer Solar System (e.g., Kruijer et al., 2020). The Hf-W, Mn-Cr, Sm-Nd and Lu-Hf systems would constrain when Io's core formed and its mantle differentiated, and so fix the formation time of the Galilean satellites, to high precision, relative to other sampled bodies. Io and Europa may both have started out as neighboring volatile-rich satellites, with Io's more intense tidal heating tipping it toward a dry, uninhabitable world while Europa became a possibly habitable ocean world. Trace noble gases, mass-dependent isotope fractionation of moderately volatile elements, and radiogenic isotope systems (e.g., Rb-Sr) would record Io's initial volatile inventory and how it was lost. On Earth, the time between melting and eruption is constrained by uranium-series disequilibria. Similar measurements on Io pyroclasts, made with modern high-sensitivity techniques, would show how tidally driven volcanism on a heat-pipe world (Kankanamge and Moore, 2019) differs from volcanism on Earth.

## Open Research

The Matlab code of our models is available at: **https://doi.org/10.6084/m9.figshare.32775099**

## Acknowledgments

The authors wish to thank Rosaly Lopes (JPL), Neal Turner (JPL), James Keane (JPL), Misha Zolotov (ASU), Mike Krawzynski (Washington University in St. Louis), and Zoltán Váci (Université Libre de Bruxelles) for helpful conversations and suggestions which improved this manuscript.